\documentclass[a4paper]{article}

\newif\ifsubmission
\submissiontrue
\newif\ifhasbibfile
\IfFileExists{refs.bib}{\hasbibfiletrue
}{\hasbibfilefalse
}

\newif\iftypesetpaper
\typesetpapertrue

\usepackage[T1,OT1]{fontenc}
\DeclareFontShape{OT1}{cmr}{m}{scit}{<->ssub*cmr/m/sc}{}
\usepackage{slantsc}

\usepackage[margin=1in]{geometry}
\usepackage{amsmath,mathtools,array}
\usepackage{amsthm}
\usepackage{thmtools}
\usepackage{thm-restate}

\makeatletter
\@ifundefined{newcounteralias}{}{%
  \renewcommand\thmt@autorefsetup{%
    \@xa\def\csname
      \thmt@envname autorefname\@xa\endcsname
      \@xa{\thmt@thmname}%
  }%
}
\makeatother
\usepackage{amssymb}
\usepackage{graphicx}
\usepackage{placeins}
\graphicspath{{figs/}}
\usepackage{booktabs}
\usepackage[dvipsnames]{xcolor}
\usepackage[utf8]{inputenc}
\usepackage{enumerate}
\usepackage{adjustbox}
\usepackage{microtype}
\usepackage{tikz}
\usetikzlibrary{calc,positioning,decorations.pathreplacing}

\usepackage[sort&compress,numbers,square]{natbib}
\usepackage{doi}
\usepackage{hyperref}
\hypersetup{
	colorlinks,
	allcolors=blue,
	unicode,
	bookmarksopen,
	bookmarksdepth=2,
	pdftitle={Token Sliding and Token Jumping on Graphs of Small Treewidth},
	pdfauthor={Niranka Banerjee and Duc A. Hoang},
	pdfkeywords={independent set, token sliding, token jumping, treewidth, reconfiguration, PSPACE-completeness}
}

\usepackage[capitalise,noabbrev]{cleveref}
\crefname{cond}{Condition}{Conditions}
\creflabelformat{cond}{(#2C#1#3)}
\crefname{eitem}{}{}
\creflabelformat{eitem}{(#2#1#3)}
\crefname{step}{\textbf{Step}}{\textbf{Steps}}
\creflabelformat{step}{{\bf #2#1#3}}

\theoremstyle{plain}
\newtheorem{theorem}{Theorem}

\newtheorem{lemma}[theorem]{Lemma}
\newtheorem{claim}{Claim}
\counterwithin*{claim}{theorem}
\newenvironment{claimproof}[1][\proofname]{\begin{proof}[#1]}{\end{proof}}

\theoremstyle{definition}

\newtheorem{remark}[theorem]{Remark}

\newtheorem{openproblem}{Open Problem}

\crefname{theorem}{Theorem}{Theorems}
\Crefname{theorem}{Theorem}{Theorems}
\crefname{corollary}{Corollary}{Corollaries}
\Crefname{corollary}{Corollary}{Corollaries}
\crefname{lemma}{Lemma}{Lemmas}
\Crefname{lemma}{Lemma}{Lemmas}
\crefname{claim}{Claim}{Claims}
\Crefname{claim}{Claim}{Claims}
\crefname{axiom}{Axiom}{Axioms}
\Crefname{axiom}{Axiom}{Axioms}
\crefname{conjecture}{Conjecture}{Conjectures}
\Crefname{conjecture}{Conjecture}{Conjectures}
\crefname{fact}{Fact}{Facts}
\Crefname{fact}{Fact}{Facts}
\crefname{hypothesis}{Hypothesis}{Hypotheses}
\Crefname{hypothesis}{Hypothesis}{Hypotheses}
\crefname{assumption}{Assumption}{Assumptions}
\Crefname{assumption}{Assumption}{Assumptions}
\crefname{proposition}{Proposition}{Propositions}
\Crefname{proposition}{Proposition}{Propositions}
\crefname{criterion}{Criterion}{Criteria}
\Crefname{criterion}{Criterion}{Criteria}
\crefname{definition}{Definition}{Definitions}
\Crefname{definition}{Definition}{Definitions}
\crefname{example}{Example}{Examples}
\Crefname{example}{Example}{Examples}
\crefname{remark}{Remark}{Remarks}
\Crefname{remark}{Remark}{Remarks}
\crefname{problem}{Problem}{Problems}
\Crefname{problem}{Problem}{Problems}
\crefname{principle}{Principle}{Principles}
\Crefname{principle}{Principle}{Principles}
\crefname{openproblem}{Open Problem}{Open Problems}
\Crefname{openproblem}{Open Problem}{Open Problems}

\makeatletter
\def\begin@lgo{\begin{minipage}{1in}\begin{tabbing}
        \quad\=\qquad\=\qquad\=\qquad\=\qquad\=\qquad\=\qquad\=\qquad\=\qquad\=\qquad\=\qquad\=\qquad\=\qquad\=\kill}
\def\end@lgo{\end{tabbing}\end{minipage}}

\newenvironment{algobox}
{\begin{tabular}{|l|}\hline\begin@lgo}
{\end@lgo\\\hline\end{tabular}}

\def\beginc@de{\noindent\begin{center}\begin{minipage}{1in}\ttfamily
        \begin{tabbing}~~~~\=~~~~\=~~~~\=~~~~\=~~~~\=~~~~\=~~~~\=~~~~\=\kill}
\def\endc@de{\end{tabbing}\end{minipage}\end{center}}

\makeatother

\ifsubmission\else
  \usepackage[colorinlistoftodos]{todonotes}
\fi

\definecolor{done}{rgb}{0.55, 0.71, 0.0}
\definecolor{highpriority}{rgb}{0.82, 0.1, 0.26}
\definecolor{lowpriority}{rgb}{1.0, 0.75, 0.0}
\definecolor{mediumpriority}{rgb}{1.0, 0.49, 0.0}

\newcommand{\Mcomment}[3]{\ifsubmission
	\else
	\unskip\ {\color{#1}\bfseries\sffamily(#2: #3)}\fi
}
\newcommand{\TaskNewPerson}[3]{\expandafter\newcommand\csname #2\endcsname[1]{\Mcomment{#3}{#2}{##1}}\expandafter\newcommand\csname Task#1\endcsname[2][mediumpriority]{\expandafter\TaskPerson[backgroundcolor=##1]{#1}{##2}}}

\newcommand*{\TaskPerson}[3][]{\ifsubmission
	\else
	\todo[inline,#1]{\textbf{(#2)} #3}\fi
}

\newcommand{\ttTS}{\mathtt{TS}}
\newcommand{\ttTJ}{\mathtt{TJ}}
\newcommand{\ttTAR}{\mathtt{TAR}}

\newcommand{\printtemplatebibliography}{\ifhasbibfile
		\bibliography{refs}
	\else
		Add a file named \texttt{refs.bib} to print the bibliography.
	\fi
}

\iftypesetpaper
\tikzset{
  graph/.style={thick, every node/.style={font=\small}, every label/.append style={label distance=2pt}},
  vertex/.style={circle, draw=black, fill=white, inner sep=0pt, minimum size=5.5mm},
  token/.style={vertex, path picture={\fill[black] (path picture bounding box.center) circle (2.4mm);}},
  occupied/.style={token},
  outline/.style={dashed, draw=black!55, rounded corners=3pt},
  ts site/.style={circle,draw,fill=white,inner sep=0pt,minimum size=3.2mm,line width=.55pt},
  ts hub/.style={ts site,minimum size=6.6mm,font=\small,fill=black!6},
  ts path/.style={line width=.7pt},
  ts spoke/.style={draw=black!65,line width=.45pt},
  ts accent/.style={draw=teal!70!black,line width=1.05pt},
  ts box/.style={draw,rounded corners=1.8pt,minimum height=5.8mm,inner xsep=4pt,inner ysep=2pt},
  ts mark/.style={draw=black,fill=teal!15,double=white,double distance=.95pt,line width=.7pt},
}
\fi

\newcommand{\tw}{\operatorname{tw}}
\newcommand{\pw}{\operatorname{pw}}
\DeclareTextFontCommand{\prob}{\fontencoding{T1}\upshape\scshape}
\newcommand{\minus}{\mathbin{\setminus}}
\newcommand{\PSPACE}{\mathsf{PSPACE}}
\newcommand{\defprob}[3]{\par\vspace{1mm}\noindent\fbox{\begin{minipage}{\dimexpr\textwidth-2\fboxsep-2\fboxrule\relax}
			#1 \\
			\textbf{Input:} #2 \\
			\textbf{Question:} #3
		\end{minipage}}\par\smallskip
}

\title{\textbf{Token Sliding and Jumping on Graphs of Small Treewidth: Of Hardness and Tractability}}
\author{
  Niranka Banerjee\thanks{
    Graduate School of Engineering, Mie University, Japan.
    Email: \href{mailto:banerjee@eng.mie-u.ac.jp}
    {\texttt{banerjee@eng.mie-u.ac.jp}}.
  }
  \qquad
  Duc A. Hoang\thanks{
    VNU University of Science, Vietnam National University, Hanoi, Vietnam.
    Email: \href{mailto:hoanganhduc@hus.edu.vn}
    {\texttt{hoanganhduc@hus.edu.vn}}.
  }
}

\date{}

\begin{document}
\maketitle

\begin{abstract}
An independent set of a graph $G$ is a set of pairwise nonadjacent vertices of $G$.
Let $I_s$ and $I_t$ be two independent sets of $G$ of the same size, with one token placed on each vertex of $I_s$.
A token-slide moves a token to an unoccupied neighbor of its current vertex, provided that the occupied vertices still form an independent set.

The \textsc{Token Sliding} problem asks whether a sequence of token-slides can transform $I_s$ into $I_t$.
In \textsc{Token Jumping}, the token may instead move to any unoccupied vertex, provided that the occupied vertices remain independent.

Marcin Wrochna [Reconfiguration in bounded bandwidth and tree-depth, \emph{J. Comput. Syst. Sci.} 93:1--10 (2018)] showed that both problems remain $\mathsf{PSPACE}$-complete on graphs of bounded bandwidth and hence on graphs of bounded treewidth.
It was a long-standing open question in the area to find the smallest integer $r$ for which each problem is $\mathsf{PSPACE}$-complete on graphs of treewidth at most $r$.

\begin{itemize}
\item We prove that \textsc{Token Sliding} is $\mathsf{PSPACE}$-complete on graphs of treewidth exactly two, even when a width-two tree decomposition is provided.
\item We show that \textsc{Token Jumping} can be solved in polynomial time on graphs of treewidth at most two and is $\mathsf{PSPACE}$-complete on graphs of treewidth exactly three, even when a width-three tree decomposition is provided.
\end{itemize}

Thus, unless $\mathsf{P}=\mathsf{PSPACE}$, the smallest treewidth bound for $\mathsf{PSPACE}$-completeness is two for \textsc{Token Sliding} and three for \textsc{Token Jumping}.

\end{abstract}

\section{Introduction}\label{sec:introduction}

\emph{Reconfiguration problems} ask whether one feasible solution of a computational problem can be transformed into another by a sequence of small changes (also known as the \emph{reconfiguration rules}) that preserve feasibility~\cite{Ito2011,Nishimura2018}.
In \prob{Independent Set Reconfiguration (ISR)}, we place a token on each vertex of an \emph{independent set} (a set of pairwise nonadjacent vertices) of a given graph $G$.
Under the \emph{token sliding} ($\ttTS$) rule, a \emph{token-slide} moves a token along an edge to an unoccupied vertex, provided that the resulting set remains independent.
One of the best-known variants of \prob{ISR} is the \prob{Token Sliding} problem, which is defined as follows.
\defprob{\prob{Token Sliding}}
{An undirected graph $G$ and two independent sets $I_s,I_t\subseteq V(G)$ of the same size.}
{Is there a sequence of token-slides from $I_s$ to $I_t$ in $G$?}

Besides $\ttTS$, two other reconfiguration rules are commonly used for \prob{ISR}.
Under the \emph{token jumping} ($\ttTJ$) rule introduced by Kami\'nski, Medvedev, and Milani\v{c}~\cite{Kaminski2012}, a token can move to any unoccupied vertex.
Under the \emph{token addition and removal} ($\ttTAR$) rule introduced by Ito et al.~\cite{Ito2011}, one can either add or remove a token at each step, provided that the number of tokens never falls below a prescribed lower bound.
In both cases, the occupied vertices must remain independent.
Kami\'nski et al.~\cite{Kaminski2012} showed that these two rules are equivalent: two independent sets of the same size $k\geq 1$ can be transformed into each other under $\ttTJ$ if and only if they can be transformed into each other under $\ttTAR$ with lower bound $k-1$.
We call \prob{ISR} under $\ttTJ$ the \prob{Token Jumping} problem, which is defined as follows.
\defprob{\prob{Token Jumping}}
{An undirected graph $G$ and two independent sets $I_s,I_t\subseteq V(G)$ of the same size.}
{Is there a sequence of token-jumps from $I_s$ to $I_t$ in $G$?}

Both problems are in $\mathsf{PSPACE}$ on arbitrary graphs~\cite{HearnDemaine2005,Ito2011}.
Hence, to prove that either problem is $\mathsf{PSPACE}$-complete on a graph class, it suffices to prove that it is $\mathsf{PSPACE}$-hard on that class.

The $\ttTS$ rule was first introduced by Hearn and Demaine~\cite{HearnDemaine2005} as an example of their Nondeterministic Constraint Logic model.
Wrochna~\cite{Wrochna2018} showed that there is a constant $b$ such that \prob{Token Sliding} and \prob{Token Jumping} remain $\mathsf{PSPACE}$-complete on graphs of bandwidth at most $b$.
In particular, his result also holds for graphs of treewidth at most $b$.
Around the same time, Demaine et al.~\cite{Demaine2015} gave a linear-time algorithm for \prob{Token Sliding} on trees (and hence on forests).
In fact, the first versions of these two papers appeared on arXiv only a month apart, in May and June 2014, respectively.
For \prob{Token Jumping}, Kami\'nski et al.~\cite{Kaminski2012} showed that any two independent sets of the same size in an \emph{even-hole-free} graph, that is, a graph with no induced cycle of even length at least four, can be transformed into each other by token-jumps.
In particular, the same holds on trees and forests, since they have no cycles.

Since forests are precisely graphs of treewidth at most one, a natural question is the following.

\begin{quote}
    \emph{Does the tractability of \prob{Token Sliding} and \prob{Token Jumping} on trees/forests extend to graphs of treewidth two and beyond?}
\end{quote}

\subsection{Background on the problem and our results}

In his 2014 preprint, Wrochna~\cite{Wrochna2014,Wrochna2018} noted that the value of the constant $b$ depends on the size of the Turing machine used in his reduction.
It would therefore be interesting to find an explicit value of $b$ for which \prob{Token Sliding} remains $\mathsf{PSPACE}$-complete on graphs of bandwidth at most $b$.

A related question concerns \prob{Vertex Cover Reconfiguration (VCR)}.
Recall that a set of vertices is a \emph{vertex cover} if and only if its complement is an independent set.
In 2019, Hoang, Suzuki, and Yagita~\cite{HoangSuzukiYagita2019,HoangSuzukiYagita2022} mentioned that the complexity of \prob{VCR} on graphs of treewidth at most two remained open.
Taking complements shows that this question is equivalent to the same question for \prob{ISR} under the same rule.

For \prob{Token Sliding}, Bartier, Bousquet, and Mouawad~\cite{BartierBousquetMouawad2022,BartierBousquetMouawad2023} explicitly mentioned the case of treewidth two as an open problem in 2022.
In particular, they asked whether \prob{Token Sliding} can be solved in polynomial time on outerplanar graphs and triangulated outerplanar graphs~\cite{BartierBousquetMouawad2023}. 
They also asked whether the problem is fixed-parameter tractable with respect to the number of tokens on graphs of bounded treewidth or pathwidth~\cite{BartierBousquetMouawad2023}.

In his 2024 habilitation thesis, Bousquet~\cite[Question~67]{Bousquet2024} asked, for both \prob{Token Sliding} and \prob{Token Jumping}, for an explicit upper bound on the smallest integer $r$ for which the problem is $\mathsf{PSPACE}$-complete on graphs of treewidth at most $r$.
Bousquet~\cite[Conjecture~68]{Bousquet2024} also conjectured that both \prob{Token Sliding} and \prob{Token Jumping} can be solved in polynomial time on outerplanar graphs and, more generally, on graphs of treewidth at most two.
In 2025, Bousquet et al.~\cite{BousquetEtAl2025} noted that finding an explicit upper bound on $r$ was still an open problem for \prob{ISR}.

Francis and Prabhakaran~\cite{FrancisPrabhakaran2025} gave a polynomial-time algorithm for \prob{Token Sliding} on block graphs, a class that properly contains trees.
More recently, Abbas et al.~\cite{Abbas2026} showed that both \prob{Token Sliding} and \prob{Token Jumping} are $\mathsf{NP}$-hard on graphs of treewidth four.

In our first result, we settle the complexity of \prob{Token Sliding} on graphs of treewidth exactly two.

\begin{restatable}{theorem}{mainthm}\label{thm:hard-pspace}
\prob{Token Sliding} is $\mathsf{PSPACE}$-complete on graphs of treewidth exactly two, even when a width-two tree decomposition is provided.
\end{restatable}

For \prob{Token Sliding}, this result closes the gap between the known tractability on forests and hardness at larger values of treewidth.
We prove \cref{thm:hard-pspace} in \cref{sec:pspace}.
We note, however, that the output graphs of our reduction are not outerplanar, and hence our result does not settle the outerplanar case of Bousquet's conjecture~\cite[Conjecture~68]{Bousquet2024} for \prob{Token Sliding}.

For \prob{Token Jumping} however, the change between hardness and tractability happens at treewidth three. In our second result, we show that  on graphs of treewidth two, we can solve \prob{Token Jumping} in polynomial time.

\begin{restatable}{theorem}{jumpPoly}\label{thm:tj2-main}
\prob{Token Jumping} can be solved in polynomial time on graphs of treewidth at most two.
\end{restatable}

Finally, for graphs of treewidth three, \prob{Token Jumping} is also $\mathsf{PSPACE}$-complete thus completing the overall picture.

\begin{restatable}{theorem}{jumpHardness}\label{thm:tj3-main}
\prob{Token Jumping} is $\mathsf{PSPACE}$-complete on graphs of treewidth exactly three, even when a width-three tree decomposition is provided.
\end{restatable}

\Cref{thm:tj2-main} confirms Bousquet's conjecture~\cite[Conjecture~68]{Bousquet2024} for \prob{Token Jumping}.
Together, \cref{thm:tj2-main,thm:tj3-main} show that, unless $\mathsf{P}=\mathsf{PSPACE}$, three is the smallest integer $r$ such that \prob{Token Jumping} is $\mathsf{PSPACE}$-complete on graphs of treewidth at most $r$, which answers the treewidth part of Bousquet's question~\cite[Question~67]{Bousquet2024} for \prob{Token Jumping}.
We prove \cref{thm:tj2-main,thm:tj3-main} in \cref{sec:tj2,sec:tj3}, respectively.
\Cref{tab:results} summarizes our results and the known results for both problems on graphs of treewidth at most one, two and three.

\begin{table}[ht]
\centering
\begin{adjustbox}{max width=\textwidth}
\begin{tabular}{lccc}
\toprule
 & $r=1$ (forests) & $r=2$ & $r=3$ \\
\midrule
\prob{Token Sliding} & linear time~\cite{Demaine2015} & $\mathsf{PSPACE}$-complete (\cref{thm:hard-pspace}) & $\mathsf{PSPACE}$-complete (\cref{thm:hard-pspace}) \\
\prob{Token Jumping} & linear time~\cite{Kaminski2012} & polynomial time (\cref{thm:tj2-main}) & $\mathsf{PSPACE}$-complete (\cref{thm:tj3-main}) \\
\bottomrule
\end{tabular}
\end{adjustbox}
\caption{Complexity of \prob{Token Sliding} and \prob{Token Jumping} on graphs of treewidth at most $r$.}
\label{tab:results}
\end{table}

\subsection{Further related work}

For all three rules, \prob{ISR} is $\mathsf{PSPACE}$-complete even on perfect graphs~\cite{Kaminski2012}.
Van der Zanden~\cite{vanDerZanden2015} showed that \prob{ISR} remains $\mathsf{PSPACE}$-complete under all three rules even on planar graphs of maximum degree three and bounded bandwidth.
On bipartite graphs, however, the complexity of \prob{ISR} depends on the reconfiguration rule.
Lokshtanov and Mouawad~\cite{LokshtanovMouawad2019} showed that \prob{ISR} is $\mathsf{NP}$-complete under both $\ttTJ$ and $\ttTAR$, whereas \prob{Token Sliding} remains $\mathsf{PSPACE}$-complete.

In a chordal graph, token-jumps can transform every independent set into every other independent set of the same size~\cite{Kaminski2012}.
The picture for \prob{Token Sliding} is quite different.
The problem is solvable in polynomial time on interval graphs~\cite{BonamyBousquet2017}, but is $\mathsf{PSPACE}$-complete on split graphs~\cite{Belmonte2021}.
The latter hardness result is sensitive to the distance a token is allowed to move.
Allowing jumps of distance at most two makes the problem solvable in polynomial time on split graphs~\cite{HatanoEtAl2026}.
Moreover, on connected graphs, jumps of distance at most three suffice to obtain the same reachability relation as unrestricted $\ttTJ$~\cite{HatanoEtAl2026}.

The number of tokens is a natural parameter for \prob{ISR}.
With respect to this parameter, \prob{Token Sliding} is fixed-parameter tractable on planar graphs, graphs of bounded degree, and chordal graphs of bounded clique number~\cite{BartierBousquetMouawad2023}.
Some results on the parameterized complexity of \prob{ISR} follow from algorithmic meta-theorems that also apply to the reconfiguration of vertex covers and dominating sets~\cite{Mouawad2018}.
For instance, Mouawad et al.~\cite{MouawadEtAl2014} considered the case where an upper bound on the length of a reconfiguration sequence is given.
Under $\ttTAR$, their meta-theorem implies that \prob{ISR} is fixed-parameter tractable with respect to the treewidth and the given bound.
Gima et al.~\cite{GimaEtAl2022} observed that the same approach applies to \prob{Token Sliding}.
Without such a bound, \prob{Token Sliding} is fixed-parameter tractable with respect to the treedepth and the number of tokens~\cite{BartierBousquetMouawad2023,GimaEtAl2022}.

Mouawad et al.~\cite{Mouawad2018} considered the version of \prob{VCR} under $\ttTAR$ in which an upper bound on the length of the reconfiguration sequence is part of the input.
They asked whether this version is $\mathsf{PSPACE}$-complete on graphs of treewidth at most two, or even on outerplanar graphs.
Mouawad raised the question again at the Combinatorial Reconfiguration (CoRe) Workshop in 2019.

\subsection{Proof overview}

\subsubsection{\prob{Token Sliding}}

We reduce from two-color oriented \prob{Subway Shuffle}, which is
$\mathsf{PSPACE}$-complete~\cite{Brunner2020}. In this puzzle,
all but one vertex of a planar directed graph hold colored tokens.
A token may follow an edge of its own color into the vacant vertex.
The edge reverses, and the vacancy moves to the vertex the token left.
The question is whether a token can ever cross a marked edge $e$~\cite[Problem~3]{Brunner2020b}.
The reduction passes from the hard instances of \prob{Subway Shuffle} through \prob{Subway Shuffle Reconfiguration}, \prob{Switch Reconfiguration}, and \prob{Unit-Transfer Reconfiguration} to \prob{Token Sliding}, preserving the answer at each step (\cref{lem:source,lem:hard-switch-iff,lem:hard-resource-iff,lem:hard-physical-iff}).

We first pass from \prob{Subway Shuffle} to \prob{Subway Shuffle Reconfiguration}.
The puzzle specifies which edge to cross, but the rest of the configuration at the time of the crossing may depend on how we got there.
To obtain a fixed target, we add a copy $e'$ of $e$ directed the other way.
Just after crossing $e$ for the first time, the token can return along $e'$.
Undoing all the earlier moves now restores the initial configuration except that $e$ and $e'$ are reversed (see also~\cite{HearnDemaine2005,Ani2023}).
In the hard instances the head of $e$ cannot receive a token of the required color before $e$ is used, so $e'$ cannot be used first (\cref{sec:hard-source}).

We next pass from \prob{Subway Shuffle Reconfiguration} to \prob{Switch Reconfiguration}.
The main difficulty is to simulate the puzzle on a graph of treewidth two.
Suppose, for instance, that two purple edges point to the vacant vertex.
Whichever of the two a purple token uses, we must reverse that particular edge.
We encode the incidences between vertices and edges by integers, so that the graph we construct need not have the structure of the puzzle graph.

For each vertex we use two switches, one for each color, and for each edge we use two switches, one for each end.
A vertex-color switch records whether the vertex holds a token of that color.
An edge switch records whether the edge points to the corresponding end.
All switches share a single integer $x$, called the address.
A switch has a pair of addresses for each value of its bit.
To flip the bit, $x$ must belong to the pair for the old value, and the new address is chosen from the pair for the new value.

Following Brunner~\cite{Brunner2021}, we track the vacancy.
Suppose that a purple token moves from $u$ to the vacant vertex $v$ along $a=u\to v$.
The vacancy moves from $v$ to $u$.
Accordingly, the address goes from the center of $v$ to a purple port at $v$, through the midpoint of $a$, then through a purple port at $u$ to the center of $u$.
Each of these four steps flips one bit (\cref{fig:four-crossings}).

\begin{enumerate}
  \setlength{\itemsep}{0pt}
  \item We set the purple bit at $v$ to one.
  \item We change the bit of $a$ at $v$ from one to zero.
  \item We change the bit of $a$ at $u$ from zero to one.
  \item We set the purple bit at $u$ to zero.
\end{enumerate}
The two ports used here are the addresses that the edge switches of $a$ share with the respective purple switches at $v$ and $u$.
The two switches of $a$ share the addresses at its midpoint.
Notice that after the first flip both $u$ and $v$ appear to hold a purple token.
Only the first and last states of the simulation need to encode puzzle configurations.

Conversely, we would like to recover a puzzle move each time the address goes from one vertex center to another.
Here the edge $e'$ that we added earlier causes a slight difficulty.
At the tail $c$ of $e$, another edge $f$ of the same color may share a port with $e'$.
The address can then arrive along $f$ and continue along $e'$ without ever visiting the center of $c$.
We show that if $e$ cannot be crossed in the original puzzle, such a detour cannot get past the color switch at the other end of $e'$.
On returning to the shared port, all the bits changed during the detour are restored (\cref{sec:hard-switch,fig:shared-switch-port}).
Hence we can reach the switch state that encodes the fixed target only if a token can cross $e$ in the original puzzle.
Just after the first crossing of $e$, both $e$ and its unused copy $e'$ point to $c$, so we can reach the fixed target by exchanging their names in the sequence of moves ending with this crossing and running the resulting sequence backwards (\cref{lem:hard-switch-iff}).

We then pass from \prob{Switch Reconfiguration} to \prob{Unit-Transfer Reconfiguration}.
A single flip may change $x$ by a large amount, whereas a token-slide changes the number of tokens on a path by at most one.
We therefore break up a flip into transfers of one unit each.
We represent $x$ by two shared amounts $x$ and $S-x$, for a suitably chosen integer $S$.
Each switch also has two private amounts, one full and the other empty in an encoded state.
Which of the two is full tells us the value of the bit.
In the simplest case, we fill the empty one from the first shared amount and then empty the other into the second shared amount.

For a while both private amounts may be full, so we can no longer read off the bit in this way. Transfers at other switches may also intervene.
We use two transfer rules at each switch, one for each bit value, and remember the last rule used there, starting with the rule for the initial bit.
The thresholds in the rules are chosen so that a switch can change its rule only when both private amounts are nearly full.
Their sum then exceeds its initial value by more than $S/2$.
As these excesses are nonnegative and sum to at most $S$, at most one switch at a time can be in this situation (\cref{sec:hard-resource}).

We finally pass from \prob{Unit-Transfer Reconfiguration} to \prob{Token Sliding}.
We store each amount as the number of tokens missing from a maximum
independent set of a path.
For each switch, we add two vertices called hubs, one for each transfer rule.
Deleting all hubs leaves one component, or region, for each amount.
Sliding a token through a hub from one
region to another transfers one unit of deficit in the opposite
direction. The thresholds are enforced by the choice of the neighbors of the hub, all of which must be vacant when the hub is occupied.

As can be seen in \cref{fig:switch-graph}(a), each switch subgraph attaches to the same two vertices, namely the first vertices of the two shared paths.
For each switch we obtain a width-two decomposition with a bag containing both vertices.
We can thus join all these decompositions at a common bag consisting of the two vertices.
A triangle gives the lower bound of two, and the construction takes polynomial time (\cref{sec:hard-physical,sec:hard-width}).

\subsubsection{\prob{Token Jumping}}

\paragraph{Graphs of treewidth at most two.}
Although a token-jump preserves the number of tokens, our algorithm starts by trying to increase this number.
Recall that, by Kami\'nski et al.~\cite{Kaminski2012}, for $k\geq 1$ we may equivalently use single-token additions and removals with lower bound $t=k-1$.
Once we reach a set of size $s$, we can afford to remove $q=s-t$ tokens before having to add one.
We call $q$ the number of \emph{extra tokens}.

In fact, any two independent sets with at least $L=3\lceil\log_2(n+1)\rceil$ extra tokens belong to the same component under $\ttTAR$ (\cref{lem:tj2-threshold}).
The threshold follows from a theorem of de Berg, Jansen, and Mukherjee~\cite{deBergJansenMukherjee2018} on token addition and removal for independent sets of the same size, together with an explicit pathwidth bound for graphs of treewidth at most two~\cite{BodlaenderGilbertHafsteinssonKloks1995}.

Starting at each of $I_s$ and $I_t$, we repeatedly try to reach a set with one more token until we have $L$ extra tokens or cannot enlarge the current set.
If both searches reach the threshold, the answer is yes. If just one does, the answer is no. If both stop below the threshold at different sizes, the answer is also no. Suppose, however, that both searches stop below the threshold at sets of the same size.
Even if the two sets are different, they may well be largest sets of the same component.

For each component we record the union and the intersection of its largest sets.
To see what these two sets fail to tell us, consider a graph consisting of a single edge $uv$, with lower bound zero.
Its two largest independent sets are $\{u\}$ and $\{v\}$.
The empty set contains their intersection and is contained in their union, yet it misses $uv$, which both largest sets meet.
We therefore also record the edges met by every largest set.
An independent set \emph{fits} the record if it satisfies all three conditions.

We show in \cref{lem:tj2-structure} that the record together with the maximum size $s$ determines the component.
Given a set of size $s$ fitting the record, we cannot simply assume that it belongs to the component.
We can, however, conclude that it cannot be enlarged and that every set of size $s$ reachable from it still fits the record.

The argument is simpler for bipartite graphs.
Let $(P,Q)$ be a bipartition and imagine that initially we occupy all vertices of $P$.
We can describe any independent set by the vertices removed from $P$ and those added to $Q$.
To add a vertex of $Q$, we must have removed all its neighbors in $P$.
The changes thus form an \emph{ideal} in the order given by these requirements.
Taking the union and intersection of two ideals preserves the sum of the sizes of the corresponding independent sets.
Using this identity we show that, if a set can be enlarged, it can be enlarged by a monotone sequence, i.e., one in which each vertex changes occupancy at most once.
Lokshtanov and Mouawad~\cite{LokshtanovMouawad2019} proved the equivalent assertion for vertex covers.

For graphs of treewidth at most two, even with just one extra token, we may have to occupy a vertex temporarily and vacate it again (see \cref{fig:tj2-chain}).
We argue by induction, separating the graph at one or two vertices.
Suppose, for instance, that two parts must each lose a token to make a cut vertex available.
Placing a token on the cut vertex compensates for only one of these losses.
In the two-vertex case we choose the terminals $a,b$ so that on one side, after deleting $ab$ if present, we have a bipartite graph containing an even $a,b$-path.
Thus $a$ and $b$ belong to the same color class.
Taking this class as $Q$, we see that moving up in the order on the interior can only remove tokens from the neighbors of $a$ and $b$.
Consequently, once a terminal is available on this side, it remains available (\cref{sec:tj2-bip,sec:tj2-split}).

For the algorithm we need to decide whether we can enlarge the current set without listing all the sets reachable from it.
If an enlargement is possible, \cref{lem:tj2-structure} gives a chain of monotone sequences between sets of size $s$ followed by one addition.
It suffices to search for orders that pair removals with adjacent
additions, leaving the final addition unmatched when we grow.
Before this last addition, the number of removals whose matched additions are still pending is exactly the number of tokens lost.
A dynamic program stores this load between changes at bag vertices,
using typical sequences~\cite{bk1996,bjt2023} to compress the possible load profiles.
This gives a $2^{O(q)}n^{O(1)}$ test for a single matched order
(\cref{lem:tj2-order,lem:tj2-dp}). Starting with the record of the
current set alone, we use the test to look for growth and otherwise
relax the record with the size-$s$ endpoints it finds. The chains
ensure that we eventually detect growth or recover the true record
(\cref{sec:tj2-comparison}).

Even when the test succeeds, its matched order may start at a fitting set which we do not know how to reach.
We therefore go back to the proof by induction to construct a reachable larger set.
We first arrange the tokens outside the part to be enlarged and keep them fixed during the enlargement (\cref{sec:tj2-algorithm}).
Since we only run the test for $q<L=O(\log n)$, the algorithm runs in polynomial time.

\paragraph{Graphs of treewidth three.}
We reduce from \prob{st-Conn}$(S_3)$, which is
$\mathsf{PSPACE}$-complete by Gopalan et al.~\cite{Gopalan2009}.
Given two satisfying assignments $s,t$ of a $3$-CNF formula (possibly with constants and repeated variables), we are asked whether we can transform $s$ into $t$ by changing one variable at a time while keeping the formula satisfied.

Suppose we check the clauses one at a time.
If a variable can change between two checks, we may end up checking different clauses under different assignments.
Following Abbas et al.~\cite{Abbas2026}, we use a clock and assign each literal occurrence a turn at which it can be checked.
In their treewidth-four construction there is one copy of the variables.
We use two copies, with assignments $\alpha$ and $\beta$.
The first can change only at one end of the clock, denoted by $0$, and the second only at the other end, denoted by $D$.
Following their terminology we call a trip from one end to the other a \emph{passage}.

Suppose now that a single flip takes a satisfying assignment $\alpha$ to another one $\beta$.
We start at $0$ with both copies equal to $\alpha$ and change the first to $\beta$.
We go to $D$ with $(\beta,\alpha)$, change the second copy to $\beta$ and return to $0$ with $(\beta,\beta)$.
On either passage the two assignments are fixed, both satisfy the formula and they differ in at most one variable.
This is precisely the condition $\Phi$ we check on each passage.
We express the last requirement by forbidding, for each pair of coordinates, the four ways in which the copies can disagree at both coordinates.
We number the literal occurrences of $\Phi$ in clause order and assign occurrence $p$ to turn $2p$ (\cref{sec:tj3-source}).

The clock uses pairs of vertices.
With $1$ for an occupied vertex and $0$ for an empty one, a forward turn takes a clock pair through $10\to11\to01\to00\to10$.
Each forward turn adds one to the count and each backward turn subtracts one.
We read the count at pattern $10$.
An exclusion gadget blocks a clause check when the pair it monitors has a prescribed count.

What prevents a token from simply jumping past a restriction intended for token-slides?
Observe that a jump between two maximum independent sets must be a slide.
Indeed, if the two vertices involved were nonadjacent, we could add the new vertex before removing the old one.
We apply this observation to an auxiliary graph $\widehat G$ obtained from $G$ by adding one edge in each exclusion gadget.

In $\widehat G$, the upper bound on the number of tokens inside each gadget drops by one when both its terminals are occupied.
Summing the local bounds gives an upper bound of $k$ tokens, attained by the initial set $I_s$.
Moreover, a first jump violating an added edge would have to occupy a vertex with two occupied neighbors in $G$, only one of which could be vacated by the jump.
Consequently, along any sequence from $I_s$ in $G$, all jumps are slides in $\widehat G$ and all local bounds hold with equality.
We do not need $I_s$ to be a maximum independent set of $G$ (\cref{sec:tj3-gadgets,lem:tj3-saturation}).

When all these bounds hold with equality, the clock pairs go through their four patterns in order or retrace their steps.
All pairs complete a turn before any starts the next (\cref{sec:tj3-clock}).
Since the same pattern $10$ recurs after every turn, we need a separate way of recovering the count.
For this we use a counter which records progress by the number of adjacent pairs of unequal bits in a word of occupancy bits.

For each variable the corresponding clock pair serves as the input to a gadget.
Its output count normally advances with the input count.
As in Abbas et al.~\cite{Abbas2026}, the difference between the two counts, which we call the offset, stores the bit.
A separate route through the
gadget changes just the output count. An interval counter opens
that route only at the permitted end of the clock.
A clause gadget uses the same idea, but its route is open from the turn of its first occurrence to that of its last.
On a passage from $0$ to $D$, the clause input must reach $D$, whereas the output can reach at most $D-1$.
In fact, the bounds on the output heights force the clause offset to be nonnegative at $0$ and negative at $D$, so it must decrease at least once along the way.

This decrease is the clause check. It requires occupying a common vertex $r$.
Away from the ends of the clock, occupying $r$ forces the variable inputs and outputs into the pattern where their counts can be read.
The clause interval and
the gadgets excluding odd turns leave only turns $2p$ for its own
occurrences $p$. At that turn the output count for the variable
is $2p+\gamma$, where $\gamma$ is its bit.
If the literal is positive, its exclusion gadget bars $r$ at count $2p$. For a negative literal it bars $r$ at count $2p+1$.
In either case the test is blocked exactly when the literal is false. Other occurrences use disjoint pairs of counts, and hence
do not block this test (\cref{sec:tj3-gadgets,sec:tj3-clock,sec:tj3-correct}).
Abbas et al.~\cite{Abbas2026} restrict variable changes and test clauses in the same way.

We can now simulate the flip from $\alpha$ to $\beta$ described above by choosing a true occurrence of each clause on each passage.
Conversely, in an arbitrary sequence of token-jumps the clock may turn back any number of times.
We ignore excursions returning to the same end and consider only passages to the opposite end.
Bounds on the output counts force variable offsets to be Boolean on such trips, and every clause must be checked there.
Two successive passages meeting at $D$ have the first assignment in common, since only the second copy can change there.
Similarly, at $0$ they have the second assignment in common.
If the clock never reaches $D$, the second copy never changes and $s=t$. Otherwise, as $I_s$ and $I_t$ encode $(s,s)$ and $(t,t)$ at turn zero, respectively, the passages give a walk of satisfying assignments from $s$ to $t$ (\cref{sec:tj3-correct}).

Finally, we give bags of size at most four for $G$, joining the
gadget decompositions where they share terminals and test vertices.
A counter contains a $K_4$ minor, so the width is exactly three.
Both $G$ and its decomposition are constructed in polynomial time
(\cref{sec:tj3-width}).

\section{Preliminaries}\label{sec:preliminaries}

In this section, we introduce the terminology, notation and conventions used throughout the paper.
For graph terminology and notation not defined here, we refer readers to~\cite{Diestel2025}.

We use $V(G)$ and $E(G)$ to denote the sets of vertices and edges of a (simple, undirected) graph $G$, respectively.
For distinct vertices $x_0,\ldots,x_m$, we write $x_0x_1\cdots x_m$ for the path with edges $x_{i-1}x_i$ for $1\le i\le m$; in particular, $uv$ denotes an edge.
The \emph{independence number} of $G$ is the maximum size of an independent set in $G$.

A \emph{state} is an independent set $X\subseteq V(G)$ whose vertices are occupied by indistinguishable tokens.
A \emph{move} replaces an occupied vertex $x\in X$ by an unoccupied vertex $y$ such that $(X\setminus\{x\})\cup\{y\}$ is independent.
It is a \emph{token-jump} in general, and a \emph{token-slide} if, in addition, $xy\in E(G)$.
Under $\ttTS$ (respectively, $\ttTJ$), a sequence from $I_s$ to $I_t$ is a finite sequence of states starting at $I_s$ and ending at $I_t$ in which consecutive states differ by one token-slide (respectively, one token-jump).
We call $I_s$ and $I_t$ the \emph{endpoints} of the instance and write $k=|I_s|=|I_t|$.
Since every move is reversible, reversing a sequence from $I_s$ to $I_t$ gives a sequence from $I_t$ to $I_s$.
We say that $Y$ is \emph{reachable} from $X$ by steps of a given kind if a finite, possibly empty, sequence of such steps transforms $X$ into $Y$.
Such steps include token-slides, token-jumps and the steps defined in \cref{sec:pspace}.

A \emph{tree decomposition} of $G$ consists of a tree with a \emph{bag} assigned to each node~\cite{RobertsonSeymour1986}.
Each bag is a subset of $V(G)$.
For each vertex of $G$, the nodes whose bags contain it must form a nonempty subtree.
For each edge of $G$, some bag must contain both ends.
The \emph{width} of the decomposition is the largest bag size minus one.
The \emph{treewidth} of $G$, denoted by $\tw(G)$, is the least nonnegative integer $w$ such that $G$ has a tree decomposition of width at most $w$.
A \emph{path decomposition} is a tree decomposition whose underlying tree is a path.
The \emph{pathwidth} of $G$, denoted by $\pw(G)$, is the least nonnegative integer $w$ such that $G$ has a path decomposition of width at most $w$.

\section{\prob{Token Sliding} on graphs of treewidth two}\label{sec:pspace}
In this section, we prove that \prob{Token Sliding} is $\mathsf{PSPACE}$-complete on graphs of treewidth exactly two, even when a width-two tree decomposition is provided.
For hardness, we reduce from the two-color oriented version of \prob{Subway Shuffle} defined in \cref{sec:hard-source}.
Our reduction maps each instance $\mathcal S$ in the hard family specified in \cref{sec:hard-source} to an instance $(G_{\mathcal S},I_s,I_t)$ of \prob{Token Sliding}.
We first construct an instance of \prob{Subway Shuffle Reconfiguration} by adding an oppositely directed copy of the marked edge $e$.
We encode each of its two configurations by a state of the switch system and simulate the switch operations by transfers of one unit.
We then realize these transfers by token-slides in $G_{\mathcal S}$.
For a restricted instance $\mathcal S$, defined in \cref{sec:hard-source}, \cref{lem:source,lem:hard-switch-iff,lem:hard-resource-iff,lem:hard-physical-iff} relate consecutive instances in the chain that starts at $\mathcal S$, passes through the constructed instances of \prob{Subway Shuffle Reconfiguration}, \prob{Switch Reconfiguration}, and \prob{Unit-Transfer Reconfiguration}, and ends at $(G_{\mathcal S},I_s,I_t)$.
Each of these lemmas shows that the two instances it relates have the same answer, so the reduction is correct on restricted instances.
The problems \prob{Switch Reconfiguration} and \prob{Unit-Transfer Reconfiguration} are defined in \cref{sec:hard-switch,sec:hard-resource}, respectively.
The final step gives a width-two tree decomposition and a matching lower bound, and bounds the construction time.

\subsection{From \prob{Subway Shuffle} to \prob{Subway Shuffle Reconfiguration}}\label{sec:hard-source}
In this subsection, we construct an instance of \prob{Subway Shuffle Reconfiguration} from a given instance of \prob{Subway Shuffle} by adding an oppositely directed copy of the marked edge with the same color.
We need this construction for the first step in the reduction to \prob{Token Sliding}.
We first state both problems and the two restrictions that define a restricted instance, and check that the known hard instances satisfy these restrictions.
We then describe the construction.
Finally, we show in \cref{lem:source} that, under these restrictions, the target configuration is reachable exactly when a token can cross the marked edge in the original puzzle.

Our reduction to \prob{Token Sliding} uses two-color oriented \prob{Subway Shuffle}~\cite[Problem~3]{Brunner2020b}.
The puzzle graphs used in our reduction have no loops.
Tokens move on a directed graph $D$ with a marked edge $e$.
Let $\mathcal C=\{\text{orange},\text{purple}\}$ be the set of colors.
Each edge $a$ has a fixed color $\chi(a)\in\mathcal C$.
The initial placement $\tau$ records the color of the single token at each occupied vertex and assigns $\bot$ to the vacancy.
Tokens of the same color are indistinguishable.
We write $(D,\tau)$ for the initial configuration.

A token may move forward along an edge of its color into the vacancy.
The move reverses that edge and leaves the token's former vertex vacant.
Each edge keeps its identity, endpoints, and color.
We call the moves just described \emph{puzzle moves}.
Every puzzle move is reversible, since moving the same token back along the reversed edge restores the previous configuration.

\defprob{\prob{Subway Shuffle}}
{A tuple $\mathcal S=(D,\chi,\tau,e)$ consisting of a planar directed graph $D$, a map $\chi\colon E(D)\to\mathcal C$ assigning a color to each edge, an initial token placement $\tau\colon V(D)\to\mathcal C\cup\{\bot\}$ with exactly one vacancy, and a marked edge $e\in E(D)$.
Each vertex is incident with at most three edges in total.
At most two of these edges have the same color.}
{Starting from $(D,\tau)$, is there a finite sequence of legal moves in which a token crosses $e$?}

\defprob{\prob{Subway Shuffle Reconfiguration}}
{An initial configuration $B_s=(D_s,\tau_s)$ and a target configuration $B_t=(D_t,\tau_t)$ on the same underlying planar graph, possibly with parallel edges.
Each edge has the same identity and color in both configurations.
The configurations may differ in edge directions and token placements.
Each placement has exactly one vacancy.}
{Is there a finite sequence of legal moves that takes $B_s$ to $B_t$?}

For an instance $\mathcal S=(D,\chi,\tau,e)$, let $c$ and $\ell$ be the tail and head of $e$ in $D$.
We call $\mathcal S$ \emph{restricted} if $\tau(\ell)\ne\chi(e)$ and $e$ is the only edge of color $\chi(e)$ incident with $\ell$ in $D$, and the reduction uses only such instances.

The $\mathsf{PSPACE}$-hardness proof of Brunner et al.~\cite{Brunner2020}, in its marked-edge form~\cite{Brunner2020b}, uses instances that satisfy both conditions.
In the earlier construction~\cite[Figure~6(a)]{Brunner2020}, $\ell$ initially holds an orange token.
Exactly two purple edges are incident with $\ell$.
One is $e=c\to\ell$, and the other points away from $\ell$.
Brunner et al.~\cite[footnote~2]{Brunner2020b} mark $e$ and delete the other purple edge together with its head.
Thus, $e$ is the only purple edge incident with $\ell$ in $D$.

We obtain $D_s$ from $D$ by adding a new edge $e'=\ell\to c$.
We extend $\chi$ by setting $\chi(e')=\chi(e)$.
We can draw $e'$ alongside $e$ without crossings, so $D_s$ is planar.
The move rule remains the same.
The degree bounds for \prob{Subway Shuffle} apply only to $D$.

\begin{figure}[ht]
\centering
\iftypesetpaper
\begin{adjustbox}{max width=\textwidth}
\begin{tikzpicture}[>=stealth,font=\small,label distance=1.8pt,
    site/.style={ts hub,font=\small\bfseries},
    orangeToken/.style={site,fill=orange!35},
    purpleToken/.style={site,fill=violet!65!black,text=white},
    arc/.style={draw=violet!90!black,line width=1.35pt}]
\foreach \offset/\direction/\name in {0/->/{(a) Part of the initial configuration $B_s$},7.55/<-/{(b) Part of the target configuration $B_t$}}{
  \begin{scope}[xshift=\offset cm]
    \node[orangeToken,label=below:$\ell$] (l) at (0,0) {O};
    \node[orangeToken,label=below:$c$] (c) at (2.50,0) {O};
    \node[purpleToken,label=below:$d$] (d) at (5,.56) {P};
    \draw[arc,\direction] (c) -- node[below,text=black] {$e$} (l);
    \draw[arc,->] (d) -- node[below,text=black] {$f$} (c);
    \draw[arc,\direction,dashed] (l) to[bend left=32] node[above,text=black] {$e'$} (c);
    \node at (2.50,-1.16) {\name};
  \end{scope}
}
\end{tikzpicture}
\end{adjustbox}
\fi
\caption[The marked edge and its copy]{The two panels show parts of $B_s$ and $B_t$.
The three vertices and solid arrows in (a) are redrawn from Brunner et al.~\cite[Figure~6(a)]{Brunner2020}.
In (a), the solid purple arrows are $f=d\to c$ and $e=c\to\ell$.
Both panels omit the other original edges incident with $d$, $c$, or $\ell$.
The dashed edge $e'$ gives $c$ a third purple edge in $D_s$.
Only $e$ and $e'$ change direction in (b).
The letters O and P denote orange and purple tokens.}
\label{fig:marked-edge}
\end{figure}
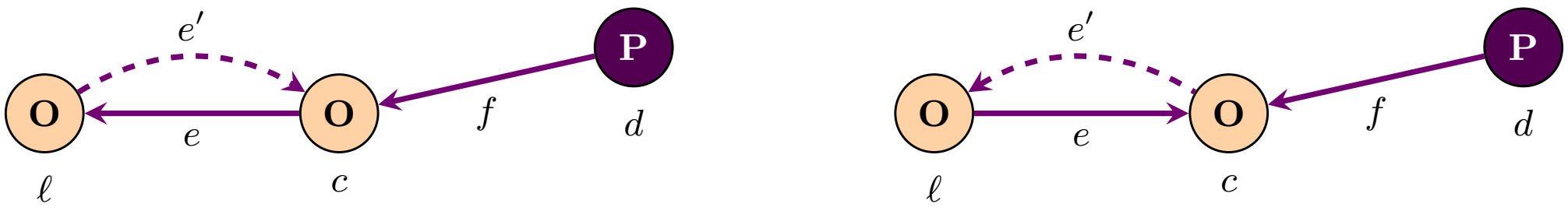

Let $D_t$ be obtained from $D_s$ by reversing only $e$ and $e'$.
The initial configuration is $B_s=(D_s,\tau)$, and the target configuration is $B_t=(D_t,\tau)$.
\Cref{fig:marked-edge} compares the two configurations near the marked edge.

The next lemma shows that, for each restricted instance of \prob{Subway Shuffle}, a token can cross $e$ in the original puzzle exactly when $B_t$ is reachable from $B_s$ in the constructed reconfiguration instance.

\begin{lemma}\label[lemma]{lem:source}
Let $\mathcal S$ be a restricted instance of \prob{Subway Shuffle}, and let $(B_s,B_t)$ be the instance of \prob{Subway Shuffle Reconfiguration} constructed from it.
Then $\mathcal S$ is a yes-instance if and only if $(B_s,B_t)$ is a yes-instance.
\end{lemma}
\begin{proof}
For the forward direction, the idea is to undo all moves preceding the first crossing of $e$ while leaving both $e$ and $e'$ reversed.\footnote{%
The same idea appears in earlier reductions.
In their constraint-logic reduction, Hearn and Demaine~\cite{HearnDemaine2005} record an edge reversal by reversing four edges, which remain reversed when the preceding moves are undone.
Ani et al.~\cite{Ani2023} use it for reversible gadgets by changing the state of an added gadget at the goal before reversing the preceding moves.}
For the converse, we use the two conditions at $\ell$ to show that no sequence from $B_s$ can use $e'$ before $e$.
\begin{itemize}
\item[($\Rightarrow$)] Since $\mathcal S$ is a yes-instance, it admits a puzzle sequence that crosses $e$.
Starting from $B_s$, we follow that sequence through its first crossing of $e$.
The same token can immediately return along $e'$.
These two moves restore the placement just before the crossing, including the position of the vacancy.
Only $e$ and $e'$ have changed direction.
The preceding moves can now be undone in reverse order, since each is reversible and none uses $e$ or $e'$.
The resulting configuration is $B_t$.
\item[($\Leftarrow$)] Every sequence from $B_s$ to $B_t$ must use one of $e,e'$.
The moves before the first such use are legal from $(D,\tau)$ in $\mathcal S$.
Initially, $\tau(\ell)\ne\chi(e)$.
During this prefix, a token of color $\chi(e)$ could enter $\ell$ only along $e$ in the original puzzle, and the prefix does not use $e$.
Thus, $\ell$ still has no token of color $\chi(e)$.
The first use cannot be a move along $e'$ from $\ell$ to $c$, so it crosses $e$ in $\mathcal S$.\qedhere
\end{itemize}
\end{proof}

\subsection{Encoding puzzle moves by switches}\label{sec:hard-switch}
In this subsection, we follow Brunner~\cite{Brunner2021} in tracking the vacancy as it moves through gadgets.
We first define switch systems and their operations, then assign switches and addresses to the vertices and edges of $D_s$ to encode $B_s$ and $B_t$.
Finally, for a restricted instance, we show in \cref{lem:hard-switch-iff} that the constructed instances of \prob{Subway Shuffle Reconfiguration} and \prob{Switch Reconfiguration} have the same answer.

A \emph{switch system} has $N_{\mathrm{sw}}$ switches indexed by $1,\ldots,N_{\mathrm{sw}}$.
Switch $i$ stores a bit $z_i\in\{0,1\}$.
Its nonnegative integer parameters $a_i,b_i,M_i$ satisfy $M_i+a_i+b_i=S$ and $2(M_i-2)>S$ for a common integer $S$ (since $S\ge M_i$, these conditions give $M_i\ge 5$, so $S\ge 5$).
For bit $\beta\in\{0,1\}$, switch $i$ uses the address pair $P_i^\beta$.
Its \emph{upper pair} and \emph{lower pair} are, respectively,
\begin{equation}\label{eq:switch-pairs}
 P_i^0=\{M_i+a_i-1,M_i+a_i\},\qquad P_i^1=\{a_i,a_i+1\}.
\end{equation}
A \emph{switch state} $\sigma=(x,z)$ consists of an integer address $x$ and a binary vector $z=(z_1,\ldots,z_{N_{\mathrm{sw}}})$.
For each switch $i$, the entry $z_i$ is its current bit.
In \cref{sec:hard-switch,sec:hard-resource}, we call a switch state simply a state.
A \emph{switch operation}, or simply an \emph{operation}, at switch $i$ takes $(x,z)$ to $(x',z')$ if and only if $x\in P_i^{z_i}$, $x'\in P_i^{z'_i}$, and $z'_j=z_j$ for all $j\ne i$.
If $z'_i=z_i$, the address may change or stay fixed.
An operation that changes $z_i$ is a \emph{switch crossing}, or simply a crossing.
It goes \emph{down} from bit zero to one and \emph{up} from one to zero.

\defprob{\prob{Switch Reconfiguration}}
{A switch system and two switch states whose addresses lie in $\{0,\ldots,S\}$.}
{Is the second state reachable from the first by switch operations?}
Unlike reconfiguration in the sense of Ani et al.~\cite{Ani2023}, where only the target states of the gadgets are prescribed, the target address is part of the input.

We now specify a switch system $\Sigma_{\mathcal S}$ for $D_s$.
Let $n=|V(D_s)|=|V(D)|$ and $m=|E(D_s)|=|E(D)|+1$.
Two vertex-color switches per vertex and two edge switches per edge give $N_{\mathrm{sw}}=2n+2m$.
The \emph{center} of a vertex is the upper pair shared by its two vertex-color switches.
The lower addresses of each such switch are the \emph{ports} of its color at that vertex.

At $c$, as many as three edges of color $\chi(e)$ may have to share two ports after we add $e'$.

We order the edges by interchanging $e$ with the first input edge if necessary and appending $e'$ at the end.
At each vertex, the first incident edge of each color uses the first port of that color, and all later edges of that color use the second.
Thus, the marked edge uses the first port of its color at both ends.
The original edges of a given color at a vertex use distinct ports, since there are at most two of them.
At $\ell$, the marked edge and its copy use different ports, each used by just one edge.
At $c$, the copy $e'$ uses the second port, which we denote by $q$.
If an original edge $f$ also uses $q$, its other end differs from $\ell$, since $e$ was the only edge of its color at $\ell$.

The \emph{midpoint} of an edge is the upper pair shared by its two edge switches.
Each edge switch uses the port at its end as one of its lower addresses.
If $f$ shares $q$ with $e'$, their switches at $c$ have the same lower pair but different midpoints.

We take $S=80(n+m+2)$.
We number the vertex-color switches from $1$ to $2n$ in vertex order, orange before purple, and the remaining switches in edge order.
We fix the order of the two ends of each edge, so their indices do not change when the edge reverses.
Vertex-color switch $j$ has $P_j^1=\{5j,5j+1\}$ in port order.
An edge switch $i$ has $P_i^1=\{5j-1,5j\}$ at the first port of $j$ and $P_i^1=\{5j+1,5j+2\}$ at the second.
Thus, $P_i^1$ and $P_j^1$ meet only at the assigned port.

We number the centers in vertex order, followed by the midpoints in edge order, from $1$ to $n+m$.
If switch $i$ uses the center or midpoint numbered $r$, then $P_i^0=\{S-5r-1,S-5r\}$.
For a switch with larger upper address $H$ and smaller lower address $\alpha$, the choices $a_i=\alpha$, $M_i=H-\alpha$, and $b_i=S-H$ give \cref{eq:switch-pairs}.
The lower addresses are at most $10n+2$, and $H\ge S-5(n+m)$.
Thus, $M_i\ge S-5(n+m)-(10n+2)>S/2+2$.
The lower addresses of the $j$th vertex-color switch and the edge switches at its ports all lie in $\{5j-1,\ldots,5j+2\}$.
These intervals are disjoint for distinct $j$.
Successive upper pairs start five units apart, with the smallest upper address $S-5(n+m)-1>10n+2$.

In a state $(x,z)$ encoding a puzzle configuration, $x$ is the smaller address at the center of the vacant vertex.
For a vertex-color switch $i$, we have $z_i=1$ exactly when its vertex holds a token of its color.
For an edge switch $i$, we have $z_i=1$ exactly when the edge points toward its assigned end.
The states $\sigma_s$ and $\sigma_t$ encoding $B_s$ and $B_t$, respectively, differ only in the four bits of $e$ and $e'$.
Intermediate states of a sequence of operations need not encode puzzle configurations.
The next lemma shows that, for each restricted instance $\mathcal S$, $(B_s,B_t)$ is a yes-instance of \prob{Subway Shuffle Reconfiguration} if and only if $(\Sigma_{\mathcal S},\sigma_s,\sigma_t)$ is a yes-instance of \prob{Switch Reconfiguration}.

\begin{lemma}\label[lemma]{lem:hard-switch-iff}
Let $\mathcal S$ be a restricted instance of \prob{Subway Shuffle}, and let $(B_s,B_t)$ be the instance of \prob{Subway Shuffle Reconfiguration} constructed from it.
Then $(B_s,B_t)$ is a yes-instance if and only if $(\Sigma_{\mathcal S},\sigma_s,\sigma_t)$ is a yes-instance of \prob{Switch Reconfiguration}.
\end{lemma}
\begin{proof}
To prove the forward direction, we simulate each puzzle move by four switch crossings.
For the converse direction, we first show that some configuration reachable from $(D,\tau)$ has a token of color $\chi(e)$ at $\ell$, since otherwise the switches on $e'$ keep their initial bits whenever the address is at a center, and then exchange the labels $e$ and $e'$ and reverse the resulting sequence of puzzle moves.

\begin{itemize}
\item[($\Rightarrow$)] Since $(B_s,B_t)$ is a yes-instance of \prob{Subway Shuffle Reconfiguration}, there is a sequence of puzzle moves from $B_s$ to $B_t$.
Suppose that a token moves along an edge $a$ from $u$ to the vacant vertex $v$.
Starting at the center of $v$, we cross the vertex-color switch for $\chi(a)$ to the port assigned to $a$.
We cross the edge switches of $a$ at $v$ and $u$ in turn, passing through its midpoint to its port at $u$.
Finally, we cross the vertex-color switch for $\chi(a)$ at $u$ to the smaller address at its center.
The four bits initially read $0,1,0,1$ because $v$ is vacant, $a$ points to $v$, and $u$ holds a token of color $\chi(a)$.
Each port belongs to both required lower pairs, and the edge switches share their upper pair.
Hence, all four crossings are legal and the new state encodes the resulting configuration.
Applying these four crossings to each move in turn transforms $\sigma_s$ into $\sigma_t$ by a sequence of legal switch operations.
\Cref{fig:four-crossings} illustrates the four crossings when a purple token moves along $e$ from $c$ to $\ell$.

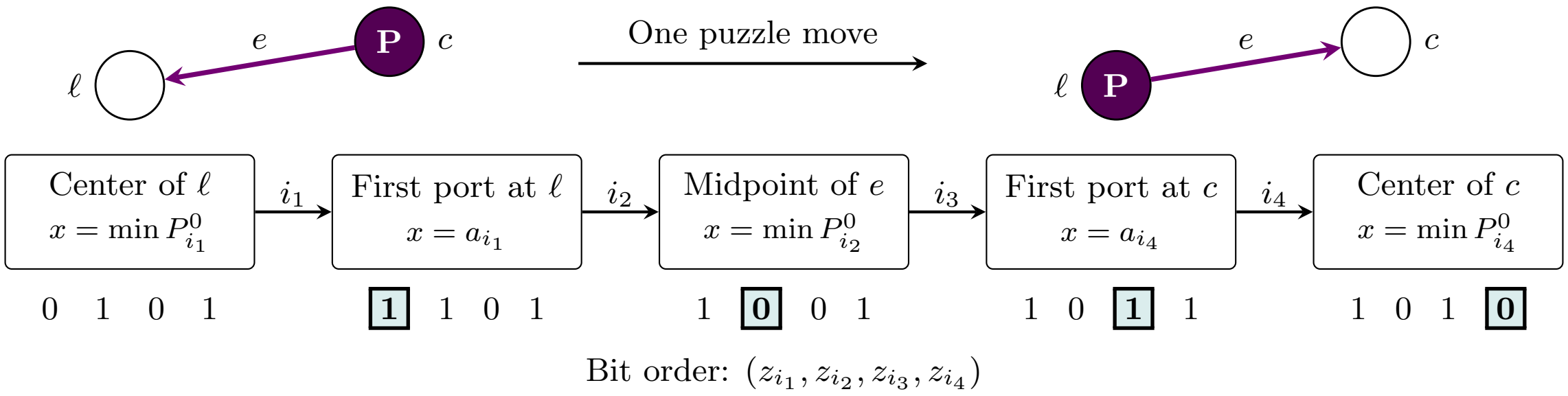
\begin{figure}[ht]
\centering
\iftypesetpaper
\begin{adjustbox}{max width=\textwidth}
\begin{tikzpicture}[font=\small,>=stealth,
    puzzle/.style={ts hub,fill=white,font=\small\bfseries},
    purple/.style={puzzle,fill=violet!65!black,text=white}]
\setlength{\fboxsep}{2pt}
\setlength{\fboxrule}{1pt}
\newcommand{\flipbit}[1]{\fcolorbox{black}{teal!14}{\bfseries #1}}
\node[puzzle,label=left:$\ell$] (head) at (0,1.96) {};
\node[purple,label=right:$c$] (tail) at (2.50,2.38) {P};
\draw[->,violet!90!black,line width=1.35pt] (tail) -- node[above,text=black] {$e$} (head);
\node[purple,label=left:$\ell$] (newhead) at (9.50,1.96) {P};
\node[puzzle,label=right:$c$] (newtail) at (12,2.38) {};
\draw[->,violet!90!black,line width=1.35pt] (newhead) -- node[above,text=black] {$e$} (newtail);
\draw[->,thick] (4.32,2.17) -- node[above] {One puzzle move} (7.68,2.17);
\foreach \j/\name/\addr/\bits in {
  0/{Center of $\ell$}/{\min P_{i_1}^0}/{0 1 0 1},
  1/{First port at $\ell$}/{a_{i_1}}/{\flipbit{1} 1 0 1},
  2/{Midpoint of $e$}/{\min P_{i_2}^0}/{1 \flipbit{0} 0 1},
  3/{First port at $c$}/{a_{i_4}}/{1 0 \flipbit{1} 1},
  4/{Center of $c$}/{\min P_{i_4}^0}/{1 0 1 \flipbit{0}}}{
  \node[ts box,minimum width=24mm,minimum height=11mm,align=center] (s\j) at (3.15*\j,.74) {\name\\[1pt]{\footnotesize $x=\addr$}};
  \node at (3.15*\j,-.19) {\makebox[17mm][s]{\spaceskip=3pt plus 1fil\relax\bits}};
}
\foreach \i/\j in {0/1,1/2,2/3,3/4}
  \draw[->,thick] (s\i) -- node[midway,above,inner sep=1pt] {$i_{\j}$} (s\j);
\node at (6.30,-.81) {Bit order: $(z_{i_1},z_{i_2},z_{i_3},z_{i_4})$};
\end{tikzpicture}
\end{adjustbox}
\fi
\caption[Four switch crossings for one puzzle move]{The purple token moves from $c$ to $\ell$, and the address $x$ moves the other way.
The purple vertex-color switches at $\ell$ and $c$ have indices $i_1$ and $i_4$, respectively.
The switches of $e$ at these ends have indices $i_2$ and $i_3$, respectively.
Each crossing flips the boxed bit.
Only the first and last states encode puzzle configurations.}
\label{fig:four-crossings}
\end{figure}

\item[($\Leftarrow$)] Suppose that $\sigma_t$ is reachable from $\sigma_s$ by switch operations.
We first find a configuration reachable from $(D,\tau)$ with a token of color $\chi(e)$ at $\ell$, and then use an exchange of the labels $e$ and $e'$ together with reversal of puzzle moves to show that $B_t$ is reachable from $B_s$.
Suppose, for a contradiction, that no configuration reachable from $(D,\tau)$ has a token of color $\chi(e)$ at $\ell$.
To simplify a sequence of operations starting at $\sigma_s$, we first arrange that every crossing has a port at one end and the smaller address of a center or midpoint at the other.
Let $\pi\colon\mathbb Z\to\mathbb Z$ map the larger address at each center or midpoint to the smaller one.
In the lower pair of each edge switch, $\pi$ maps both addresses to the assigned port.
It fixes all remaining addresses.
The upper pairs are disjoint from the lower pairs, and within $\{5j-1,\ldots,5j+2\}$ the only possible changes are $5j-1\mapsto 5j$ and $5j+2\mapsto 5j+1$.
Thus, even at $q$, the map is well defined.
For every switch $i$ and bit $\beta$, if $x\in P_i^\beta$, then $\pi(x)\in P_i^\beta$.
Replacing $(x,z)$ by $(\pi(x),z)$ therefore preserves each operation and fixes both $\sigma_s$ and $\sigma_t$.

We delete steps that leave the state unchanged.
Since only the lower pairs of vertex-color switches have images under $\pi$ with two distinct addresses, each remaining operation that preserves the bit moves between the ports of a vertex-color switch with bit one.
We replace it by two crossings of that switch, up to the smaller center address and down to the desired port.
The two crossings restore the bit.
We call a sequence of crossings a \emph{walk} if each of its crossings has a port at one end and the smaller address of a center or midpoint at the other.
Since $\pi$ fixes $\sigma_s$ and $\sigma_t$, the simplification turns every sequence of operations from $\sigma_s$ to $\sigma_t$ into a walk from $\sigma_s$ to $\sigma_t$.
A \emph{center visit} is an occurrence in a walk of a state whose address is the smaller address of a center.

We first consider the part of a walk from $\sigma_s$ before any crossing on $e'$.
\begin{claim}\label[claim]{cl:center-visits}
In every walk from $\sigma_s$, each center visit before the first crossing on $e'$ gives the encoding of a reachable configuration of the original puzzle with $e'$ added in its initial direction.
\end{claim}
\begin{claimproof}
We prove \cref{cl:center-visits} by induction on the number of center visits.
The claim holds at $\sigma_s$.
Between two successive center visits, we repeatedly cancel two consecutive crossings whenever the second restores the state before the first, which preserves the states at both visits.
Each port belongs to at most one original edge of its color.
If any crossings remain, the first takes the address from the center of the vacant vertex to a port.
The next crossing cannot undo the first, so it leads from this port to the midpoint of an original edge that uses this port.
The switch of that edge at this port must have bit one, so the edge pointed into the vacancy.
From the midpoint, the only crossing that does not undo the preceding one takes the address to the port at the other end of the edge.
No other original edge uses that port, so the next crossing leads to the center of that vertex, which requires the vertex-color bit for the edge color to be one.
This bit has not changed since the preceding center visit, so the vertex already held a token of that color then.
If no crossings remain, the two visits give the same state.
Otherwise, the four crossings simulate a legal puzzle move, as in the forward direction.
\end{claimproof}

\begin{claim}\label[claim]{cl:copy-bits}
If no configuration reachable from $(D,\tau)$ has a token of color $\chi(e)$ at $\ell$, then, in every walk from $\sigma_s$, both switches of $e'$ have their initial bits at every center visit.
\end{claim}
\begin{claimproof}
To prove \cref{cl:copy-bits}, we use strong induction on the number of crossings on $e'$.
If there are no such crossings, neither bit changes.
Otherwise, let $i_c$ and $i_\ell$ index the switches of $e'$ at $c$ and $\ell$, respectively.
Let $j_\ell$ index the vertex-color switch for $\chi(e)$ at $\ell$.
Before the first crossing on $e'$, we have $z_{i_c}=1$ and $z_{i_\ell}=0$.
Only these two switches use the midpoint of $e'$.
A crossing of $i_\ell$ with $z_{i_\ell}=0$ would have to start at the midpoint of $e'$, which has not yet been reached.
Hence, the first crossing on $e'$ uses $i_c$ and takes the address from $q$ to the midpoint.
We show that the address cannot reach a center before returning to $q$ with every bit restored to its value at departure.

At the last center visit before the first crossing on $e'$, the state encodes a reachable configuration of the original puzzle by \cref{cl:center-visits}, so $z_{j_\ell}=0$ by our supposition.
The main difficulty is that the address may reach $q$ along an original edge $f$ and immediately cross $i_c$ without visiting the center of $c$.
We must therefore check that $z_{j_\ell}$ is still zero when the address leaves $q$.
We apply the same cancellations to the segment from that center visit to the departure from $q$.
Before the first crossing on $e'$, the address cannot pass from one original edge to another without visiting a center.
Thus, the reduced segment either goes directly from the center of $c$ to $q$ or follows $f$ from the center of its other end to $q$.
Neither starting vertex is $\ell$.
Among the remaining crossings from that center visit to $q$, only the first changes a vertex-color bit, and it does so at the starting vertex.
Thus, $z_{j_\ell}$ is still zero at $q$.

\begin{figure}[ht]
\centering
\iftypesetpaper
\begin{adjustbox}{max width=\textwidth}
\begin{tikzpicture}[font=\small,>=stealth,
    puzzle vertex/.style={circle,draw,minimum size=6.6mm,inner sep=0pt},
    puzzle edge/.style={->,draw=violet!90!black,line width=1.35pt},
    switch crossing/.style={->,line width=.75pt},
    address/.style={draw,rounded corners=1.8pt,align=center,minimum height=11.6mm,inner xsep=4pt,inner ysep=2pt},
    index/.style={font=\small,inner sep=1pt}]
\node at (2.65,2.87) {\textbf{Initial directions} in \cref*{fig:marked-edge}(a)};
\node[puzzle vertex] (ell) at (.42,1.85) {$\ell$};
\node[puzzle vertex] (c) at (2.65,1.85) {$c$};
\node[puzzle vertex] (d) at (4.88,2.26) {$d$};
\draw[puzzle edge] (c) -- node[midway,below,inner sep=3.5pt,text=black] {$e$} (ell);
\draw[puzzle edge,dashed] (ell) to[bend left=30] node[midway,above,inner sep=1.5pt,text=black] {$e'$} (c);
\draw[puzzle edge] (d) -- node[midway,below,inner sep=3.5pt,text=black] {$f$} (c);
\node[inner sep=0pt] at (10.70,2.26) {
  \renewcommand{\arraystretch}{1.1}
  \begin{tabular}{@{}c@{\hspace{6.5mm}}c@{\hspace{6.5mm}}c@{}}
   \textbf{Vertex} & \textbf{First port} (\cref*{fig:four-crossings}) & \textbf{Second port}\\
   \midrule
   $c$ & $e$ at $a_{i_4}$ & $e'$ and $f$ at $q$\\
   $\ell$ & $e$ at $a_{i_1}$ & $e'$ only
  \end{tabular}};
\node[address,minimum width=30mm] (start) at (1.60,.58)
    {Second port at $c$\\[1pt]{\footnotesize $x=q=a_{i_4}+1$}};
\node[address,minimum width=30mm,right=13.5mm of start] (mid)
    {Midpoint of $e'$\\[1pt]{\footnotesize $x=\min P_{i_c}^0$}};
\node[address,minimum width=30mm,right=13.5mm of mid] (far)
    {Second port at $\ell$\\[1pt]{\footnotesize $x=a_{i_1}+1$}};
\foreach \leftbox/\rightbox/\endpoint in {start/mid/c,mid/far/\ell}{
  \draw[switch crossing] ([yshift=1.15mm]\leftbox.east) -- node[midway,above,index] {$i_{\endpoint}$} ([yshift=1.15mm]\rightbox.west);
  \draw[switch crossing] ([yshift=-1.15mm]\rightbox.west) -- ([yshift=-1.15mm]\leftbox.east);
}
\node[right=16mm of far,inner sep=3pt] (goal) {Center of $\ell$};
\draw[->,densely dashed] (far.east) -- node[midway,above=3pt] {$j_\ell=i_1$}
    node[midway,anchor=center,fill=white,inner sep=.65pt] {$\times$} (goal.west);
\node[below=2mm of start,inner sep=1pt] {$(1,0,0)$};
\node[below=2mm of mid,inner sep=1pt] {$(0,0,0)$};
\node[below=2mm of far,inner sep=1pt] {$(0,1,0)$};
\node[below=2mm,inner sep=1pt] at ([xshift=16mm]far.south east) {Requires $z_{j_\ell}=1$};
\node[below=7.0mm of mid,inner sep=1pt] {Bit order: $(z_{i_c},z_{i_\ell},z_{j_\ell})$};
\end{tikzpicture}
\end{adjustbox}
\fi
\caption[The added edge and the second ports]{The marked edge $e$ in \cref{fig:marked-edge}(a) uses the first ports shown in \cref{fig:four-crossings}.
The paired arrows between boxes show crossings along the added edge $e'$.
Suppose that $z_{j_\ell}=0$ when the address leaves $q$ along $e'$.
In a walk, $z_{j_\ell}=0$ prevents entry to the center of $\ell$ from the port of $e'$ at $\ell$.
After the address leaves $q$ along $e'$, its first return to $q$, if any, restores the state at departure.}
\label{fig:shared-switch-port}
\end{figure}

From the midpoint of $e'$, the address can return to $q$ or move to the port of $e'$ at $\ell$ (\cref{fig:shared-switch-port}).
No original edge uses this port.
Here, $x\in P_{j_\ell}^1$ but $z_{j_\ell}=0$, so the only possible next crossing returns to the midpoint.

If the address never returns to $q$, then every center visit precedes the first crossing on $e'$, so \cref{cl:copy-bits} holds for this walk.
Otherwise, we call the segment from this departure from $q$ to the first return to $q$ a \emph{trip} along $e'$.
The two crossings between $q$ and the midpoint flip $z_{i_c}$ twice.
Between these two crossings, the address may go from the midpoint to the port of $e'$ at $\ell$ and back any number of times, and each such pair of crossings flips $z_{i_\ell}$ twice.
No other bit changes.
Thus, the address returns to $q$ with every bit restored and without visiting a center.
Deleting the crossings of this trip leaves a walk from $\sigma_s$ with the same center visits in the same order and fewer crossings on $e'$.
By the induction hypothesis, both switches of $e'$ have their initial bits at every center visit.
\end{claimproof}

Since $\sigma_t$ is reachable from $\sigma_s$, there is a walk from $\sigma_s$ to $\sigma_t$.
Its last state is a center visit at which both switches of $e'$ have reversed bits, which contradicts \cref{cl:copy-bits}.

Hence, some configuration $K$ reachable from $(D,\tau)$ has a token of color $\chi(e)$ at $\ell$.
Since a token moves only along an edge of its color and $e$ is the only edge of color $\chi(e)$ incident with $\ell$ in $D$, a token of color $\chi(e)$ can enter or leave $\ell$ only along $e$.
Since $\tau(\ell)\ne\chi(e)$, every sequence of puzzle moves from $(D,\tau)$ to $K$ uses $e$.
The last move along $e$ must bring a token to $\ell$, since a departure would require a later arrival along $e$.
That move reverses $e$, so $e$ points from $\ell$ to $c$ in $K$.

Let $B_K$ be $K$ with $e'$ added in its initial direction from $\ell$ to $c$.
The moves from $(D,\tau)$ to $K$ do not use $e'$, so they take $B_s$ to $B_K$.
In $B_K$, both $e$ and $e'$ point from $\ell$ to $c$.
Since $e$ and $e'$ have the same endpoints and color, and legality depends only on direction, color, and vacancy, exchanging their labels maps legal moves to legal moves.
The exchange fixes $B_K$ and maps $B_s$ to $B_t$, since $e$ and $e'$ point in opposite directions in $B_s$ and $B_t$ is obtained from $B_s$ by reversing both.
Applying the exchange to the moves from $B_s$ to $B_K$ gives moves from $B_t$ to $B_K$.
Since every puzzle move is reversible, reversing this sequence leads from $B_K$ to $B_t$, so $B_t$ is reachable from $B_s$.\qedhere
\end{itemize}
\end{proof}

\subsection{Simulating switch operations by unit transfers}\label{sec:hard-resource}
In this subsection, we simulate switch operations by unit transfers because a switch operation may change the address by several units, whereas a token-slide changes the number of tokens on any fixed path by at most one.
We first define the amounts and how they encode switch states, then give the transfer rules and define \prob{Unit-Transfer Reconfiguration}.
Finally, \cref{lem:hard-resource-iff} relates \prob{Switch Reconfiguration} to \prob{Unit-Transfer Reconfiguration}: for two switch states with addresses in $\{0,\ldots,S\}$, one is reachable from the other by switch operations exactly when its encoded vector is reachable from the other's by transfers.
The converse allows transfers for different switches to be interleaved.

We require the nonnegative integer amounts to sum to $S+\sum_i M_i$.
The two shared amounts $A,B$ have capacity $S$, and the two private amounts $C_i,D_i$ of switch $i$ have capacity $M_i$.
For a switch state $(x,z)$ with $x\in\{0,\ldots,S\}$, the encoding is $(A,B)=(x,S-x)$ and $(C_i,D_i)=\bigl(M_i z_i,M_i(1-z_i)\bigr)$.
In an encoded vector, $A$ gives the address, and switch $i$ has bit zero when $D_i$ is full and bit one when $C_i$ is full.
For $j\in\{s,t\}$, let $\mathbf r_j$ encode $\sigma_j$, whose address lies in $\{0,\ldots,S\}$ by \cref{eq:switch-pairs}.

For each switch $i$, the participating amounts and lower thresholds for the rules $\psi_i^0$ and $\psi_i^1$ are
\[
 \begin{array}{c|c|c}
 \text{rule}&\text{amounts}&\text{thresholds}\\ \hline
 \psi_i^0&(A,C_i,D_i)&(a_i+1,1,M_i)\\
 \psi_i^1&(B,D_i,C_i)&(b_i+1,1,M_i).
 \end{array}
\]
A \emph{transfer} chooses a rule and two distinct coordinates of its triple of amounts, one as donor and the other as recipient.
The two coordinates may have the same value.
Before the transfer, the recipient must have at least its threshold minus one, and each other participant, including the donor, must have at least its threshold.
The donor loses one unit and the recipient gains one.
All other amounts remain unchanged.
Every amount must remain within its capacity.
These conditions also permit the reverse transfer.
Rule $\psi_i^0$ corresponds to bit zero and allows transfers among $A,C_i,D_i$, keeping $D_i\ge M_i-1$.
Rule $\psi_i^1$ corresponds to bit one and allows transfers among $B,D_i,C_i$, keeping $C_i\ge M_i-1$.
For each switch $i$, let $\eta_i=C_i+D_i-M_i$.
In an encoded vector, every $\eta_i$ is zero.
Intermediate vectors need not encode switch states.
\defprob{\prob{Unit-Transfer Reconfiguration}}
{A system of amounts with capacities and rules with amount triples and lower thresholds, and two vectors of amounts.}
{Is the second vector reachable from the first by transfers?}
The next lemma shows that this encoding makes reachability in \prob{Switch Reconfiguration} equivalent to reachability in \prob{Unit-Transfer Reconfiguration} for states with addresses in $\{0,\ldots,S\}$.
\begin{lemma}\label[lemma]{lem:hard-resource-iff}
For any two switch states $\sigma,\sigma'$ of a switch system, both with addresses in $\{0,\ldots,S\}$, $\sigma'$ is reachable from $\sigma$ by switch operations if and only if the vector encoding $\sigma'$ is reachable from the vector encoding $\sigma$ by transfers.
\end{lemma}
\begin{proof}
In the forward direction, we simulate an operation at switch $i$ by showing that, with the other bits fixed, the encodings of all four pairs $(x,z_i)$ that allow an operation at $i$ can reach a common vector, and then using that transfers are reversible.
To prove the converse, we record the most recent rule used at each switch, starting with the rule corresponding to its initial bit, and recover a switch state from these records, the shared amount $A$, and the values $\eta_i$.

\begin{itemize}
\item[($\Rightarrow$)]
For a fixed switch $i$, we track the four amounts $(A,B,C_i,D_i)$.
At the larger upper address with bit zero, their values are $(M_i+a_i,b_i,0,M_i)$.
Under $\psi_i^0$, a sequence of $M_i$ unit transfers from $A$ to $C_i$ gives $(a_i,b_i,M_i,M_i)$.
At the smaller upper address, $M_i-1$ transfers of the same kind give $(a_i,b_i+1,M_i-1,M_i)$.
Rule $\psi_i^1$ now permits a transfer from $D_i$ to $C_i$ followed by one from $B$ to $D_i$.
These two transfers reach $(a_i,b_i,M_i,M_i)$.
Interchanging $A$ with $B$, $C_i$ with $D_i$, and $a_i$ with $b_i$ gives the two lower-address cases.
Since both endpoints of every operation at switch $i$ are among these four pairs and transfers are reversible, we can simulate every such operation.

For $i=i_1$ in \cref{fig:four-crossings}, the first crossing takes $(x,z_i)$ from $(M_i+a_i-1,0)$ to $(a_i,1)$.
We follow row two of \cref{tab:common-vector} and then reverse row three.

\begin{table}[ht]
\centering
{\small
\renewcommand{\arraystretch}{1.2}
\begin{tabular}{@{}c c c c c@{}}
\toprule
Initial $(x,z_i)$ & Repeated transfer & Repetitions & Final transfers, in order & Total transfers \\
\midrule
$(M_i+a_i,0)$   & $A\xrightarrow{\psi_i^0}C_i$ & $M_i$   & None & $M_i$ \\
$(M_i+a_i-1,0)$ & $A\xrightarrow{\psi_i^0}C_i$ & $M_i-1$ &
$D_i\xrightarrow{\psi_i^1}C_i$ then $B\xrightarrow{\psi_i^1}D_i$ & $M_i+1$ \\
$(a_i,1)$       & $B\xrightarrow{\psi_i^1}D_i$ & $M_i$   & None & $M_i$ \\
$(a_i+1,1)$     & $B\xrightarrow{\psi_i^1}D_i$ & $M_i-1$ &
$C_i\xrightarrow{\psi_i^0}D_i$ then $A\xrightarrow{\psi_i^0}C_i$ & $M_i+1$ \\
\bottomrule
\end{tabular}
\par}
\caption{All four sequences reach $(A,B,C_i,D_i)=(a_i,b_i,M_i,M_i)$ with the other private amounts fixed.
The notation $X\xrightarrow{\psi}Y$ denotes a transfer of one unit from $X$ to $Y$ under rule $\psi$.}
\label{tab:common-vector}
\end{table}

\item[($\Leftarrow$)]
We follow a sequence of transfers starting at an encoded vector.
The idea is that, just before a switch changes its recorded rule, it is the only switch whose two private amounts are both within one unit of capacity.
Switch $i$ is \emph{active} when both $C_i$ and $D_i$ are at least $M_i-1$.
For each switch $j$, we record its most recent rule, initially $\psi_j^0$ for bit zero and $\psi_j^1$ for bit one.
At the start and after each transfer, the recorded bit $z_j$ is zero for $\psi_j^0$ and one for $\psi_j^1$.
We define the recorded address by $\displaystyle x=A+\sum_{j:z_j=0}\eta_j$.
The fixed total and the definition of $\eta_j$ give $A+B+\sum_j\eta_j=S$, and hence $\displaystyle S-x=B+\sum_{j:z_j=1}\eta_j$.
We call $(x,z)$ the \emph{recorded state}.
For a fixed switch $i$, let $\displaystyle X_i=A+\sum_{j\ne i:z_j=0}\eta_j$ and $\displaystyle Y_i=B+\sum_{j\ne i:z_j=1}\eta_j$.
The bounds in the next claim force the recorded addresses before and after a rule change to lie in the required pairs.
\begin{claim}\label[claim]{cl:hard-resource-invariant}
At the start and after every prefix of the transfer sequence, $\eta_j\ge0$ for every switch $j$ and at most one switch is active.
At every such prefix, if the recorded rule at switch $i$ is $\psi_i^0$, then $D_i\ge M_i-1$ and, if $i$ is active, $X_i+D_i\ge M_i+a_i$.
If the recorded rule at switch $i$ is $\psi_i^1$, then $C_i\ge M_i-1$ and, if $i$ is active, $Y_i+C_i\ge M_i+b_i$.
A transfer at switch $i$ that uses the rule recorded at $i$ immediately beforehand leaves the recorded state fixed.
\end{claim}
\begin{claimproof}
We prove the claim by induction on the number of transfers.
Initially, all $\eta_j$ vanish, no switch is active, and the private bounds hold.
For a transfer at switch $i$, the two private thresholds are $1$ and $M_i$.
Before and after the transfer, both private amounts meet their thresholds, except that one may be short by one unit.
Thus, $C_i+D_i\ge M_i$.
Every other private pair is unchanged.
Since all $\eta_i$ are initially zero, they remain nonnegative throughout the sequence.
An active switch has $\eta_i\ge M_i-2>S/2$.
Since $A+B+\sum_j \eta_j=S$, at most one switch is active.
Nonnegativity also gives $X_i\ge A$ and $Y_i\ge B$.
If switch $i$ uses its recorded rule, the changes in $\eta_i$ and the corresponding shared amount sum to zero.
Thus, the recorded state stays fixed.
Before and after a transfer under $\psi_i^0$, we have $D_i\ge M_i-1$.
If $D_i=M_i-1$ before or after the transfer, we read the transfer in the direction that starts from this vector, which is allowed because transfers are reversible.
Then $D_i$ is below its threshold, so it must be the recipient, and $A\ge a_i+1$.
If $D_i=M_i$, the transfer requires $A\ge a_i$.
In either case, $A+D_i\ge M_i+a_i$.
Since $X_i\ge A$, the bounds hold at switch $i$ after we update its record.
The argument for $\psi_i^1$ is symmetric.
If switch $i$ uses its recorded rule, then for every $j\ne i$, the totals $X_j,Y_j$ and the amounts $C_j,D_j$ remain unchanged.
Hence the activity and both bounds of every such switch $j$ remain unchanged.
If switch $i$ uses the other rule, its old bound on the private coordinate and the new rule's threshold make it active just before the transfer.
Every other switch is inactive and keeps its private amounts and recorded rule, so its unconditional bound is preserved and its conditional bound remains vacuous.
Induction on the number of transfers now proves the bounds for every switch throughout the sequence.
\end{claimproof}

\begin{claim}\label[claim]{cl:hard-resource-crossing}
Every change of a switch's recorded rule is a crossing at that switch.
\end{claim}
\begin{claimproof}
We prove the claim by analyzing the transfer that changes the record.
Suppose that $i$ changes its rule from $\psi_i^0$ to $\psi_i^1$.
Just before the transfer, switch $i$ is active, as shown in the induction for \cref{cl:hard-resource-invariant}.
At that time, let $\delta_C=M_i-C_i$ and $\delta_D=M_i-D_i$, both of which lie in $\{0,1\}$.
The old bound gives $X_i\ge a_i+\delta_D$.
If $\delta_C=1$, then $C_i$ is below its new threshold and must receive, so $B\ge b_i+1$; otherwise $B\ge b_i$.
Consequently, $Y_i\ge B\ge b_i+\delta_C$.
By conservation, $X_i+Y_i=S-\eta_i=a_i+b_i+\delta_C+\delta_D$, so both inequalities are equalities.
In the recorded state $(x,z)$ before the transfer, $z_i=0$ and $x=X_i+\eta_i=M_i+a_i-\delta_C\in P_i^0$.
Once we record $\psi_i^1$, the sum defining the address omits $\eta_i$.
The transfer under $\psi_i^1$ leaves $A$ and all other private pairs unchanged.
Thus, in the next state $(x',z')$, we have $z'_i=1$ and $x'=X_i=a_i+\delta_D\in P_i^1$.
All other bits stay fixed, so this is a crossing at $i$.
The reverse rule change is symmetric.
\end{claimproof}

By \cref{cl:hard-resource-invariant,cl:hard-resource-crossing}, each transfer either leaves the recorded state fixed or changes it by a crossing.
At either encoded endpoint, all $\eta_i$ vanish, so the recorded address is the prescribed one.
Since $M_i>2$, the bound on $D_i$ for $\psi_i^0$ or on $C_i$ for $\psi_i^1$ forces each recorded bit to agree with its encoding.
Retaining the initial state and omitting consecutive repetitions yields a possibly empty sequence of crossings from the first switch state to the second.
\qedhere
\end{itemize}
\end{proof}

\subsection{From unit transfers to token-slides}\label{sec:hard-physical}
In this subsection, we realize unit transfers by token-slides in the graph $G_{\mathcal S}$.
We first describe the graph and the canonical independent sets for vectors of amounts.
We then show in \cref{lem:hard-physical-iff} that, for two vectors encoding switch states, one is reachable from the other by unit transfers exactly when its canonical independent set is reachable from the other's by token-slides.
The converse allows several hubs to be occupied at once.

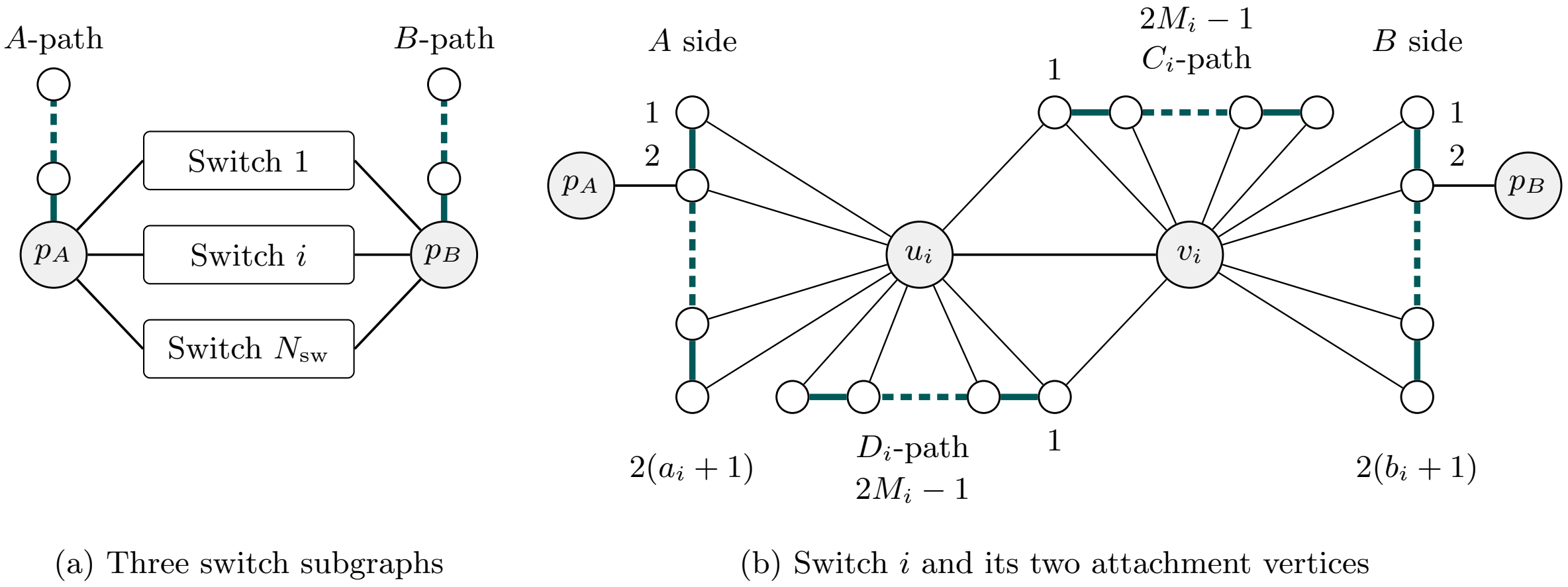
\begin{figure}[ht]
\centering
\iftypesetpaper
\begin{adjustbox}{max width=\textwidth}
\begin{tikzpicture}[font=\small,
    ts accent/.append style={line width=1.8pt},
    ts spoke/.append style={draw=black,line width=.45pt},
    omitted subpath/.style={ts accent,dash pattern=on 3.2pt off 2pt}]
\begin{scope}[xshift=-8.05cm,name prefix=overview-]
  \foreach \side/\x in {A/-1.95,B/1.95}{
    \node[ts hub] (p\side) at (\x,0) {$p_{\side}$};
    \node[ts site] (s\side) at (\x,.76) {};
    \node[ts site] (last\side) at (\x,1.70) {};
    \draw[ts accent] (p\side) -- (s\side);
    \draw[omitted subpath] (s\side) -- (last\side);
    \node at (\x,2.14) {$\side$-path};
  }
  \foreach \j/\y/\what in {1/.94/{Switch $1$},2/0/{Switch $i$},3/-.94/{Switch $N_{\mathrm{sw}}$}}{
    \node[ts box,minimum width=21mm] (s\j) at (0,\y) {\what};
    \draw[ts path] (pA) -- (s\j.west);
    \draw[ts path] (pB) -- (s\j.east);
  }
  \node at (0,-3.10) {(a) Three switch subgraphs};
\end{scope}
\node[ts hub] (u) at (-1.35,0) {$u_i$};
\node[ts hub] (v) at (1.35,0) {$v_i$};
\draw[ts path] (u) -- (v);
\foreach \side/\x/\px/\hub/\len/\pos in {A/-3.62/-4.73/u/a/right,B/3.62/4.73/v/b/left}{
  \node at (\x,2.14) {$\side$ side};
  \node at (\x,-2.14) {$2(\len_i+1)$};
  \node[ts hub] (p\side) at (\px,.69) {$p_{\side}$};
  \foreach \j/\y in {1/1.42,2/.69,3/-.69,4/-1.42}{
    \node[ts site] (\side\j) at (\x,\y) {};
    \draw[ts spoke] (\hub) -- (\side\j);
  }
  \draw[ts path] (p\side) -- (\side2);
  \draw[ts accent] (\side1) -- (\side2);
  \draw[omitted subpath] (\side2) -- (\side3);
  \draw[ts accent] (\side3) -- (\side4);
}
\foreach \x in {-4.02,4.02}{
  \node at (\x,1.42) {$1$};
  \node at (\x,.99) {$2$};
}
\foreach \pathid/\sign/\hub/\other/\pos in {C/1/v/u/above,D/-1/u/v/below}{
  \foreach \j/\x in {1/0,2/.71,3/1.91,4/2.62}{
    \node[ts site] (\pathid\j) at (\sign*\x,\sign*1.42) {};
    \draw[ts spoke] (\hub) -- (\pathid\j);
  }
  \draw[ts spoke] (\other) -- (\pathid1);
  \draw[ts accent] (\pathid1) -- (\pathid2);
  \draw[omitted subpath] (\pathid2) -- (\pathid3);
  \draw[ts accent] (\pathid3) -- (\pathid4);
  \node[\pos=1pt of \pathid1] {$1$};
  \node at (\sign*1.42,\sign*1.94) {$\pathid_i$-path};
  \node at (\sign*1.42,\sign*2.35) {$2M_i-1$};
}
\node at (0,-3.10) {(b) Switch $i$ and its two attachment vertices};
\end{tikzpicture}
\end{adjustbox}
\fi
\caption[The graph of a switch]{Each box in (a) represents one switch subgraph.
The thick lines show the two shared paths in (a) and the four paths of switch $i$ in (b).
Each dashed segment represents a subpath whose internal vertices are omitted.
In (b), the labels $1,2$ mark positions and the formulas give the numbers of vertices.
Each hub is adjacent to every vertex of its auxiliary path.
On the private paths, $u_i$ is adjacent to every vertex of the $D_i$-path and only the first vertex of the $C_i$-path.
The hub $v_i$ is adjacent to every vertex of the $C_i$-path and only the first vertex of the $D_i$-path.}
\label{fig:switch-graph}
\end{figure}

We construct the output graph $G_{\mathcal S}$ from the switches for $D_s$.
The two shared paths, called the $A$-path and the $B$-path, each have $2S$ vertices.
Let $p_A$ and $p_B$ be the first vertices of the $A$-path and the $B$-path, respectively.
For each switch $i$, we add two private paths, called the $C_i$-path and the $D_i$-path, each on $2M_i-1$ vertices.
We also add two further paths on $2(a_i+1)$ and $2(b_i+1)$ vertices, respectively, and two adjacent \emph{hubs} $u_i,v_i$.
These hubs implement the rules $\psi_i^0$ and $\psi_i^1$, respectively.
To enforce the thresholds of each rule, we use the fact that every neighbor of an occupied hub is empty.
We call the two further paths the \emph{auxiliary paths} of switch $i$.
The first is on the $A$ side and the second on the $B$ side.
We number the vertices of each path starting at one.
The second vertex of each auxiliary path on the $A$ side is adjacent to the first vertex of the shared $A$-path.
The same holds on the $B$ side with the shared $B$-path.
The neighbors of $u_i$ on the paths are all vertices of its auxiliary path on the $A$ side, all vertices of its $D_i$-path, and the first vertex of its $C_i$-path.
The neighbors of $v_i$ on the paths are all vertices of its auxiliary path on the $B$ side, all vertices of its $C_i$-path, and the first vertex of its $D_i$-path.
These are all the edges besides those of the paths and the edges $u_iv_i$.
The hubs and the four paths of switch $i$ induce its \emph{switch subgraph}.
\Cref{fig:switch-graph} shows the two attachment vertices and the neighbors of the hubs of switch $i$.

The \emph{deficit} of a path is its independence number minus the number of tokens on it.
We encode each amount as the deficit of the corresponding shared or private path.
For a vector of amounts, its \emph{canonical independent set} has empty hubs and tokens at the odd positions of each auxiliary path.
The two shared paths contain $S-A$ and $S-B$ tokens, respectively, at alternate positions starting from the last vertex.
The private paths contain $M_i-C_i$ and $M_i-D_i$ tokens, respectively, at alternate positions starting from the first vertex.
The first vertex of every shared path and the second vertex of every auxiliary path are empty, so these choices form an independent set.
For $j\in\{s,t\}$, let $I_j$ be the canonical independent set in $G_{\mathcal S}$ for $\mathbf r_j$.
Since the sum of the amounts is fixed and the auxiliary paths have the same token placement in both sets, $|I_s|=|I_t|$.

A sequence of token-slides between two canonical independent sets may pass through independent sets that are not canonical.
The next lemma shows that, for vectors encoding switch states, reachability by unit transfers agrees with reachability by token-slides between their canonical independent sets.
\begin{lemma}\label[lemma]{lem:hard-physical-iff}
For two vectors encoding switch states, one is reachable from the other by unit transfers if and only if its canonical independent set is reachable from the other's by token-slides in $G_{\mathcal S}$.
\end{lemma}
\begin{proof}
We prove the forward direction by realizing each transfer: we move a token from the private or auxiliary path for the recipient onto the hub for the chosen rule.
Starting from the vector after the transfer, we use the reverse transfer to obtain the same independent set with the token on the hub.
Reversing this second sequence of token-slides completes the simulation.
For the converse, we show that no token slides directly between hubs.
Whenever a token enters a hub from one path and leaves for another, we recover a unit transfer in the opposite direction.

\begin{itemize}
\item[($\Rightarrow$)]
Suppose that rule $\psi_i^0$ transfers a unit from a donor $d$ to a recipient $r$.
The three participants are $A$, $C_i$, and $D_i$.
We start from the canonical independent set for the vector before the transfer.
We first arrange that $u_i$ has exactly one occupied neighbor, on the private or auxiliary path for the recipient.
On a path, any two independent sets of the same size are reachable from each other by token-slides~\cite{AvisHoang2023}.
We use such token-slides on one path at a time, with all hubs empty.

First, the tokens on the auxiliary path on the $A$ side can slide to its even positions.
Starting at its last vertex, we follow this auxiliary path back to its second vertex and then follow the shared $A$-path from its first vertex to its last.
The first vertex of this auxiliary path is empty, and every other auxiliary path adjacent to the shared $A$-path has an empty second vertex.
Thus, outside tokens do not obstruct token-slides on the resulting path.
If $r=A$, we leave one of its $a_i+1$ tokens at the last vertex of the auxiliary path.
Otherwise, we leave that path empty.
We place the remaining tokens on the shared $A$-path at alternate positions starting from its last vertex.
We write $\mathbf 1_{\{P\}}$ for the indicator of a condition $P$, equal to one if $P$ holds and zero otherwise.
The number of tokens to be placed on the shared $A$-path is $S-A+a_i+1-\mathbf 1_{\{r=A\}}$.
It is at most $S$ by the threshold on $A$.
The chosen positions are independent even when the auxiliary path has only two vertices, since the first vertex of the shared path stays empty in the resulting placement.

On the $C_i$-path, we leave a token at the first vertex exactly when $r=C_i$, and in both cases we pack the remaining tokens at successive odd positions starting at $3$.
If $r\ne C_i$, all its tokens fit from position $3$ onward by the threshold $C_i\ge1$.
If $r=C_i$, the capacity after the transfer requires $C_i\le M_i-1$ beforehand, so at least one token is available for the first vertex.
The $D_i$-path has exactly one token if $r=D_i$ and none otherwise, since $D_i\ge M_i-\mathbf1_{\{r=D_i\}}$ and a recipient must have room for the unit.
In each case, we slide the token from the unique occupied neighbor of $u_i$ onto $u_i$.

After the token-slide onto $u_i$, the auxiliary path on the $A$ side and the $D_i$-path are empty.
The $A$-path holds $S-A+a_i+1-\mathbf 1_{\{r=A\}}$ tokens at its far end.
The $C_i$-path holds $M_i-C_i-\mathbf1_{\{r=C_i\}}$ tokens starting at position $3$.
Starting from the vector after the transfer, we use the reverse transfer to make the same preparation with $d$ in place of $r$.
At each participant $t$, the new amount is the old amount plus $\mathbf1_{\{r=t\}}-\mathbf1_{\{d=t\}}$.
Substitution gives exactly the same placement on both paths, and the token placements elsewhere also agree.
Reversing the second preparation finishes the required sequence.
For a transfer by $\psi_i^1$, the same argument applies at $v_i$ with $A$ and $B$, $a_i$ and $b_i$, and $C_i$ and $D_i$ interchanged.
The simulations of two consecutive transfers meet at the canonical independent set of their common vector, even if that vector does not encode a switch state.
Concatenating the corresponding sequences of token-slides therefore realizes the entire sequence of transfers.

\Cref{fig:unit-slide} illustrates the first transfer in the second row of \cref{tab:common-vector}.
It changes $(A,B,C_i,D_i)$ from $(M_i+a_i-1,b_i+1,0,M_i)$ to $(M_i+a_i-2,b_i+1,1,M_i)$.
In (c), the $A$-path holds $a_i+b_i+2$ tokens at its far end and the $C_i$-path holds $M_i-1$ tokens at positions $3,5,\ldots,2M_i-1$.
The $D_i$-path stays empty.

\begin{figure}[ht]
\centering
\iftypesetpaper
\begin{adjustbox}{max width=\textwidth}
\begin{tikzpicture}[font=\small,>=stealth,
    ts accent/.append style={line width=1.8pt},
    omitted subpath/.style={ts accent,dash pattern=on 3.2pt off 2pt},
    path brace/.style={decorate,decoration={brace,amplitude=3.5pt},line width=.6pt},
    transfer arrow/.style={->,draw=slideArrow,line width=1.35pt},
    transfer sequence/.style={transfer arrow,double,line width=.75pt,double distance=1.3pt}]
\definecolor{slideArrow}{HTML}{BF4700}
\node at (3.15,.70) {Tokens on the $A$-path};
\node at (6.70,.70) {$A$-side auxiliary path};
\node[inner sep=0pt] (hubLabel) at (9.10,.70) {Hub $u_i$};
\node at (12.50,.70) {$C_i$-path};
\draw[path brace] (5.34,.30) -- (8.06,.30);
\draw[path brace] (10.14,.30) -- (14.86,.30);
\foreach \row/\y/\n/\oddaux/\lastaux/\onhub/\firstC/\lastC in {
  a/0/{b_i+1}/black/white/white/black/black,
  b/-1/{a_i+b_i+2}/white/white/white/black/black,
  c/-2/{a_i+b_i+2}/white/white/black/white/black,
  d/-3/{a_i+b_i+2}/white/black/white/white/black,
  e/-4/{b_i+2}/black/white/white/black/white}{
  \node (state\row) at (.81,\y) {(\row)};
  \node at (3.15,\y) {$\n$};
  \foreach \s/\t in {5.49/6.12,7.28/7.91,10.29/10.92,10.92/11.55,13.45/14.08,14.08/14.71}
    \draw[ts accent] (\s,\y) -- (\t,\y);
  \foreach \s/\t in {6.12/7.28,11.55/13.45}
    \draw[omitted subpath] (\s,\y) -- (\t,\y);
  \draw[ts spoke,draw=black] (7.91,\y) -- (9.10,\y);
  \draw[ts spoke,draw=black] (9.10,\y) -- (10.29,\y);
  \foreach \x/\shadecolor in {5.49/\oddaux,6.12/white,7.28/\oddaux,10.92/white,11.55/black,
      13.45/black,14.08/white,14.71/\lastC}
    {\draw[fill=white,line width=.55pt] (\x,\y) circle (1.5mm);
     \fill[\shadecolor] (\x,\y) circle (.93mm);}
  \node[ts site,minimum size=3mm] (aux\row) at (7.91,\y) {};
  \fill[\lastaux] (aux\row.center) circle (.93mm);
  \node[ts site,minimum size=4.8mm] (hub\row) at (9.10,\y) {};
  \fill[\onhub] (hub\row.center) circle (1.48mm);
  \node[ts site,minimum size=3mm] (priv\row) at (10.29,\y) {};
  \fill[\firstC] (priv\row.center) circle (.93mm);
}
\draw[line width=.45pt] ([yshift=-1.5pt]hubLabel.south) -- ([yshift=1.5pt]huba.north);
\draw[transfer sequence] (statea) -- (stateb);
\draw[transfer sequence] (statee) -- (stated);
\draw[transfer arrow] (stateb) -- (statec);
\draw[transfer arrow] (stated) -- (statec);
\draw[transfer arrow,shorten <=1.4pt,shorten >=2.6pt] (privb.south) to[bend left=12] (hubc.north);
\draw[transfer arrow,shorten <=1.4pt,shorten >=2.6pt] (auxd.north) to[bend left=12] (hubc.south);
\node[anchor=west] at (10.22,-1.50) {from the $C_i$-path};
\node[anchor=east] at (7.98,-2.50) {from the auxiliary path};
\end{tikzpicture}
\end{adjustbox}
\fi
\caption[One transfer from $A$ to $C_i$]{We show the auxiliary path on the $A$ side, the hub $u_i$, and the $C_i$-path from \cref{fig:switch-graph}(b).
Only the two edges used at $u_i$ are shown.
Dots mark tokens and dashed segments indicate omitted subpaths.
A single arrow denotes one token-slide and a double arrow a sequence of token-slides.
The curved arrows show how a token reaches $u_i$ in (c) from the $C_i$-path in (b) or the auxiliary path in (d).
To transfer one unit from $A$ to $C_i$, we follow the arrows from (a) to (c) and reverse the moves from (e) to (c).}
\label{fig:unit-slide}
\end{figure}
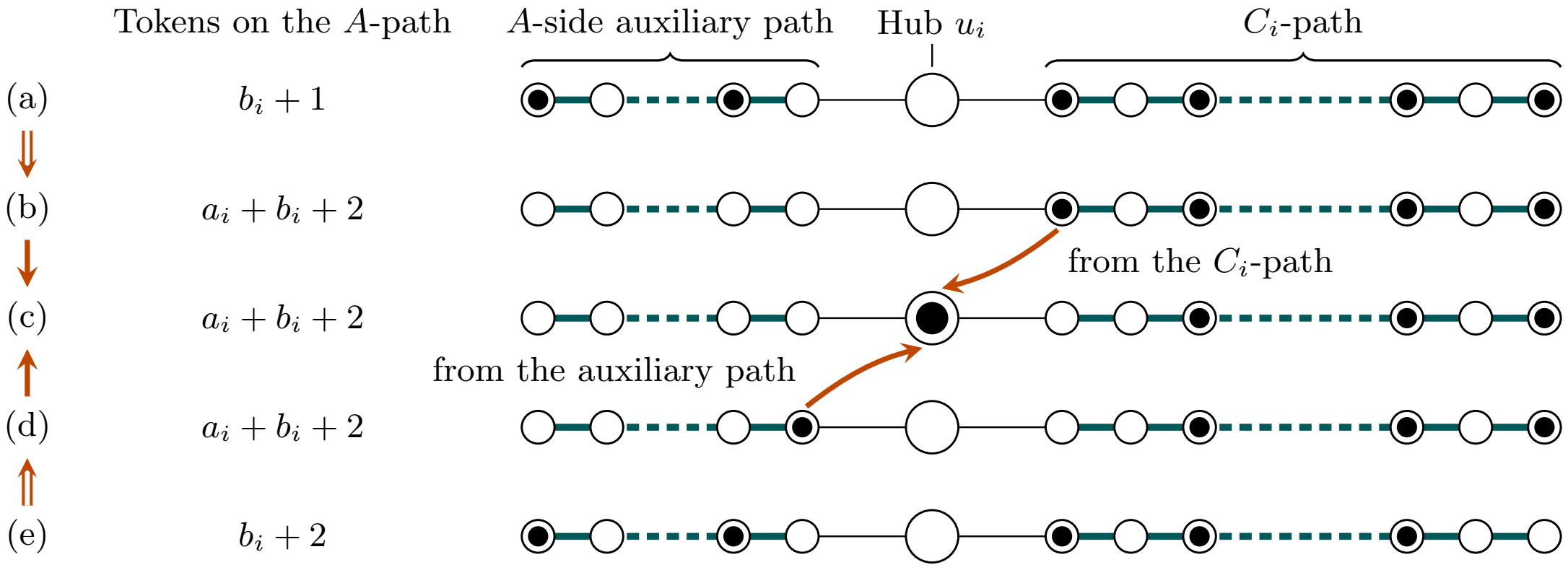

\item[($\Leftarrow$)]
The \emph{$A$-region} consists of the shared $A$-path and all auxiliary paths on the $A$ side.
The \emph{$B$-region} consists of the shared $B$-path and all auxiliary paths on the $B$ side.
Each private path is a region of its own.
These regions are precisely the components of the graph obtained from $G_{\mathcal S}$ by deleting all hubs.
The deficit of a region is the sum of the deficits of its paths.
For each token on a hub, we record the region from which it entered.
The current amount of a region is its deficit minus the number of hub tokens with that recorded origin.
We follow a sequence of token-slides from the canonical independent set of the initial encoded vector to that of the target encoded vector.
\begin{claim}\label[claim]{cl:hard-physical-invariant}
After every prefix of the token-slide sequence, no token-slide in that prefix moves a token directly between hubs, the current vector of amounts is reachable from the initial vector by unit transfers, and $C_j+D_j\ge M_j$ for every switch $j$.
\end{claim}
\begin{claimproof}
We prove the claim by induction on the number of token-slides in the prefix.

At the canonical start, the records are empty and each private sum is $M_j$.
A token-slide within a region preserves its amount.
When a token moves from a region onto a hub, both the deficit of that region and the number of records for it increase by one.
Both decrease by one when the token returns to that region.
Suppose that a token on $u_i$ leaves for a different region $d$ after entering from region $r$.
The amount of $d$ decreases by one and that of $r$ increases by one.
For example, in \cref{fig:unit-slide}(c), the recorded origin is the $C_i$-path if we arrive from (b), and the $A$-region if we arrive from (d).
In the first case, the exit to (d) records a transfer from $A$ to $C_i$.

We now check that such an exit gives a legal transfer from $d$ to $r$.
Immediately before the exit, $u_i$ is occupied, so its auxiliary path on the $A$ side and the $D_i$-path are empty, as is the first vertex of the $C_i$-path.
A path on $2M_i-1$ vertices has just one independent set of size $M_i$, namely its odd positions.
The deficits contributed by these three paths are therefore $a_i+1$, $M_i$, and at least one, respectively.
By the induction hypothesis, no earlier token-slide has moved a token directly between hubs.
Thus, at every other switch $j$, a hub token whose recorded origin is the $A$-region must be on $u_j$.
Each such token leaves a distinct auxiliary path on the $A$ side empty, contributing a deficit of at least one per record.
Only $u_i$ and $v_i$ have neighbors on the private paths of switch $i$, and $v_i$ is empty because it is adjacent to $u_i$.
Thus, no other hub token can have either private path as its recorded origin.
If we temporarily omit the record at $u_i$, then all three amounts meet their full thresholds.
Relative to these three amounts, the actual amount at $r$ is one less before the exit, and the actual amount at $d$ is one less after the exit.
Hence, at most one unit is missing from the two private thresholds $1,M_i$ together and $C_i+D_i\ge M_i$ after the exit.
These bounds give $C_i,D_i\ge0$.
Each private amount is at most the deficit of its path, which is at most the path's independence number $M_i$.
The other private pairs are unchanged.
After the exit, $A\ge a_i\ge0$, and $B$ is unchanged.
Conservation gives $A+B+\sum_j(C_j+D_j-M_j)=S$, so each shared amount is at most $S$.
The threshold and capacity bounds therefore permit the transfer from $d$ to $r$.
For an exit from $v_i$, the same calculation applies with the two sides interchanged.

It remains to exclude a token-slide directly between the hubs of one switch.
Suppose that the first such token-slide occurs at switch $i$.
One hub is occupied before the token-slide and the other afterward.
No path vertex changes occupancy, so both auxiliary paths and both private paths of switch $i$ must be empty.
These four paths contribute $S+M_i+2$ to the total deficit.
Every other switch $j$ with an occupied hub contributes at least $M_j+2$, since the auxiliary path adjacent to the occupied hub and the entire private path joined to that hub are empty and the first vertex of the other private path is empty.
For each switch $j$ with both hubs empty, the two private paths have deficits at least $C_j$ and $D_j$, respectively.
By the induction hypothesis, $C_j+D_j\ge M_j$, so the switch contributes at least $M_j$.
If there are $h\ge1$ occupied hubs, each belongs to a different switch because the two hubs of a switch are adjacent, so the total deficit is at least $S+\sum_jM_j+2h$.
At the canonical start, the hubs are empty and all auxiliary paths have deficit zero.
The total deficit there equals the sum of the amounts, $S+\sum_jM_j$.
With $h$ tokens on hubs, the paths hold $h$ fewer tokens in total, so their total deficit is exactly $S+\sum_jM_j+h$.
This contradiction completes the induction.
\end{claimproof}
At the canonical target, all hubs are empty and the amounts read off are the prescribed ones, so \cref{cl:hard-physical-invariant} shows that the target vector is reachable by unit transfers.
\qedhere
\end{itemize}
\end{proof}

\subsection{Treewidth and construction time}\label{sec:hard-width}
In this subsection, we complete the proof that \prob{Token Sliding} is $\mathsf{PSPACE}$-complete on graphs of treewidth exactly two.
We first combine the four preceding lemmas to show that the reduction is correct.
The paths and hubs of each switch are joined to the rest of $G_{\mathcal S}$ only by edges to $p_A$ and $p_B$.
For each switch, we therefore construct a width-two tree decomposition of its paths and hubs together with $p_A$ and $p_B$, and attach a bag containing both vertices to the common bag $\{p_A,p_B\}$.
We then bound the number of vertices and the construction time.

For switch $i$, we denote the $j$th vertices of the two auxiliary paths by $x_{i,j}$ on the $A$ side and $y_{i,j}$ on the $B$ side.
We denote the $j$th vertices of the $C_i$-path and $D_i$-path by $c_{i,j}$ and $d_{i,j}$, respectively.

We now prove \cref{thm:hard-pspace}, which settles the complexity of \prob{Token Sliding} at treewidth two, the first case beyond forests.
\mainthm*
\begin{proof}
As noted in \cref{sec:introduction}, it suffices to prove $\mathsf{PSPACE}$-hardness.
We first combine the four lemmas to show that, for every restricted instance $\mathcal S$, $I_t$ is reachable from $I_s$ by token-slides exactly when a token can cross $e$ in the original puzzle.
By \cref{lem:source}, a token can cross $e$ in the original puzzle if and only if $B_t$ is reachable from $B_s$ in the constructed instance of \prob{Subway Shuffle Reconfiguration}.
By \cref{lem:hard-switch-iff}, the latter holds if and only if $\sigma_t$ is reachable from $\sigma_s$ in the constructed instance of \prob{Switch Reconfiguration}.
By \cref{lem:hard-resource-iff}, whose hypotheses hold by the choices in \cref{sec:hard-switch}, this is equivalent to a sequence of transfers from $\mathbf r_s$ to $\mathbf r_t$ in the constructed instance of \prob{Unit-Transfer Reconfiguration}.
By \cref{lem:hard-physical-iff}, applied to the vectors $\mathbf r_s$ and $\mathbf r_t$ encoding switch states, these transfers exist if and only if $(G_{\mathcal S},I_s,I_t)$ is a yes-instance of \prob{Token Sliding}.
Since \prob{Subway Shuffle} is $\mathsf{PSPACE}$-hard on the instances of \cref{sec:hard-source}, it remains to show that the reduction produces graphs of treewidth exactly two in polynomial time.

We construct a rooted tree decomposition $\mathcal T_{\mathcal S}$ of $G_{\mathcal S}$ with one bag for each vertex $w$, called the \emph{bag of $w$}.
The root is the bag of $p_A$, and every other bag consists of its own vertex and vertices of its parent bag.
The root has bag $\{p_A\}$ and a child with bag $\{p_A,p_B\}$.
For each switch $i$, the bag $\{u_i,p_A,p_B\}$ is a child of the bag of $p_B$, and $\{v_i,u_i,p_B\}$ is a child of the bag of $u_i$.
For each auxiliary path, the bag of its second vertex contains that vertex, its hub, and the first vertex of its shared path ($p_A$ on the $A$ side and $p_B$ on the $B$ side).
Its parent is the bag of the hub.
The first vertex of the auxiliary path and, if present, its third vertex each have a bag containing that vertex, the second vertex, and the hub.
These bags are children of the bag of the second vertex.
Each later vertex of the auxiliary path has a bag containing it, its predecessor, and the hub, attached to the bag of its predecessor.
For each private path, the bag of its first vertex contains both hubs and is a child of the bag of $v_i$.
Each later vertex of a private path has a bag containing it, its predecessor, and the hub adjacent to the whole path, attached to the bag of its predecessor.
Each later vertex of a shared path has a bag containing it and its predecessor, again attached to the bag of its predecessor.
Since each vertex has exactly one bag of its own and every other bag containing it has a parent containing it, the bags containing a given vertex form a subtree rooted at its bag.
The construction covers every vertex and every edge, and each bag has size at most three.
\Cref{fig:tree-branch} shows one branch of this decomposition.

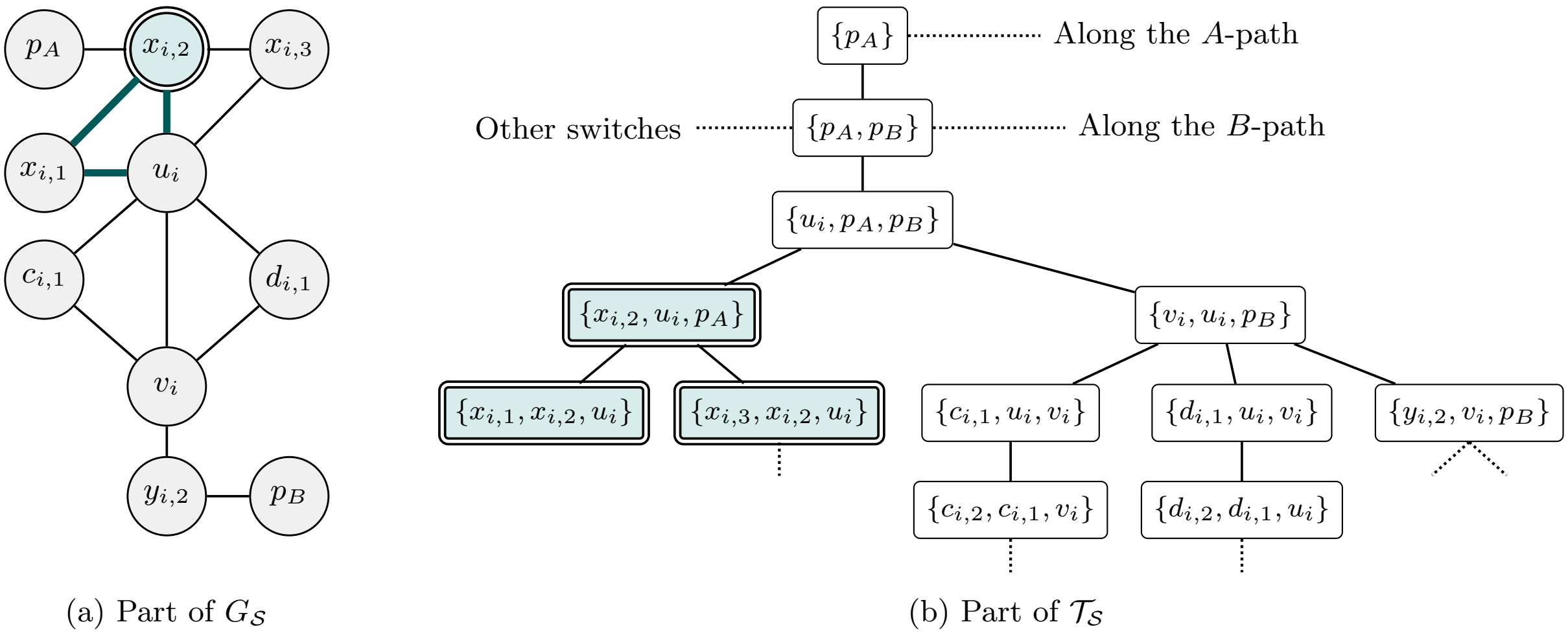
\begin{figure}[ht]
\centering
\iftypesetpaper
\begin{adjustbox}{max width=\textwidth}
\begin{tikzpicture}[font=\small,
    point/.style={ts hub,minimum size=8mm},
    bag/.style={ts box,font=\footnotesize,inner xsep=3.6pt}]
\begin{scope}[xshift=-3.85cm]
  \node[point] (pA) at (-1.25,2.10) {$p_A$};
  \node[point,ts mark] (x2) at (0,2.10) {$x_{i,2}$};
  \node[point] (x3) at (1.25,2.10) {$x_{i,3}$};
  \node[point] (x1) at (-1.25,.84) {$x_{i,1}$};
  \node[point] (u) at (0,.84) {$u_i$};
  \node[point] (c1) at (-1.25,-.25) {$c_{i,1}$};
  \node[point] (d1) at (1.25,-.25) {$d_{i,1}$};
  \node[point] (v) at (0,-1.34) {$v_i$};
  \node[point] (y2) at (0,-2.46) {$y_{i,2}$};
  \node[point] (pB) at (1.25,-2.46) {$p_B$};
  \foreach \s/\t in {pA/x2,x2/x3,x3/u,u/v,u/c1,u/d1,v/c1,v/d1,v/y2,y2/pB}
    \draw[ts path] (\s) -- (\t);
  \foreach \s/\t in {x1/x2,x1/u,x2/u}
    \draw[ts accent,line width=2.1pt] (\s) -- (\t);
  \node at (0,-3.66) {(a) Part of $G_{\mathcal S}$};
\end{scope}
\node[bag] (root) at (3.25,2.24) {$\{p_A\}$};
\node[bag] (joint) at (3.25,1.30) {$\{p_A,p_B\}$};
\node[bag] (U) at (3.25,.36) {$\{u_i,p_A,p_B\}$};
\node[bag,ts mark] (X2) at (1.20,-.61) {$\{x_{i,2},u_i,p_A\}$};
\node[bag] (V) at (6.90,-.61) {$\{v_i,u_i,p_B\}$};
\node[bag,ts mark] (X1) at (0,-1.61) {$\{x_{i,1},x_{i,2},u_i\}$};
\node[bag,ts mark] (X3) at (2.40,-1.61) {$\{x_{i,3},x_{i,2},u_i\}$};
\node[bag] (C1) at (4.76,-1.61) {$\{c_{i,1},u_i,v_i\}$};
\node[bag] (D1) at (7.12,-1.61) {$\{d_{i,1},u_i,v_i\}$};
\node[bag] (Y2) at (9.44,-1.61) {$\{y_{i,2},v_i,p_B\}$};
\node[bag] (C2) at (4.76,-2.60) {$\{c_{i,2},c_{i,1},v_i\}$};
\node[bag] (D2) at (7.12,-2.60) {$\{d_{i,2},d_{i,1},u_i\}$};
\foreach \s/\t in {root/joint,joint/U,U/X2,U/V,X2/X1,X2/X3,V/C1,V/D1,V/Y2,C1/C2,D1/D2}
  \draw[ts path] (\s) -- (\t);
\foreach \s/\what in {root/A,joint/B}
  \draw[densely dotted,thick] (\s.east) -- ++(1.35,0) node[right] {Along the $\what$-path};
\draw[densely dotted,thick] (joint.west) -- ++(-1,0) node[left] {Other switches};
\foreach \s in {X3,C2,D2}
  \draw[densely dotted,thick] (\s.south) -- ++(0,-.34);
\foreach \dx in {-.38,.38}
  \draw[densely dotted,thick] (Y2.south) -- ++(\dx,-.34);
\node at (4.72,-3.66) {(b) Part of $\mathcal T_{\mathcal S}$};
\end{tikzpicture}
\end{adjustbox}
\fi
\caption[A branch of the tree decomposition]{Double outlines mark $x_{i,2}$ in (a) and the three bags containing it in (b).
These bags form a connected subtree.
Dotted lines indicate omitted branches or continuations.
The thick edges in (a) form the triangle on $u_i,x_{i,1},x_{i,2}$ that gives the lower bound on treewidth.}
\label{fig:tree-branch}
\end{figure}
Two consecutive vertices of an auxiliary path and their hub form a triangle, so $G_{\mathcal S}$ is not a forest.
It therefore has treewidth at least two~\cite{Bodlaender1998}, and the decomposition gives $\tw(G_{\mathcal S})=2$.

Recall that the construction has $N_{\mathrm{sw}}=2n+2m$ switches.
The shared paths have $4S$ vertices in total, and switch $i$ adds $2S+2M_i+4$ vertices.
Thus, $|V(G_{\mathcal S})|\le 4S+N_{\mathrm{sw}}(4S+4)$.
Since $S=80(n+m+2)$, the output graph has $O((n+m)^2)$ vertices, where $n+m=|V(D)|+|E(D)|+1$.
We can produce the adjacency lists of $G_{\mathcal S}$, the lists of vertices in $I_s$ and $I_t$, and the tree and bags of $\mathcal T_{\mathcal S}$ in polynomial time.
For the version of \prob{Token Sliding} in which a decomposition is provided, the output is $(G_{\mathcal S},I_s,I_t,\mathcal T_{\mathcal S})$.
Omitting $\mathcal T_{\mathcal S}$ gives the ordinary instance $(G_{\mathcal S},I_s,I_t)$.
The equivalence above proves hardness for both versions on graphs of treewidth exactly two.
\end{proof}

Recall that Bartier, Bousquet, and Mouawad~\cite{BartierBousquetMouawad2023} asked whether \prob{Token Sliding} can be solved in polynomial time on outerplanar graphs. 
The following remark shows that the output graphs $G_{\mathcal S}$ of our reduction are not outerplanar.
\begin{remark}\label[remark]{rem:hard-outerplanar}
The $N_{\mathrm{sw}}$ paths $p_Ax_{i,2}u_iv_iy_{i,2}p_B$ share only their endpoints.
Since $N_{\mathrm{sw}}\ge3$, three of these paths give a subdivision of the complete bipartite graph $K_{2,3}$, forbidden in outerplanar graphs~\cite{ChartrandHarary1967}.
The present reduction therefore does not settle the complexity of \prob{Token Sliding} on outerplanar graphs for arbitrary $k$.
\end{remark}

\section{\prob{Token Jumping} on graphs of treewidth at most two}\label{sec:tj2}

In this section, we prove that \prob{Token Jumping} can be solved in polynomial time on graphs of treewidth at most two.
To do so, we consider $\ttTAR$.
A \emph{$\ttTAR$ sequence} with lower bound $t$ consists of independent sets of size at least $t$, each obtained from the preceding one by adding or removing one vertex.
We call the equivalence classes under reachability by such sequences the \emph{components} for this lower bound.
For $k\geq 1$, an independent set of size $k$ is reachable from another by token-jumps if and only if they belong to the same component for $t=k-1$~\cite{Kaminski2012}; for $k=0$, both sets are empty.

Our algorithm searches from each endpoint for larger reachable independent sets.
We call the tokens above the lower bound \emph{extra tokens}.
Extra tokens make reconfiguration easier.
Any two independent sets with at least $3\lceil\log_2(n+1)\rceil$ extra tokens lie in the same component, where $n$ is the number of vertices of the input graph.
Each search either reaches the threshold of \cref{sec:tj2-search} or stops at a largest set of its component.
If at least one search stops below the threshold, we compare the two components through their largest sets.

We first prove the threshold and set up the search (\cref{sec:tj2-search}).
We then define records, state their properties in \cref{lem:tj2-structure}, and use them to test for enlargement and to compare components (\cref{sec:tj2-comparison}).
We prove \cref{lem:tj2-structure} for bipartite graphs and give auxiliary results for two terminals on the same side of a bipartition (\cref{sec:tj2-bip}).
We then prove it for all graphs of treewidth at most two by induction on $|V(G)|$, simultaneously for every size and every lower bound below it (\cref{sec:tj2-split}).
After settling disconnected graphs, graphs with a cut vertex and odd cycles, we separate the remaining graphs at two vertices.
The main difficulty is that the two sides of such a separation may both need the same vertex.
We therefore distinguish starting sets that occupy a terminal from those that avoid both terminals.
Finally, we construct a reachable larger set after each successful test, bound the running time and prove \cref{thm:tj2-main} (\cref{sec:tj2-algorithm}).

\subsection{Searching for larger sets and the threshold}\label{sec:tj2-search}

In this section, we show that logarithmically many extra tokens suffice to connect any two independent sets, and we use this bound to set up the search.
An independent set of size $s$ has $s-t$ extra tokens, and we write $q=s-t$.
The next lemma bounds how many extra tokens we need.

\begin{lemma}\label[lemma]{lem:tj2-threshold}
Let $G$ be an $n$-vertex graph of treewidth at most two, and let $I$ and $J$ be independent sets of $G$.
Then $I$ and $J$ belong to the same component for the lower bound $\min(|I|,|J|)-3\lceil\log_2(n+1)\rceil$.
\end{lemma}
\begin{proof}
We prove the bound by combining a pathwidth estimate with a theorem on token addition and removal for independent sets of the same size.
If $n=0$, then both sets are empty and the claim follows.
Suppose that $n\ge 1$.
Every graph $H$ on $n$ vertices has pathwidth at most $(\tw(H)+1)\log_2 n$ (see~\cite{BodlaenderGilbertHafsteinssonKloks1995}, where logarithms have base two, and~\cite{bk1996}). 
Applying this bound to $G$ and using $\tw(G)\le 2$, we obtain $\max(\pw(G),1)\le 3\lceil\log_2(n+1)\rceil$.
Let $s=\min(|I|,|J|)$.
When the sizes differ, we first remove tokens from the larger set until the sizes agree, keeping at least $s$ tokens throughout.
If $s=0$, then both sets are now empty.
For $s\ge 1$, de Berg, Jansen, and Mukherjee~\cite{deBergJansenMukherjee2018} showed that we can transform one of the two independent sets of size $s$ into the other by single-token additions and removals while keeping at least $s-\max(\pw(G),1)$ tokens. 
Thus, $I$ and $J$ belong to the same component for the lower bound $s-3\lceil\log_2(n+1)\rceil$.
\end{proof}

The logarithmic bound of \cref{lem:tj2-threshold} on the number of tokens lost is best possible up to a constant factor.
De Berg, Jansen, and Mukherjee~\cite{deBergJansenMukherjee2018} also showed that graphs of treewidth two can force an arbitrarily large loss.
Building on their work, Marin~\cite{Marin2026} gave graphs of treewidth two with exactly two maximum independent sets.
Every sequence of additions and removals between these two sets passes through an independent set with $\Omega(\log n)$ fewer vertices.

We now set up the search.
For $k=0$, the two endpoints coincide.
Otherwise, we use the lower bound $t=k-1$ and search separately from each endpoint.
Each search keeps a set reachable from its endpoint.
While its size $s$ satisfies $s-t<3\lceil\log_2(n+1)\rceil$, it tests whether a larger set is reachable from the current set.
If so, it replaces the current set by a reachable set of size $s+1$.
Otherwise, it stops below the threshold.
Thus $q=s-t$ stays below $3\lceil\log_2(n+1)\rceil$ in every test.

If both searches reach the threshold, both final sets have at least $t+3\lceil\log_2(n+1)\rceil$ vertices.
By \cref{lem:tj2-threshold}, they belong to the same component for the lower bound $t$, so $I_t$ is reachable from $I_s$.
Two tasks remain.
First, we must test whether a larger set is reachable and, if it is, construct one.
Second, we must decide the answer when a search stops below the threshold.
We give the test and the comparison in \cref{sec:tj2-comparison}, and the construction in \cref{sec:tj2-algorithm}.

\subsection{Comparing components by their records}\label{sec:tj2-comparison}

In this section, we show how to test whether a larger set is reachable and how to decide the answer when a search stops below the threshold.
We define the record of a component, state in \cref{lem:tj2-structure} the properties of records that we need, and show how to compute the record of a given component (\cref{lem:tj2-order,lem:tj2-dp}).
Throughout \cref{sec:tj2}, a \emph{maximum of a component} $C$ is a set of largest size in $C$.
The maxima of $C$ need not be maximum independent sets of the graph.
As in \cref{sec:tj2-search}, we use $s$ for the current size and $q=s-t\geq 1$ for the number of extra tokens, that is, the number of tokens we may remove before adding one.
When we work on part of the graph starting with $r$ tokens, we keep $q$ unchanged and require at least $r-q$ tokens on that part.
Indeed, when all other tokens stay fixed, we may still remove $q$ tokens in total.
A negative lower bound has the same effect as zero.
We say that an independent set \emph{can be enlarged} if it can reach a larger set under the specified lower bound.
A $\ttTAR$ sequence is \emph{monotone} if it changes the occupancy of each vertex at most once.

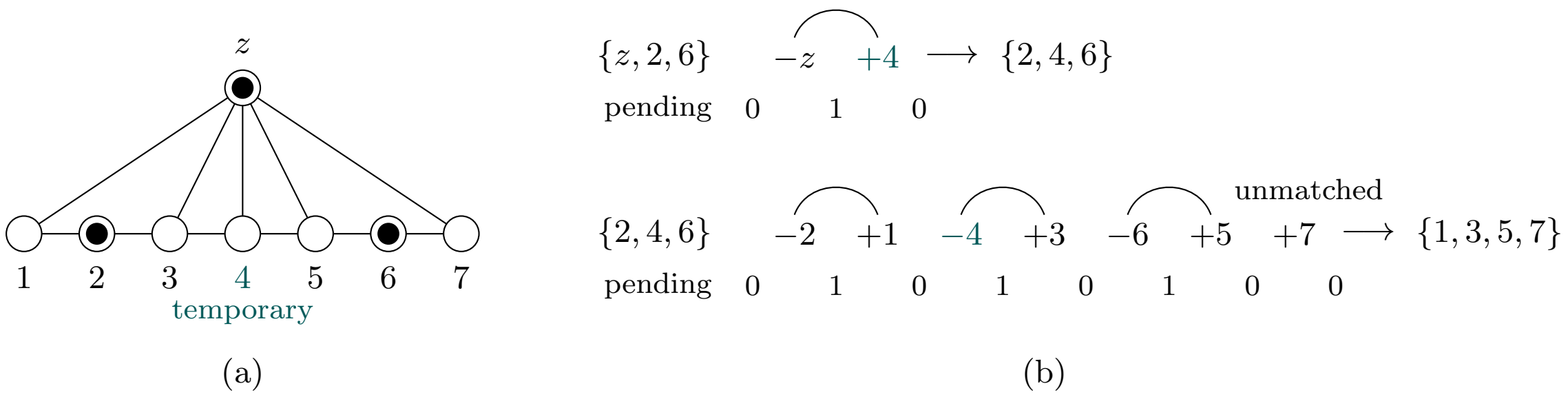
\begin{figure}[ht]
\centering
\begin{adjustbox}{max width=\textwidth}
\begin{tikzpicture}[font=\small,
  v/.style={circle,minimum size=3.4mm,inner sep=0pt,outer sep=0pt,draw,fill=white},
  tok/.style={v,path picture={\fill[black] (path picture bounding box.center) circle (1.05mm);}},
  lab/.style={inner sep=1pt},
  chg/.style={inner sep=1pt,text height=1.6ex,text depth=.25ex},
  ld/.style={font=\footnotesize,inner sep=1pt},
  hl/.style={text=teal!70!black}]
\foreach \i in {1,3,4,5,7}
  \node[v] (v\i) at ({0.7*(\i-1)},0) {};
\foreach \i in {2,6}
  \node[tok] (v\i) at ({0.7*(\i-1)},0) {};
\node[tok] (vz) at (2.1,1.4) {};
\foreach \p/\q in {1/2,2/3,3/4,4/5,5/6,6/7,z/1,z/3,z/4,z/5,z/7}
  \draw (v\p) -- (v\q);
\foreach \i in {1,2,3,5,6,7}
  \node[lab,below=3pt of v\i] {$\i$};
\node[lab,hl,below=3pt of v4] (l4) {$4$};
\node[ld,hl,below=1pt of l4] {temporary};
\node[lab,above=3.5pt of vz] {$z$};
\node[lab] at (2.1,-1.35) {(a)};
\begin{scope}[xshift=7.4cm]
  \node[chg] (c11) at (0,1.7) {$-z$};
  \node[chg,hl] (c12) at (0.8,1.7) {$+4$};
  \foreach \k/\lbl in {1/-2,2/+1,4/+3,5/-6,6/+5,7/+7}
    \node[chg] (c2\k) at ({0.8*(\k-1)},0) {$\lbl$};
  \node[chg,hl] (c23) at (1.6,0) {$-4$};
  \foreach \p/\q in {11/12,21/22,23/24,25/26}
    \draw[thin] (c\p.north) to[out=70,in=110,looseness=1.2] (c\q.north);
  \node[ld,anchor=south] at ([xshift=4pt,yshift=3pt]c27.north) {unmatched};
  \foreach \k/\val in {0/0,1/1,2/0}
    \node[ld] at ({0.8*\k-0.4},1.2) {$\val$};
  \foreach \k/\val in {0/0,1/1,2/0,3/1,4/0,5/1,6/0,7/0}
    \node[ld] at ({0.8*\k-0.4},-0.5) {$\val$};
  \node[lab,anchor=east] at (-0.75,1.7) {$\{z,2,6\}$};
  \node[ld,anchor=east] at (-0.75,1.2) {pending};
  \node[lab,anchor=east] at (-0.75,0) {$\{2,4,6\}$};
  \node[ld,anchor=east] at (-0.75,-0.5) {pending};
  \node[lab] at (1.51,1.7) {$\longrightarrow$};
  \node[lab,anchor=west] at (1.93,1.7) {$\{2,4,6\}$};
  \node[lab] at (5.51,0) {$\longrightarrow$};
  \node[lab,anchor=west] at (5.93,0) {$\{1,3,5,7\}$};
  \node[lab] at (2.4,-1.35) {(b)};
\end{scope}
\end{tikzpicture}
\end{adjustbox}
\caption[Two monotone sequences for an enlargement]{Enlarging $\{z,2,6\}$ with lower bound two.
(a) Dots mark the initial tokens.
Vertex $4$ gains a token in the first sequence and loses it in the second.
(b) Each row shows a matched order, with $-v$ for a removal and $+v$ for an addition.
The arcs join matched changes.
The numbers below each row count the pending pairs.
The addition of $7$ is unmatched.}
\label{fig:tj2-chain}
\end{figure}

Even when $q=1$, enlarging a set may require several monotone sequences.
For example, consider the path with vertices $1,\ldots,7$ in this order and another vertex $z$ adjacent to $1,3,4,5,7$.
The bags $\{z,i,i+1\}$, $1\leq i\leq 6$, form a path decomposition of width two.
From $\{z,2,6\}$ the only possible first jump replaces $z$ by $4$.
The jumps from $2$ to $1$, from $4$ to $3$, and from $6$ to $5$ then allow us to add $7$.
Under $\ttTAR$ with lower bound two we must also use $4$, since removing $2$ or $6$ first only allows us to put it back.
However, the only independent set of size four is $\{1,3,5,7\}$.
Thus we must both add and remove $4$.
\Cref{fig:tj2-chain}(a) shows the starting set in this example.

A set meets an edge if it contains at least one of its ends.
For a component $C$ with maxima of size $s$, we use the \emph{record} $(U,F,T)$, where $U$ is the union of its maxima, $F$ is their intersection, and $T$ consists of the edges met by every maximum.
An independent set $W$ \emph{fits} the record if $F\subseteq W\subseteq U$ and $W$ meets every edge in $T$.
We impose no size condition on $W$.
A set avoids $D$ if it is disjoint from $D$.

To see why we record edges as well as vertices, consider a graph consisting of a single edge $uv$ and use lower bound zero.
The two maxima are $\{u\}$ and $\{v\}$.
The empty set satisfies both vertex conditions, yet no maximum avoids $\{u,v\}$.
The requirement to meet $uv$ excludes this set.

We will use the following properties together.
In particular, the third property lets us decide whether we can leave all neighbors of a vertex unoccupied before adding it.
\begin{lemma}\label[lemma]{lem:tj2-structure}
Let $\tw(G)\leq 2$, let $s\geq 0$ and $q\geq 1$ be integers, and use lower bound $s-q$.
In \cref{it:tj2-structure-b,it:tj2-structure-c}, let $C$ be any component with maxima of size $s$.
\begin{enumerate}[(a)]
\item If a set $A$ of size $s$ can be enlarged, we can reach a set of size $s+1$ from $A$ by a chain of monotone $\ttTAR$ sequences between sets of size $s$, followed by one addition.\label[eitem]{it:tj2-structure-a}
In a component with maxima of size $s$, such chains connect the maxima.
\item Every set fitting the record of $C$ has size at most $s$.\label[eitem]{it:tj2-structure-b}
If a set of size $s$ fits, it is a maximum of its own component, and every maximum of that component fits the record of $C$.
\item Suppose that adding a new vertex with neighborhood $D$ to $G$ gives a graph of treewidth at most two.\label[eitem]{it:tj2-structure-c}
If a set fitting the record of $C$ avoids $D$, some maximum of $C$ avoids $D$.
\item Two components with maxima of size $s$ and the same record coincide.\label[eitem]{it:tj2-structure-d}
\end{enumerate}
\end{lemma}

The distinction between fitting a record and belonging to the component is important.
We use \cref{lem:tj2-structure}\cref{it:tj2-structure-b} to rule out an erroneous enlargement, and \cref{lem:tj2-structure}\cref{it:tj2-structure-d} to compare components.
Before proving the lemma, we show how to use it without listing the maxima.

For a monotone sequence from $A$ to $B$, the removals are $A\minus B$ and the additions are $B\minus A$.
Each removal must precede all additions adjacent to it.
These are the only order constraints imposed by independence.
The precedence constraints induce a partial order on the changes.
An \emph{ideal} of a partially ordered set is a subset containing all predecessors of its members.
We call an order of the changes a \emph{matched order} if it respects these constraints and pairs every removal with an adjacent addition by a matching covering all changes, with one possible exception.
When $|B|=|A|+1$, the last addition is unmatched and comes after all other changes.
At each prefix, the number of pairs whose removal has occurred but whose addition is pending must be at most $q$.
Before the possible last addition, this number is exactly the number of tokens lost.
\Cref{fig:tj2-chain}(b) shows how the two monotone sequences in the example each keep at most one pair pending.

\begin{lemma}\label[lemma]{lem:tj2-order}
If a monotone $\ttTAR$ sequence from $A$ reaches a larger set, a matched order from $A$ reaches a set of size $|A|+1$.
If no monotone $\ttTAR$ sequence from $A$ reaches a larger set, every monotone $\ttTAR$ sequence from $A$ to a set of size $|A|$ admits a matching as above.
\end{lemma}
\begin{proof}
We prove both assertions by viewing the changes as a partially ordered set: the modularity of the gain on its ideals selects the changes that we perform, and Hall's theorem matches the additions with the removals.\footnote{%
For bipartite graphs, Boury, Bulteau, Marchand, and Ponty~\cite{BouryBulteauMarchandPonty2026} (see also~\cite{BulteauMarchandPonty2021}) use the same projection onto a gain-maximizing ideal in their Division Lemma, and each of their starters corresponds to an inclusion-minimal ideal of positive gain.} 
For an ideal $I$, let its \emph{gain} $g(I)$ be its number of additions minus its number of removals.
The union and intersection of two ideals are ideals, and $g(I\cup J)+g(I\cap J)=g(I)+g(J)$.
Let $K$ maximize $g$ among the ideals of the proposed changes.
Intersecting each prefix $I$ with $K$ gives $g(I\cap K)\geq g(I)$.
Thus we can perform just the changes in $K$ in the given order.

For an enlargement, we take an inclusion-minimal ideal of positive gain that we can perform in some feasible order.
Its gain is one, since we can stop at the first positive gain.
It has no proper ideal of positive gain.
Otherwise, some proper ideal would maximize the gain within our chosen ideal, whose gain is one.
The preceding projection would make that proper ideal feasible.
We set aside the last change, which is an addition.
For equal sizes, a positive ideal would give a monotone enlargement by the same argument.
In either case, any subset of the remaining additions together with its predecessors has nonpositive gain.
By Hall's theorem we can match the remaining additions to the removals.
Their numbers are equal, and the bound on pending pairs follows from feasibility.
\end{proof}

We will need to choose both endpoints of a matched order.
When we wish to fix the starting set $A$, it suffices to put $U=F=A$ and $T=\emptyset$.

We prove the next lemma by dynamic programming over a tree decomposition of a special form, which we use again in \cref{sec:tj2-algorithm}.
A \emph{nice tree decomposition} with introduce edge nodes is a tree decomposition whose tree is rooted, whose root and leaves have empty bags, and in which every node $\nu$ other than a leaf has one of the following four types, where $\mathcal B_\nu$ denotes the bag of $\nu$~\cite{Cygan2015}.
\begin{itemize}
  \item \textbf{Introduce vertex.} The node has one child $\mu$, and $\mathcal B_\nu=\mathcal B_\mu\cup\{v\}$ for a vertex $v\notin\mathcal B_\mu$.
  \item \textbf{Introduce edge.} The node has one child $\mu$ with $\mathcal B_\mu=\mathcal B_\nu$, and it is labelled by an edge with both ends in $\mathcal B_\nu$.
  \item \textbf{Forget.} The node has one child $\mu$, and $\mathcal B_\nu=\mathcal B_\mu\minus\{v\}$ for a vertex $v\in\mathcal B_\mu$.
  \item \textbf{Join.} The node has two children $\mu_1$ and $\mu_2$, and both have the bag $\mathcal B_\nu$.
\end{itemize}
Every edge of $G$ labels exactly one introduce edge node.
For a node $\nu$, let $V_\nu$ be the union of the bags in the subtree rooted at $\nu$, and let $G_\nu$ be the graph on $V_\nu$ whose edges label the introduce edge nodes of this subtree.

For a graph $G$ of treewidth at most two, we can find a tree decomposition of width at most two in polynomial time.
Indeed, a nonempty graph of treewidth at most two has a vertex of degree at most two~\cite{Bodlaender1998}. 
We remove such a vertex, joining its neighbors if it has two and they are nonadjacent.
Since taking a minor does not increase treewidth~\cite{Diestel2025}, the resulting minor still has treewidth at most two and we can repeat this step. 
Starting with an empty bag, we restore the vertices in reverse order of removal.
For each vertex, we attach a bag consisting of the vertex and its neighbors at removal to any bag containing these neighbors.
From this decomposition, we compute in polynomial time a nice tree decomposition with introduce edge nodes, of width at most two and with $O(|V(G)|)$ nodes~\cite{Cygan2015}. 

\begin{lemma}\label[lemma]{lem:tj2-dp}
Let $G$ be an $n$-vertex graph of treewidth at most two and let $q\geq 1$.
Given $s$ and $(U,F,T)$, we can decide whether there is a matched order from a set $A$ of size $s$ fitting $(U,F,T)$ to a set $B$ of prescribed size $s$ or $s+1$.
We may prescribe membership in $B$ for any vertices.
In time $2^{O(q)}n^{O(1)}$, we can also return such a set $B$ whenever one exists.
\end{lemma}
\begin{proof}
We prove the lemma by dynamic programming over a nice tree decomposition with introduce edge nodes, of width at most two, and we bound the number of table entries by storing the loads of pending pairs as typical sequences.
We compute this decomposition in polynomial time as described before the lemma.

For an enlargement, we try each possible last addition $z$ separately.
We require $z\in B\minus A$ and omit its addition from the order.
This is safe since $B$ is independent.
We regard $z$ as coming after every change of the order, so a removal adjacent to $z$ always precedes it.
For equal sizes, there is no $z$, and we omit every condition involving $z$.

We now define what the table of a node stores.
A \emph{partial solution} at $\nu$ consists of two sets $A_\nu,B_\nu\subseteq V_\nu$, an order of the vertices of $(A_\nu\minus B_\nu)\cup(B_\nu\minus A_\nu)$ other than $z$, called the changes, and a set of disjoint matched pairs with the following properties.
\begin{itemize}
  \item Both sets are independent in $G_\nu$, every edge of $T$ in $G_\nu$ meets $A_\nu$, and $F\cap V_\nu\subseteq A_\nu\subseteq U$.
  \item The set $B_\nu$ satisfies the prescribed memberships on $V_\nu$, and $z\in B_\nu\minus A_\nu$ if $z\in V_\nu$.
  \item For every edge of $G_\nu$ joining a removal to an addition in the order, the removal precedes the addition.
  \item Each matched pair consists of a removal and an addition other than $z$ that are adjacent in $G_\nu$.
  \item Every change at a vertex of $V_\nu\minus\mathcal B_\nu$ is matched.
\end{itemize}
Every prefix of the order, including the empty prefix and the whole order, defines a \emph{cut}.
The \emph{load} of a cut is the number of matched pairs whose removal lies in the prefix and whose addition lies outside it.
The changes at vertices of $\mathcal B_\nu$, at most three, mark positions in the order.
These positions divide the order into at most four intervals, including the intervals before the first and after the last position.
The \emph{load sequence} of an interval lists the loads at its cuts, including the cuts at both ends, and is a single value if the interval is empty.
The \emph{signature} of a partial solution at $\nu$ consists of the following data:
\begin{itemize}
  \item the membership of each vertex of $\mathcal B_\nu$ in $A_\nu$ and in $B_\nu$;
  \item the numbers $|A_\nu\minus\mathcal B_\nu|$ and $|B_\nu\minus\mathcal B_\nu|$;
  \item the order of the marked positions and the set of those that are matched;
  \item the load sequences of the intervals.
\end{itemize}
The table $c_\nu$ is the set of signatures of partial solutions at $\nu$, and we call these signatures its entries.

The root $\rho$ has an empty bag, and $V_\rho=V(G)$.
Appending $z$ in the case of an enlargement, a partial solution at $\rho$ with the prescribed sizes and with all loads at most $q$ gives a matched order with the required endpoints.
Conversely, a matched order gives a partial solution at $\rho$ with the same loads, by omitting the possible last addition $z$.
Thus we answer the question by checking whether $c_\rho$ contains an entry with the prescribed sizes and with all loads at most $q$.

First consider the computation with the full sequences.
We compute the tables from the leaves to the root by the following rules.
\begin{itemize}
  \item \textbf{Leaf.} The table contains a single entry, with no bag vertices, zero counts and the load sequence $(0)$.
  \item \textbf{Introduce vertex $v$.} For each entry of $c_\mu$, we choose the memberships of $v$ consistent with $F\subseteq A\subseteq U$, with the prescribed memberships of $B$ and with the condition on $z$.
  If $v$ changes and $v\neq z$, we insert its change, unmatched, at any cut of any interval.
  The interval splits at this cut, and the load at the cut becomes the last value of the first part and the first value of the second part.
  No load changes, since no edge at $v$ belongs to $G_\nu$.
  \item \textbf{Introduce edge $uv$.} We keep the entries of $c_\mu$ in which neither set contains both $u$ and $v$, in which $A$ meets $uv$ if $uv\in T$, and in which the removal precedes the addition if one end is removed and the other added.
  If, in addition, one end is a removal and the other an addition other than $z$, and neither is matched, we also add the entry in which both are matched and every load at a cut between the two changes is increased by one.
  \item \textbf{Forget $v$.} We keep the entries of $c_\mu$ in which $v$, if it marks a position, is matched.
  We delete the memberships of $v$ and increase the two counts according to them, also when $v=z$.
  If $v$ marks a position, we erase the mark, keep the change in the order, and concatenate the two adjacent load sequences.
  \item \textbf{Join.} For each entry of $c_{\mu_1}$ and each entry of $c_{\mu_2}$ with the same memberships and the same order of the marked positions, and with disjoint sets of matched positions, we add the counts and unite the sets of matched positions.
  In each interval, we interleave the changes of the two children in all possible ways.
  Starting at the first entries of the two load sequences, we advance one index at a time and record the sum at each pair of indices visited.
\end{itemize}

We prove by induction from the leaves to the root that these rules give exactly the table $c_\nu$ of each node $\nu$.
The claim is clear at a leaf.
For an introduce vertex, introduce edge or forget node, applying the corresponding operation to a partial solution at $\mu$ gives a partial solution at $\nu$ with the computed signature.
Conversely, we restrict a partial solution at $\nu$ to $\mu$ as follows.
At an introduce vertex node, we delete $v$ and its change, if any.
This change is unmatched, since no edge at $v$ belongs to $G_\nu$.
At an introduce edge node, if the edge labelling $\nu$ forms a matched pair, we delete that pair and decrease by one the loads at the cuts between its two changes.
Both ends of this edge lie in $\mathcal B_\nu=\mathcal B_\mu$, so every change at a vertex of $V_\mu\minus\mathcal B_\mu$ remains matched.
At a forget node, we keep the same partial solution.
In each case, the rule produces the signature of the given solution from the signature of its restriction.
At a join node, we have $V_{\mu_1}\cap V_{\mu_2}=\mathcal B_\nu$, and no edge of $G$ joins $V_{\mu_1}\minus\mathcal B_\nu$ to $V_{\mu_2}\minus\mathcal B_\nu$, since no bag contains both of its ends.
Hence the union of two partial solutions at the children with compatible signatures, with their orders merged by an interleaving, is a partial solution at $\nu$.
Its loads are the sums recorded along the interleaving, since $G_{\mu_1}$ and $G_{\mu_2}$ have no common edge.
Conversely, every partial solution at $\nu$ splits in this way, assigning each matched pair to the child $\mu_i$ whose graph $G_{\mu_i}$ contains the edge joining the pair.
At the root, the test therefore detects a matched order exactly when one exists.
In the restriction of a feasible order every load is at most $q$, since we count only a subset of the pending pairs.
To keep the computation small, we use \emph{typical sequences}~\cite{bk1996,bjt2023}.
We delete consecutive repetitions and the nonempty interior of any consecutive part whose values all lie in the closed interval between its first and last values.
We repeat until neither rule applies.
An \emph{extension} of a sequence replaces each entry by one or more consecutive copies of it; for example, $(1,3,3)$ is an extension of $(1,3)$.
For sequences $a,b$, write $a\preceq b$ if $a$ and $b$ have extensions $a^\ast,b^\ast$ of equal length with $a^\ast_i\le b^\ast_i$ for every $i$.
This relation is transitive.
If $a\preceq b\preceq c$, we take a common extension of the two extensions of $b$ used for these comparisons and repeat the corresponding entries of the extensions of $a$ and $c$, which shows $a\preceq c$.
Each deletion preserves the relation in both directions.
Indeed, we may repeat the smaller endpoint to compare the shortened part with the original part, and the larger endpoint for the reverse comparison.

If $a\preceq b$, any cut in $b$ has a corresponding cut in $a$ under this comparison.
The same relation holds on each side of the cuts, including the cut values on both sides.
Concatenation and adding a common constant also preserve the relation.
For a join, suppose $a'\preceq a$ and $b'\preceq b$.
Take any interleaving of $a,b$ and repeat its positions to align each sequence with its primed sequence.
The primed sum is then bounded by the original sum at every position.
If both primed indices advance together, separate the advances, taking a decrease first if the changes have opposite signs.
The intermediate sum is at most the larger of the two adjacent sums.
Repeating the corresponding original position therefore gives the required comparison.
Omitting idle steps gives an interleaving of $a',b'$ whose sum sequence is related by $\preceq$ to the given one.

After each operation we shorten the sequences and discard entries with a load exceeding $q$.
By the preceding comparisons, every stored entry has a realization with the same bag data and counts and with actual sequences related by $\preceq$ to its stored sequences.
This follows by induction from the leaves, making the corresponding cuts and interleavings in the realizations.
Conversely, for the restriction of a feasible order, the same induction gives an entry whose stored sequences are related by $\preceq$ to the actual ones.
Such an entry survives since this relation cannot increase the maximum on the left.
Thus the test at the root remains exact.

A shortened sequence with values in $\{0,\ldots,q\}$ has length $O(q+1)$ and there are $2^{O(q+1)}$ possibilities.
Indeed, unless the sequence is constant, a minimum and a maximum occur consecutively, since otherwise we could shorten the part between them.
Reversing the sequence if necessary, take the first minimum followed by the last maximum.
They are consecutive.
The prefix ending at this minimum has a unique minimum at its end.
Its preceding entry, if present, must be the unique maximum of the prefix with the last entry removed, again by the shortening rule.
Continuing backwards, we obtain alternating maxima and minima, with the maxima strictly decreasing and the minima strictly increasing.
Their two sets of values determine the prefix.
The reversed suffix starting from the other end has the same description with the roles interchanged.
This proves both bounds.

There are only constantly many bag orders, membership bits and matching choices per bag, and polynomially many pairs of counts.
Even at a join, trying all pairs of entries and all interleavings of their shortened sequences takes $2^{O(q)}n^{O(1)}$ time.
To recover $B$, we fix its membership bits one at a time, retaining a choice for which the test succeeds.
\end{proof}

Assuming \cref{lem:tj2-structure}, we start with $U=F=A$ and with $T$ consisting of all edges met by $A$.
We test for a matched order from any fitting set of size $s$ to a larger set.
If the test fails, for every possible endpoint of size $s$ we add its vertices to $U$, remove the vertices it omits from $F$, and remove the edges it misses from $T$.
It suffices to test each vertex once for each occupancy and each edge once with both ends unoccupied by \cref{lem:tj2-dp}.
We repeat until we detect an enlargement or the record stops changing.
Each change adds a vertex to $U$ or removes an element from $F$ or $T$.

If $A$ cannot be enlarged, every maximum of its component fits the final record.
Indeed, \cref{lem:tj2-structure}\cref{it:tj2-structure-a} gives a chain of monotone sequences to each such maximum, and \cref{lem:tj2-order} supplies the matchings.
Conversely, throughout the computation every fitting set fits the record of the component of $A$.
By \cref{lem:tj2-structure}\cref{it:tj2-structure-b}, no fitting set of size $s$ can be enlarged, and every endpoint of size $s$ used in an update also fits that component's record.
Thus we obtain precisely its record.
If $A$ can be enlarged, the chain in \cref{lem:tj2-structure}\cref{it:tj2-structure-a} reaches a first set admitting a monotone enlargement.
By \cref{lem:tj2-order}, each preceding monotone sequence admits a matching.
Hence the computation must detect an enlargement.
Its witness may start at a fitting set whose reachability is unknown.
We will construct a reachable larger set separately.

Assuming \cref{lem:tj2-structure}, we can now settle the cases of the search left open in \cref{sec:tj2-search}.
When a search stops below the threshold, the test has failed, so its final set cannot be enlarged.
This set is then a maximum of its component, and the computation gives the size $s$ and the record of this component.
If only one search stops below the threshold, the two components have different maximum sizes, so $I_t$ is not reachable from $I_s$.
If both do, $I_t$ is reachable from $I_s$ if and only if the two sizes and records agree, by \cref{lem:tj2-structure}\cref{it:tj2-structure-d}.

\subsection{The bipartite case and same-side terminals}\label{sec:tj2-bip}

In this section, we prove \cref{lem:tj2-structure} for bipartite graphs, using monotone sequences, and then extend the argument to two terminals on the same side of a bipartition.
Here independent sets correspond to the ideals of an order, and their sizes add up modularly under union and intersection of ideals.
We will also use this argument on one side of a separation.
For a bipartition $(P,Q)$, we order the vertices by $p<v$ for each edge $pv\in E(G)$ with $p\in P$ and $v\in Q$.
Each independent set $A$ corresponds to the ideal $I=(P\minus A)\cup(Q\cap A)$.
Every ideal $I$ arises in this way, since all neighbors of vertices in $I\cap Q$ lie in $I\cap P$.
We compare independent sets by inclusion of their ideals.
For an ideal $I$, we use $h(I)=|P|-|I\cap P|+|I\cap Q|$ for the size of the corresponding independent set.
When speaking of the size of an ideal in this argument, we mean $h(I)$.
As in \cref{lem:tj2-order}, every pair of ideals $I$ and $J$ satisfies $h(I\cup J)+h(I\cap J)=h(I)+h(J)$, which we call the \emph{size identity}.
Bulteau, Marchand, and Ponty~\cite{BulteauMarchandPonty2021} prove this identity for the same correspondence (see also the journal version~\cite{BouryBulteauMarchandPonty2026}). 
With our $P$ and $Q$ as their left and right parts, their licit subsets are our ideals, and their balance of an ideal $I$ is $|P|-h(I)$.
Increasing an ideal means removing tokens from $P$ and adding tokens to $Q$.
Exchanging $P$ and $Q$ reverses the order.

Suppose that a $\ttTAR$ sequence starts at an ideal $L$ and stays in the interval $[L,H]$ of ideals containing $L$ and contained in $H$.
For each successive ideal $J$, we can reach an ideal $K\supseteq J$ in this interval by an increasing sequence from $L$ with $h(K)\geq h(J)$.
To see this, we start with $K=L$ and update it as $J$ changes.
If the change adds an element outside $K$, we append the same change to the sequence to $K$.
Its predecessors are present, and the new size is at least that of the new $J$.
Otherwise, we keep the sequence temporarily.
In both cases let $J^+$ be its endpoint.
We choose $K$ maximizing $h$ in $[J,J^+]$ for the new $J$.
Intersecting each ideal on the sequence to $J^+$ with $K$ cannot decrease its size, since its union with $K$ lies in $[J,J^+]$.
Deleting repetitions gives the required increasing sequence.

In a bipartite graph, if an independent set can be enlarged, then a monotone $\ttTAR$ sequence enlarges it.
Lokshtanov and Mouawad~\cite{LokshtanovMouawad2019} proved the equivalent statement for vertex covers.
We include a proof with ideals, since we use it again to describe the maxima.
Now consider any $\ttTAR$ sequence starting at $I$ of size $s$.
We follow both $J\cap I$ and $J\cup I$ as $J$ runs along the sequence.
Exactly one changes at each move.
Until one first exceeds size $s$, the unchanged one has size at most $s$, so the changed one has size at least $h(J)$.
Consequently, if $I$ can be enlarged, one of these two sequences gives an enlargement.
By the preceding argument in the appropriate order, a monotone sequence suffices.
We may stop just before its last addition.

If $I$ is a maximum, both projections always stay in its component.
In particular, the union and intersection of two maxima are maxima, since their sizes sum to $2s$.
Thus there are a least maximum $L$ and a greatest maximum $H$.
If two maxima satisfy $I\subseteq J$, then $J$ is reachable from $I$ by an increasing sequence.
Indeed, first taking unions with $I$ confines the sequence to ideals containing $I$.
We can then take intersections with $J$ by applying the same argument from the other end of the sequence.
We can now make it increasing.
Therefore any maximum is reachable from any other through their union, changing each vertex at most once.

Every ideal in $[L,H]$ has size at most $s$.
Otherwise, intersecting the increasing sequence from $L$ to $H$ with an ideal of largest size in that interval would enlarge $L$ (by the Division Lemma~\cite{BouryBulteauMarchandPonty2026} applied to the subgraph induced by $H\minus L$). 
The same projection reaches every ideal of size $s$ in the interval.
Moreover, by \cref{lem:tj2-order}, the changes from $L$ to $H$ admit a perfect matching along edges of $G$.
Every maximum meets all these edges, since each pair contributes at most one token and their total contribution is fixed.
Every fitting set belongs to $[L,H]$ by the vertex conditions and meets the matching edges by the edge condition.
Thus every fitting set is itself a maximum of this component.
Consequently, all parts of \cref{lem:tj2-structure} hold for bipartite graphs.

We next extend this argument to a bipartite graph together with two vertices on the same side of its bipartition, which is the situation on the bipartite part of a separation.
Suppose that we can add either of two vertices $a,b$ to a bipartite graph on $Y$, placing both in $Q$.
We call $a,b$ the \emph{terminals}.
We call $Y$ the interior and say that a set in $Y$ allows a terminal if it contains no neighbor of that terminal.
Moving up in the order on $Y$ preserves every terminal already allowed.
Hereafter $Y+e$ denotes $Y\cup\{e\}$, and we use the same notation for other sets and vertices.
When specifying a $\ttTAR$ sequence, we identify a vertex set with the subgraph it induces.
The two arguments address different restrictions.
First we allow at most one terminal to be occupied.
Then we consider sequences for which a token on either terminal may be needed to maintain the lower bound.

Before the two arguments, we compare two intervals of ideals with the same lower endpoint $L$.
In each interval $[L,H_i]$, $i=1,2$, suppose the endpoints are maxima of the same component and $H_i$ is reachable from $L$ by an increasing sequence with a matching as above.
We allow the two intervals to come from different graphs on the interior and one terminal, with the same starting size and lower bound.
If the terminal stays fixed throughout an interval, we describe the sets of that interval by their interior ideals.
We take $H_i$ to be the greatest maximum in its own component.
The changes along the increasing sequence from $L$ to $H_i$, in their order, form the \emph{list of changes} of $[L,H_i]$.
A \emph{proposed set} is a set whose changes from $L$ are contained in the union of the two lists of changes.

The next lemma gives conditions under which a proposed set makes none of the changes exclusive to the first interval.
We use it in the proof of \cref{lem:tj2-exclusive} and again in \cref{sec:tj2-split}.
\begin{lemma}\label[lemma]{lem:tj2-two-intervals}
Let $W$ be a proposed set.
Suppose that $W$ meets every edge met by all maxima in the two intervals.
Suppose also that, starting at $H_2$, performing only the changes of $W$ in $H_1\minus H_2$ in their original order preserves independence in the graph of the second interval.
Then $W$ makes none of the changes in $H_1\minus H_2$.
If the matchings use only edges inside $Y$, the assumption on edges is needed only for edges inside $Y$.
\end{lemma}
\begin{proof}
To rule out changes of $W$ in $H_1\minus H_2$, we replay them from $H_2$ and use the matching to compare their losses with those of the sequence to $H_1$.
For a removal in $H_1\minus H_2$, its matched addition also lies outside $H_2$, since $H_2$ is an ideal.
The edge of this pair is met by all maxima in the two intervals.
Indeed, in the second interval neither end changes.
By the assumption on edges, if $W$ makes this removal it also makes the addition.

We delete from the sequence to $H_1$ all changes other than those of $W$ in $H_1\minus H_2$.
At every prefix each deleted addition has its matched removal deleted earlier.
Thus at every prefix the retained changes lose at most as many tokens as the corresponding prefix of the sequence to $H_1$.
At the end their net change is nonnegative.
Hence replaying these changes from $H_2$ gives a $\ttTAR$ sequence in the graph of the second interval, with the same lower bound.
If some change were retained, the replay would therefore give either an enlargement or a maximum strictly above $H_2$, a contradiction.
Since we used the assumption on edges only for edges of the matchings, the last assertion follows.
\end{proof}

The next lemma gives the first argument, in which at most one terminal may be occupied.
\begin{lemma}\label[lemma]{lem:tj2-exclusive}
Start with $c$ tokens in $Y$ and neither terminal occupied, with lower bound $c-q$.
Suppose that we add the edge $ab$, so the two terminals cannot be occupied together.
If we can enlarge the set, we can do so using at most one of the terminals throughout.
Otherwise, every set of size $c$ fitting the record of the starting component and omitting both terminals is reachable within $Y$.
\end{lemma}
\begin{proof}
The idea is to compare each sequence with its intersection and union with a fixed ideal, as in \cref{sec:tj2-bip}.
We first use this comparison to replace a sequence that may switch between the terminals by one that uses only one of them, and then use it to show that the fitting sets are reachable when no enlargement is possible.
We intersect and unite the ideals of the sequence with its initial ideal, ignoring the edge $ab$ in the order.
The intersection never uses either terminal, and the union uses just the terminals of the current set.
Thus both projections respect the edge.
As before we can follow them up to the first projected enlargement.
The decreasing direction uses neither terminal.

In the increasing direction we adapt the argument for the interval $[L,H]$ in \cref{sec:tj2-bip}.
Here $L$ is the initial ideal on $Y$.
At each interior ideal $J$ in the union projection we maintain an increasing sequence to $J^+\supseteq J$ on $Y$, possibly adding one terminal during the sequence and keeping it thereafter.
Its final size, counting that terminal, is at least the current size including the current terminal, if any.
We append a new interior change outside $J^+$ as before.
A terminal already kept remains compatible, since moving up only removes its neighbors.
A change within $Y$ changes both sizes by the same amount when we append it, so the sequence remains feasible.
If the current set uses a terminal and we keep none, we can add the current one.

Let $J^+$ now denote the resulting interior endpoint.
Among the ideals maximizing $h$ on $[J,J^+]$, we choose one, say $K$, maximal under inclusion.
Here $h$ counts only tokens in $Y$.
We intersect the interior sequence with $K$.
If $K$ allows the retained terminal, so does the intersection with every prefix after its addition.
Otherwise we omit that terminal throughout.
For each prefix $Z$ after its addition, $Z\cup K$ strictly contains $K$, since $Z$ allows the terminal.
Thus $h(Z\cup K)<h(K)$ and $h(Z\cap K)>h(Z)$, which pays for the omission.
If we still need a terminal to attain the current size, we add the current one at $K$.
The inclusion $J\subseteq K$ allows this addition.
Thus a projected enlargement can be attained with just one terminal available.

Suppose now that no enlargement is possible.
Let $L$ now denote the least maximum reached in $Y$ alone.
Every maximum in the full component contains $L$ in ideal coordinates, since intersection with $L$ gives a maximum reachable in $Y$.
For $e\in\{a,b\}$ let $H_e$ be the greatest maximum reached from $L$ in $Y+e$.
By applying the increasing argument to the union projection from $L$, the interior ideal of each full maximum lies below the interior of some $H_e$.
Indeed, the resulting increasing sequence ends at a maximum in one of these two graphs.

If the two interiors are comparable, every fitting set of size $c$ omitting both terminals lies between $L$ and the larger endpoint, by the vertex conditions.
It is reachable in that bipartite graph by \cref{sec:tj2-bip}.
The increasing sequence to this set keeps the terminal absent.
Suppose then that the interiors are incomparable.
Each $H_e$ uses $e$.
Otherwise the increasing sequence to $H_e$ would stay in $Y$, placing its endpoint below the other maximum as well.
Neither allows the other terminal in place of its own.
For example, if $H_a$ allowed $b$, we could exchange $a$ for $b$ since $q\geq 1$.
Taking unions of the resulting ideal with the increasing sequence from $L$ to $H_b$ gives a feasible sequence in $Y+b$.
Indeed, each intersection lies in $[L,H_b]$ and has size at most $c$.
The final union would be a full maximum whose interior strictly contains both interiors, contradicting the preceding bound.
It follows that a maximum using $e$ lies in $[L,H_e]$, because any larger interior ideal still allows $e$.

We apply \cref{lem:tj2-two-intervals} to a fitting set of size $c$ omitting the terminals.
All maxima belong to one of the two intervals, so the fitting set meets every edge met by all maxima in the two intervals.
By the vertex conditions, its changes from $L$ are contained in the union of the two lists of changes.
In replaying its changes exclusive to $H_a$ from $H_b$, each required predecessor is common or is itself a retained change.
No terminal is added, so $b$ can stay occupied.
Thus there are no such changes.
Interchanging $a,b$ gives the same conclusion for $H_b$.
The proposed set lies in both intervals, and the increasing sequence from $L$ reaches it in $Y$.
\end{proof}

We next keep one terminal fixed in each of two bipartite graphs.
The sequence in the following lemma may change which terminal is available.
\begin{lemma}\label[lemma]{lem:tj2-alternate}
Let $M$ be an independent set of size $c$ in $Y$ allowing both terminals, that is, containing no neighbor of either one.
For each $e\in\{a,b\}$, suppose that $M+e$ is the greatest maximum of its component in $Y+e$ with lower bound $c+1-q$, and that every maximum there contains $e$.
Consider a sequence of independent sets in $Y$ starting at $M$ and changing at most one vertex at a time.
At each position we may specify a subset of the terminals allowed by the current set.
This subset changes only when the interior set stays fixed.
Suppose the interior size is at least $c-q$, and at least $c+1-q$ when the subset is empty.
Then the size is at most $c$.
At size $c$, the ideal lies below $M$.
For each terminal specified at that position we can reach the interior by a decreasing sequence from $M$ keeping this terminal fixed.
\end{lemma}
\begin{proof}
To prove the lemma, we first treat sequences staying below $M$, maintaining for each current ideal an increasing sequence in the reversed order that may carry a terminal, and then project a general sequence by intersection and union with $M$.
We use the reversed order, so the changes away from $M$ remove vertices of $Q$ and add vertices of $P$.

For each current ideal $J$ in the reversed order we maintain an increasing sequence in this order to $J^+\supseteq J$ with $h(J^+)\geq h(J)$.
We start this sequence with one terminal occupied and may remove it once.
The sequence respects the lower bound $c+1-q$ including this token.
We may suppose that $J^+$ maximizes $h$ on $[J,J^+]$ by the intersection argument in \cref{sec:tj2-bip}.
Intersecting in the reversed order only reduces the set of occupied neighbors of the terminal.
If $h(J^+)=h(J)$, we may project all the way to $J$.
When a terminal is specified, we may then keep it throughout, since all its neighbors occupied along the projected sequence are occupied at $J$.

To update the sequence we need only append a change when an element outside $J^+$ is added to $J$.
If $h(J^+)>h(J)$ or no terminal is specified, then $h(J^+)\geq c+1-q$.
We may therefore remove a retained terminal before adding a conflicting neighbor.
When the change removes a token instead, it needs no such removal.
There is enough room for that change because $h(J^+)>h(J)$ gives one extra token, or because the new interior size with no specified terminal is at least $c+1-q$.
In the remaining situation $J^+=J$ and a specified terminal can stay throughout the change.
We again maximize on the new interval as above.
The same projection works for a change of specified subset alone.

We cannot reach $h(J^+)>c$.
With a terminal still present we would have an enlargement in one of the two graphs.
After removing it we would at least reach a maximum there omitting the terminal.
At $h(J)=c$ we can therefore project to $J$ and keep any one specified terminal.

For a general sequence we follow intersection and union with $M$ in the original order.
The intersection permits every specified terminal, since $M$ allows both.
The union always permits both, so we can follow it with $a$ present.
Until either size exceeds $c$, the changed projection has at least the current interior size.
When the specified subset becomes empty, both projections also satisfy the stronger lower bound, by the size identity and the two upper bounds.
The preceding argument bounds the size at the intersection by $c$, and the hypothesis on $M+a$ bounds the size at the union by $c$.
At interior size $c$ both attain $c$, and the union must equal $M$, since $M+a$ is the greatest maximum.
The assertion follows from the one for the intersection.
\end{proof}

\subsection{The general case: induction and separations}\label{sec:tj2-split}

In this section, we prove \cref{lem:tj2-structure} for all graphs of treewidth at most two, by induction on $|V(G)|$, simultaneously for all $s$ and $q$.
We separate $G$ at one or two vertices, apply the induction hypothesis to the smaller parts, and treat the bipartite part of a separation at two vertices by \cref{sec:tj2-bip}.
We first settle the graphs that are disconnected, have a cut vertex or are odd cycles.
We then separate the remaining graphs at two vertices and distinguish starting sets that occupy a terminal from those that avoid both terminals.
The bipartite case includes the empty graph.
We explain first how we use the induction hypothesis.
Throughout, we consider $\ttTAR$ sequences in $G$ with lower bound $s-q$ from a starting set $A$ of size $s$.
For $H\subseteq V(G)$ we denote $A\cap H$ by $A_H$ and call it the \emph{starting restriction} on $H$.
The \emph{loss} on $H$ is the initial number of tokens on $H$ minus the current number.
A \emph{projection} of a sequence to $H$ deletes the changes outside $H$.
It is \emph{feasible} as long as the loss on $H$ is at most $q$.
When the starting restriction cannot be enlarged on $H$, the loss on $H$ stays nonnegative while the projection is feasible.

In particular, suppose that we partition the vertices into parts on each of which the starting restriction cannot be enlarged.
Every projection is feasible.
Indeed, at the first violation only one loss changes, and all other losses are nonnegative.
The total loss would exceed $q$.
Thus there is no enlargement, and at every maximum each part is at its initial size.
Conversely, we can perform a local sequence with all outside tokens fixed whenever these tokens have no neighbor among the vertices used.
Such a sequence preserves monotonicity.
These two observations explain our choice of parts below.

When a part $H$ starts with $m$ tokens, its components for the lower bound $m-q$ and their maxima are \emph{local}, as in \cref{sec:tj2-comparison}.
The components of $G$ for the lower bound $s-q$ are \emph{global}, and so are the maxima of the global component under consideration.
Suppose that every maximum of $C$ projects on $H$ to a maximum of a local component $K$.
Then every set fitting the record of $C$ restricts to a set fitting the record of $K$.
Indeed, each vertex or edge condition of $K$ holds on every projection, even if some maxima of $K$ do not occur as projections.
We use \cref{it:tj2-structure-b} on the smaller graph to bound the local size.
When equality holds, the local component of the restriction may differ from $K$, but its maxima still fit the record of $K$.
Consequently, a vertex absent from all maxima of $K$ remains absent.
Also, by \cref{it:tj2-structure-c} on $H$, any set of vertices that no maximum of $K$ avoids is still unavoidable, provided adjoining a vertex with that neighborhood preserves the treewidth bound.
We use only these consequences when we repeat a loss argument from a fitting set of size $s$.

The \emph{separating vertices} are the cut vertex or the two terminals at which we separate $G$ below.
For \cref{it:tj2-structure-a}, we look for a chain as in that assertion leading to an enlargement or to a set of size $s$ with fewer occupied separating vertices.
If neither is possible, we prove that no enlargement is possible and that no reachable set of size $s$ uses fewer separating vertices.
We also connect all maxima having this minimum number of occupied separating vertices.
Every maximum using more separating vertices must then admit a chain decreasing their number.
Otherwise the same argument starting there would exclude our initial maximum.
The chains can be reversed.
For \cref{it:tj2-structure-b,it:tj2-structure-c} we will show the following facts for a fitting set $W$.
\begin{itemize}
\item We have $|W|\leq s$, and equality precludes enlargement.
At equality, any vertex absent from every maximum of $C$ is also absent from every maximum reachable from $W$.
\item If $W$ avoids $D$ as in \cref{it:tj2-structure-c}, or if $|W|=s$ and a maximum reachable from $W$ avoids $D$, some maximum of $C$ avoids $D$.
\end{itemize}
Taking $D$ to be a vertex or the ends of an edge gives the remaining conditions in \cref{it:tj2-structure-b}.
Finally, if another component has the same record as $C$ and the same maximum size, we compare their local components.
Suppose that every maximum of the first local component $K$ occurs as a projection.
Suppose also that all maxima of the second global component project to maxima of a single local component $K'$ of the same maximum size.
By \cref{it:tj2-structure-b} on $H$ the maxima of $K'$ fit the record of $K$.
Conversely, any occupancy, vacancy or missed edge witnessed by a maximum of $K$ occurs in the first global component and hence also in the second.
It is therefore witnessed by a maximum of $K'$.
Thus the local records agree, and \cref{it:tj2-structure-d} on $H$ gives $K=K'$.

If $G$ is disconnected, we take its connected components as parts.
If a restriction can be enlarged on a part, we can enlarge the whole set by leaving all other parts fixed.
Otherwise, we can realize all combinations of local maxima by changing one part at a time.
The preceding observations prove \cref{it:tj2-structure-a}--\cref{it:tj2-structure-d}, applying \cref{it:tj2-structure-c} separately to each part.

Suppose that $u$ is a cut vertex, and let $P_1,\ldots,P_d$ be the vertex sets of the connected components of $G-u$.
First let $u$ be occupied.
We try to enlarge the restriction to any $P_i+u$, or to reach a local maximum omitting $u$ there.
Either sequence can be carried out with the other parts fixed, since they already avoid the neighbors of $u$.
If both attempts fail for every $i$, every local maximum requires $u$.
Let $d_i$ be the loss on $P_i+u$ and let $\delta$ be one if $u$ is absent and zero otherwise.
While the projections are feasible, $d_i\geq\delta$, and the total loss $\sum_i d_i-(d-1)\delta$ is at least each $d_i$.
The inequality rules out a first failure for a change inside one part, by using it for the changed loss and the unchanged bounds on all other parts.
Removing $u$ increases the total loss and every local loss by one, and adding $u$ decreases them by one.
Thus all projections are feasible.
All maxima contain $u$, and all combinations of local maxima can be realized.

Now let $u$ be unoccupied.
We first test for enlargement on each $P_i$.
If none is possible, we ask which parts have a maximum avoiding $N_G(u)$, the set of neighbors of $u$.
If all do, we attain these maxima independently and add $u$.
If at least two do not, we project to the $P_i$ alone.
Whenever $u$ is occupied, each of these two parts loses at least one token.
Thus the total loss $\sum_i d_i-\delta'$ bounds each loss $d_i$ on $P_i$, where $\delta'$ indicates the presence of $u$.
As above there is no first failure, and $u$ is absent from every maximum.
All combinations of local maxima occur.

It remains to consider a unique part $P_j$ with no maximum avoiding $N_G(u)$.
We fix maxima in the other parts avoiding $N_G(u)$ and test for enlargement on $P_j+u$.
If this fails, $P_j+u$ and the other $P_i$ form a partition to which the loss argument applies.
Every maximum on $P_j+u$ can be used with the fixed maxima outside, and every maximum on another part can be used with $u$ absent.
We can connect all global maxima with $u$ absent by first choosing the fixed outside maxima, then changing $P_j+u$, then adjusting the other parts.
The induction hypothesis supplies chains for all these changes.

A vertex is \emph{compulsory} if every global maximum contains it.
Meeting an edge is compulsory if every global maximum meets it.
In each of these arguments the local size bounds give the required bound, counting the repeated $u$ just once when it is compulsory.
At equality the loss argument still applies by induction.
In the case of two parts unable to avoid $N_G(u)$, this uses \cref{it:tj2-structure-c} with the deleted vertex $u$ added back.
All vertex and edge conditions follow from the projections.
For an edge from $u$ to a part excluding $u$, any local maximum there occurs with $u$ absent, so a compulsory meeting of that edge already forces its other end in the local record.
The arguments also identify components having equal records.
In the only case where $u$ can be both present and absent at maxima, $P_j$ is determined by comparing any two maxima with these different occupancies.
It is the unique part losing a token when $u$ is present.
The same comparison works for fitting sets of size $s$, since all their local bounds are attained.

For \cref{it:tj2-structure-c}, when $u$ has constant occupancy at maxima we use the corresponding combinations of local maxima.
If $u$ is absent throughout in the partition with $P_j+u$, we may delete $u$ from that part.
Indeed, \cref{it:tj2-structure-a} there connects its maxima by chains keeping $u$ absent, and the same maxima then occur on $P_j$.
Suppose $u$ has both occupancies.
If $D$ lies in one $P_i$ with $i\ne j$, we can keep $u$ absent and realize the avoidance there.
If $D\subseteq P_j+u$, we realize it there and use maxima avoiding $N_G(u)$ outside.
Otherwise, when $W$ omits $u$, we require avoidance of $u$ as well as $D$ on $P_j+u$.
When $W$ contains $u$, we require avoidance of $N_G(u)$ as well as $D$ in each other part.
The restrictions of $W$ witness these conditions, and \cref{it:tj2-structure-c} supplies the required local maxima.
To check the treewidth bound for the extra requirements, let $v$ be the new vertex adjacent to $D$.
A path from $v$ to $u$ through another part meeting $D$ can be contracted to an edge for the first requirement.
For the second, we contract such a path to identify $v$ with $u$.
If $u\in D$, we can use $vu$ itself.
Deleting the unused vertices and edges gives the desired graphs as minors.
Here and below we use that taking a minor cannot increase treewidth.

We may now assume that $G$ is 2-connected and nonbipartite.
Suppose first that $G$ is an odd cycle.
Between consecutive tokens in cyclic order we need at least one empty vertex.
When the size is below the independence number, there are at least two further empty vertices.
If they are in the same gap we can add a token.
Otherwise, we take two successive gaps with extra space and shift the intervening tokens one position toward the first gap, starting at that end.
Each change replaces a token by a neighbor, and the second gap now allows an addition.
The empty set allows an immediate addition.
At maximum size there is one extra empty vertex, which we can move from gap to gap by the same shifts.
All maximum independent sets are rotations of one another, and shifting a token next to the extra space moves the unique pair of consecutive vacancies two positions around the odd cycle.
Hence all maximum independent sets belong to the same component, proving \cref{it:tj2-structure-a}, \cref{it:tj2-structure-b} and \cref{it:tj2-structure-d}.
For \cref{it:tj2-structure-c}, the new vertex can have at most two neighbors on the cycle.
Otherwise, contracting the arcs between three of its neighbors to edges gives a $K_4$ minor, which is impossible by the degree bound stated before \cref{lem:tj2-dp}.
If $D$ is nonempty, deleting it leaves a union of paths on at least $2s-1$ vertices.
The larger side of a bipartition therefore contains an independent set of size $s$ avoiding $D$.

For the remaining graphs we use the following separation.
We give its construction also for a prescribed vertex or set $D$, since we must control the part where we apply induction.
\begin{lemma}\label[lemma]{lem:tj2-separation}
Let $G$ be 2-connected, nonbipartite, of treewidth two, and different from an odd cycle.
The vertex set $V(G)$ is the disjoint union of $S=\{a,b\}$, $Y$, $X$ and $Z$, with no edges between distinct sets among $Y,X,Z$.
The graph on $Y\cup S$ with $ab$ deleted is bipartite and contains an even $a,b$-path.
If $ab$ is an edge, $X$ is empty.
Otherwise the graph on $X\cup S$ is bipartite and contains an odd $a,b$-path.
We can require $Z\ne\emptyset$.
Moreover,
\begin{enumerate}[(a)]
\item if $G-r$ is nonbipartite, we can require $r\in Z$,\label[eitem]{it:tj2-separation-a}
\item if $|D|\geq 2$ and adjoining a vertex with neighborhood $D$ preserves treewidth two, we can require $D\subseteq Z\cup S$, allowing $Z=\emptyset$.\label[eitem]{it:tj2-separation-b}
\end{enumerate}
\end{lemma}
\begin{proof}
We build $G$ from its edges by series and parallel compositions and take $S$ to be the two ends of a lowest nonbipartite graph in this construction; to obtain \cref{it:tj2-separation-a,it:tj2-separation-b}, we choose this graph so that it avoids a given vertex.
We first prove \cref{it:tj2-separation-a}.
A 2-connected graph of treewidth at most two is series-parallel~\cite{Bodlaender1998}, and the ends of any edge can serve as its terminals~\cite{Eppstein1992}. 
We keep an edge incident with $r$ and repeatedly delete a vertex of degree two other than its ends, joining its two neighbors if necessary.
Until only the kept edge remains, a series-parallel construction of the current graph with the ends of this edge as terminals must use a series composition.
Since the graph is simple, a lowest such composition joins two edges at a vertex of degree two distinct from the terminals, and we can delete this vertex.
The graph stays 2-connected while it has at least three vertices, since a path through the deleted vertex can use the edge joining its neighbors instead.
Its treewidth cannot increase, since the operation gives a minor.

Initially each edge represents itself.
At a deletion we join the two incident graphs in series at the deleted vertex and, if the edge between its neighbors already exists, in parallel with the graph it represents.
These operations construct $G$ from edges by series and parallel compositions.
At any stage the two ends of a represented edge are the only vertices of its graph that may have neighbors outside it.
Consider a nonbipartite graph in this construction with both children bipartite.
A series composition of bipartite graphs is bipartite, since we can make their colorings agree at the shared vertex.
Thus the two children are joined in parallel, and their paths between the common ends have opposite parities, since otherwise we could make their colorings agree at both ends.
We may choose such a subgraph avoiding $r$.
Indeed, in a subgraph containing $r$ it is an end.
A cycle avoiding $r$ in a series or parallel composition with $r$ as an end lies in one child.
We follow an odd cycle of $G-r$ down to a subgraph omitting $r$ and then choose a lowest nonbipartite descendant.

Let $a,b$ be its ends.
We delete $a,b$ in the even child and take for $Y$ the vertex set of a connected component containing the interior of an even $a,b$-path.
If there is no edge $ab$, we similarly choose $X$ on the odd side.
All other vertices belong to $Z$.
For the unrestricted assertion we can take $r$ outside a shortest odd cycle.
Such a cycle has no chord, since a chord would give a shorter odd cycle.
As $G$ is not itself an odd cycle, a vertex outside the cycle exists.
For \cref{it:tj2-separation-b} we add a vertex $r$ with neighborhood $D$.
The augmented graph is still 2-connected and deleting $r$ leaves $G$ nonbipartite.
We apply \cref{it:tj2-separation-a} and then delete $r$ from $Z$.
\end{proof}

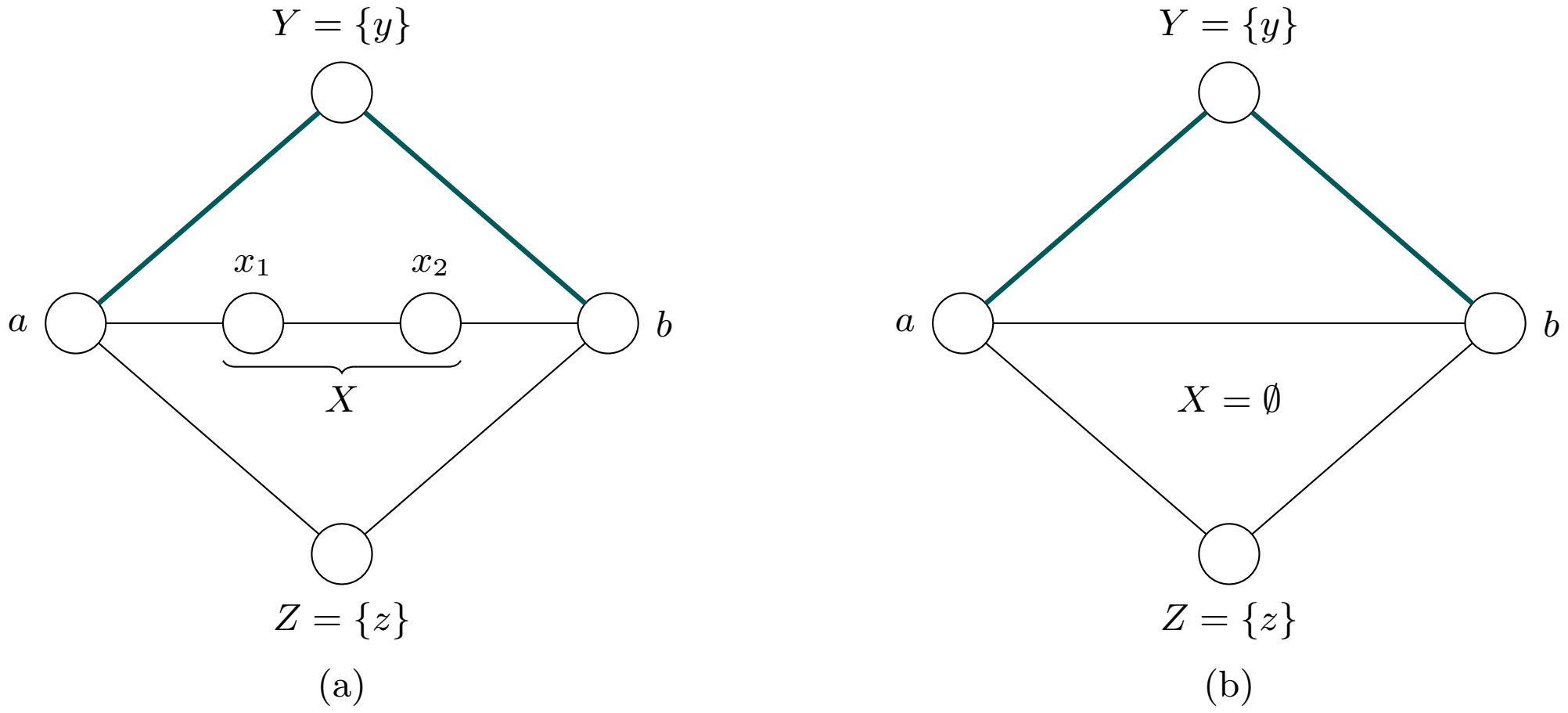
\begin{figure}[ht]
\centering
\begin{adjustbox}{max width=\textwidth}
\begin{tikzpicture}[scale=1.5,font=\small,
  v/.style={circle,minimum size=5.1mm,inner sep=0pt,outer sep=0pt,draw,fill=white},
  lab/.style={inner sep=1pt},
  evenp/.style={very thick,teal!70!black}]
\node[v] (a1) at (0,0) {};
\node[v] (x1) at (1,0) {};
\node[v] (x2) at (2,0) {};
\node[v] (b1) at (3,0) {};
\node[v] (y1) at (1.5,1.3) {};
\node[v] (z1) at (1.5,-1.3) {};
\draw[evenp] (a1) -- (y1);
\draw[evenp] (y1) -- (b1);
\draw (a1) -- (x1);
\draw (x1) -- (x2);
\draw (x2) -- (b1);
\draw (a1) -- (z1);
\draw (z1) -- (b1);
\node[lab,left=3pt of a1] {$a$};
\node[lab,right=3pt of b1] {$b$};
\node[lab,above=3pt of y1] {$Y=\{y\}$};
\node[lab,below=3pt of z1] {$Z=\{z\}$};
\node[lab,above=3pt of x1] {$x_1$};
\node[lab,above=3pt of x2] {$x_2$};
\draw[decorate,decoration={brace,amplitude=3pt}] (2.17,-0.21) -- (0.83,-0.21);
\node[lab,anchor=base] at (1.5,-0.5) {$X$};
\node[lab] at (1.5,-2.05) {(a)};
\begin{scope}[xshift=5cm]
  \node[v] (a2) at (0,0) {};
  \node[v] (b2) at (3,0) {};
  \node[v] (y2) at (1.5,1.3) {};
  \node[v] (z2) at (1.5,-1.3) {};
  \draw[evenp] (a2) -- (y2);
  \draw[evenp] (y2) -- (b2);
  \draw (a2) -- (b2);
  \draw (a2) -- (z2);
  \draw (z2) -- (b2);
  \node[lab,left=3pt of a2] {$a$};
  \node[lab,right=3pt of b2] {$b$};
  \node[lab,above=3pt of y2] {$Y=\{y\}$};
  \node[lab,below=3pt of z2] {$Z=\{z\}$};
  \node[lab,anchor=base] at (1.5,-0.5) {$X=\emptyset$};
  \node[lab] at (1.5,-2.05) {(b)};
\end{scope}
\end{tikzpicture}
\end{adjustbox}
\caption[Two separations at $a$ and $b$]{Two examples of the separation in \cref{lem:tj2-separation}, with $S=\{a,b\}$ and $R=X\cup Z$.
In both examples, the thick path through $Y$ has even length.
(a) The path through $X=\{x_1,x_2\}$ has odd length.
(b) The edge $ab$ is present, and $X$ is empty.
Deleting $ab$ leaves the graph on $Y\cup S$ bipartite.}
\label{fig:tj2-separation}
\end{figure}

We use a separation from \cref{lem:tj2-separation} and put $R=X\cup Z$.
The order on $Y$ will always place the terminals $a,b$ in $Q$ after removing $ab$ if necessary.
\Cref{fig:tj2-separation} illustrates the two cases according to whether $ab$ is an edge.
When we use \cref{it:tj2-structure-c} locally for the neighbors of one missing terminal, adding back that terminal suffices.
For the neighbors of both in one part we can identify the terminals by contracting a path through another part, or the edge $ab$.
Similarly, to add a vertex adjacent to $S$ we can contract the interior of an omitted $a,b$-path.
In $G$ itself, adding such a vertex preserves treewidth two.
Indeed, an $a,b$-path outside $Y$ shows that the graph on $Y\cup S$ with $ab$ added is a minor, and a path through $Y$ does the same for $R\cup S$.
We can join their decompositions at bags containing $a,b$ and attach a bag containing these two vertices and the new vertex.

For \cref{it:tj2-structure-a}, the size bound, exclusion of enlargement and \cref{it:tj2-structure-d}, we use $Z\ne\emptyset$.
For the exclusion of a vertex $r$ from maxima we choose $r\in Z$ whenever possible.
If $G-r$ is bipartite and all maxima omit $r$, \cref{it:tj2-structure-a} for $G$ connects them by chains omitting $r$.
Their restrictions are precisely the maxima of a component of $G-r$.
Thus every fitting set is already reachable by \cref{sec:tj2-bip}.
The same argument applies when all maxima contain $r$, using the graph obtained by deleting $r$ and its neighbors.
Here we use \cref{it:tj2-structure-a} only after proving it for the current graph.
These observations also handle avoidance of a singleton.
For larger $D$ we choose the separation in \cref{lem:tj2-separation}\cref{it:tj2-separation-b}.
When $Z=\emptyset$ we only have to consider $D=S$.

We now treat a starting set of size $s$ that occupies at least one terminal, and we first try to reduce the number of occupied terminals.
Whenever a local enlargement or a reduction in this number succeeds, we stop the corresponding argument.
All local tests are on smaller graphs.
The induction hypothesis supplies the required monotone sequences, and we specify how to keep the other tokens fixed.
If the tests fail, we describe the maxima and the restrictions of fitting sets.

Suppose that both terminals are occupied.
Then $ab$ is absent, and the terminals lie in opposite parts of the bipartite graph on $X\cup S$.
We test the restrictions to $X\cup S$ and $H=V(G)\minus X$ for enlargement or for a maximum omitting either terminal.
Both tests can use the initial tokens outside the tested graph, which avoid all neighbors of the terminals there.
If neither succeeds, the two local components require both terminals at their maxima.

To check feasibility of the projections, we use the intersection and union with the initial ideal on $X\cup S$.
Each projection can lose at most one of the terminals, and each missing terminal is missing in just one projection.
Let $d_1,d_2$ be their losses and let $i_1,i_2$ count their missing terminals.
Let $d_0$ be the loss on $H$.
While feasible, $d_j\geq i_j$ for $j=1,2$, and $d_0\geq\max(i_1,i_2)$.
By the size identity, the total loss is $d_0+(d_1-i_1)+(d_2-i_2)$.
It bounds each loss.
A move off the terminals changes just one loss, which is bounded by the total using the unchanged inequalities for the other two.
A removal at a terminal increases two losses and the total by one, and an addition decreases them.
Thus no first violation is possible.
There is no enlargement, and at size $s$ both terminals are present and all projections are maxima.
The ideal on $X\cup S$ lies between its intersection and union projections.
Hence it too is a local maximum by \cref{sec:tj2-bip}.
All combinations of local maxima occur and can be connected by changing one side at a time.
The two local size bounds for a fitting set add to $s$ after subtracting the two compulsory tokens.
At equality both local components still require the terminals, so the argument applies unchanged.

Suppose now that only $a$ is occupied.
We first test $Y+a$ and $R+a$ for enlargement or for a maximum omitting $a$.
During each test $b$ stays absent, and all outside neighbors of $a$ are already vacant.
If neither test succeeds, both local components require $a$ at their maxima.
Let $M+a$ be the greatest maximum on $Y+a$.
We can move to it while keeping $a$ occupied.
We must test $Y+a$ before considering $Y$ alone.
Omitting $a$ throughout would leave its neighbors available without counting the removal of its token.

We explain first a common argument for two parts sharing $a$.
Suppose neither restriction can be enlarged and both require $a$ at their maxima.
If $i$ indicates the absence of $a$, both losses are at least $i$ while feasible, and the total loss is their sum minus $i$.
As for a cut vertex, both projections are feasible, and both are local maxima at size $s$.
When the parts are $Y+a$ and $R\cup S$, we can use $M$ with every maximum of the second part provided $M$ allows $b$.
When the parts are $Y\cup S$ and $R+a$, we can use $M$ with every maximum of $R+a$.
To realize every maximum on $Y\cup S$ in this second situation, we will also find a maximum on $R+a$ allowing $b$.
In either situation every maximum using just $a$ can be connected to one using $M$ by changing the $Y$ side, keeping $b$ absent.
Indeed, the graph on the $Y$ side is bipartite, so \cref{sec:tj2-bip} gives a single monotone sequence between the two local maxima.
Since neither endpoint contains $b$, this sequence never uses $b$.
All such maxima with $M$ fixed are connected by changing the other side.
Every fitting set contains $a$ and satisfies the two local size bounds, which sum to $s$ after accounting for $a$.
At equality the same loss argument applies to its components by \cref{it:tj2-structure-b} on the two parts.

We distinguish the two possibilities for $M$.
\begin{itemize}
\item \textbf{Case 1.} $M$ does not allow $b$.
Let $H=R+a$.
If a maximum on $H$ avoids $N_G(b)$, we reach it with $M$ fixed.
In particular, $ab$ is absent.
We can now test the bipartite graph on $Y\cup S$ for enlargement or a maximum omitting both terminals.
If these tests fail, every maximum there contains $a$.
Otherwise, intersecting its ideal with that of $M+a$ gives a maximum omitting both terminals, since the terminals lie in $Q$.
Thus the common argument applies to $Y\cup S$ and $H$.

Suppose instead that no maximum on $H$ avoids $N_G(b)$.
We show that $b$ is absent at every global maximum, even though it may be used along a sequence.
On $Y+a$ we follow the intersection and union with $M+a$, with losses $d_-$ and $d_+$, respectively.
Let $d_H$ be the loss on $H$, and let $i,j$ indicate the absence of $a$ and presence of $b$, respectively.
While feasible, we have
$d_-\geq i$, $d_+\geq j$ and $d_H\geq\max(i,j)$.
Indeed, when $b$ is present, the union avoids its neighbors in $Y$.
At size $|M|+1$ it would have to equal the greatest maximum $M+a$, which does not allow $b$.
The bound on $H$ follows from the two failed tests there.
The total loss is $d_H+(d_--i)+(d_+-j)$.
It bounds each loss as in the two-terminal calculation above.
A change at $b$ affects no projection, and a change at $a$ affects the intersection and $H$ together.
Thus the projections stay feasible, and at size $s$ just $a$ is occupied among the terminals.
We obtain all combinations of maxima on $Y+a$ and $H$ with $b$ absent, using \cref{sec:tj2-bip} for the intersection and union as before.
A fitting set also omits $b$ and contains $a$.
At equality in the two local bounds its restriction on $Y+a$ is a genuine maximum by \cref{sec:tj2-bip}.
We can return to $M+a$ keeping $b$ absent.
No maximum of its component on $H$ avoids $N_G(b)$, by \cref{it:tj2-structure-b,it:tj2-structure-c} there, so the same calculation applies.

\item \textbf{Case 2.} $M$ allows $b$.
We fix $M$ and test $H=R\cup S$ for enlargement or a maximum avoiding $S$.
Suppose both tests fail.
If every maximum on $H$ contains $a$, the common argument applies to $Y+a$ and $H$.
Otherwise, some maximum on $H$ uses $b$ alone among the terminals.
We reach it with $M$ fixed and test $Y+b$, starting at $M+b$, for enlargement or a maximum omitting $b$.
If both fail, the two components on $Y+e$, $e\in S$, satisfy the hypotheses of \cref{lem:tj2-alternate}.
In fact, if $M+b$ were not the greatest maximum, we could reach the greatest one by increasing the interior ideal with $b$ fixed.
The same changes with $a$ fixed would contradict the choice of $M+a$.

Put $c=|M|$.
While the projection to $H$ is feasible, the interior size on $Y$ is at least $c-q$, and at least $c+1-q$ when both terminals are absent.
Indeed, in the latter situation $H$ loses at least one.
Thus \cref{lem:tj2-alternate} applies with the occupied terminals as the specified subset.
It bounds the interior size by $c$, which in turn ensures feasibility on $H$.
Indeed, at a first violation on $H$, the interior would still have size at most $c$ because it has not changed.
The total loss would then exceed $q$.
At size $s$, $H$ is at a maximum and $Y$ has size $c$.
Choosing any occupied terminal $e$, we can now return the interior to $M$ by an increasing sequence with $e$ fixed.
Such a sequence preserves compatibility with every other occupied terminal.
All maxima on $H$ occur with $M$, so this connects the global maxima.
For each $e$, all local maxima on $Y+e$ occur with the previously found maximum on $H$ using $e$ alone.

It remains to bound the interior of a fitting set $W$.
Its restriction to $H$ fits the local record, so has size at most $s-c$.
It must meet $S$ even if its size is smaller, by \cref{it:tj2-structure-c} on $H$ applied to $S$.
Choose $e\in W\cap S$ and let $f$ be the other terminal.
In the reversed order on $Y$, consider the two intervals from $M$ to the greatest interiors of local maxima with $e$ and $f$ fixed, respectively.
Each interval has an increasing sequence between its ends by \cref{sec:tj2-bip}, since the corresponding terminal occurs at both ends.
They contain the interiors of all global maxima by \cref{lem:tj2-alternate}.
The changes in $W_Y$ from $M$ are contained in the union of the two lists of changes by the vertex conditions.
Every edge inside $Y$ met by all maxima in the two intervals is met by every global maximum.
Such an edge belongs to the record, so $W_Y$ meets it by the edge condition.
Starting at the upper endpoint for $e$, performing just the changes of $W_Y$ exclusive to the interval for $f$ in their original order preserves independence.
Indeed, each predecessor is already present or retained, and all added vertices are compatible with $e$ since $e\in W$.
Here the matchings use only edges inside $Y$, since the terminal stays fixed.
By \cref{lem:tj2-two-intervals}, there are no such changes.
Thus $W_Y$ lies in the interval for $e$ and has size at most $c$.
At equality it is reachable with $e$ fixed by \cref{sec:tj2-bip}.
If $|W|=s$, we can return to $M$ as above.
The component on $H$ still requires at least one terminal by \cref{it:tj2-structure-b,it:tj2-structure-c} there.
The same application of \cref{lem:tj2-alternate} therefore excludes enlargement.
\end{itemize}

In each of the preceding arguments with no successful test, the part $H$ contains $Z$.
Its local maxima all occur with fixed outside tokens that avoid $S$ and have no neighbors in $H$.
For the common argument we take $H$ to be the part containing $R$.
A fitting set restricts to a fitting set on $H$, and at size $s$ every maximum reachable from it projects to a maximum fitting this same local record.
Thus we obtain the required vertex exclusion on $Z$.
For avoidance of $D\subseteq Z\cup S$, we apply \cref{it:tj2-structure-c} on $H$ to $D\cap H$ and use the fixed outside tokens.
To compare two components with equal records, the same minimum terminal occupancy is available in both.
Indeed, the compulsory terminals are recorded, and the existence of a maximum omitting $S$ is detected by the avoidance assertion just proved when the minimum is positive.
If the minimum is one, the absence of $b$ witnesses a maximum using just $a$.
The argument for equal records in \cref{sec:tj2-split} identifies the components on $H$.
With one terminal occupied we can use $M$ in both components, since the interior restrictions with just $a$ occupied are genuine maxima on $Y+a$.
With both compulsory we also apply the common-record argument to $X\cup S$.
Hence all the required conclusions hold when the minimum is positive.

It remains to treat a starting set $A$ of size $s$ that avoids both terminals, that is, omits $S$.
We may assume $Z\ne\emptyset$, since in the exceptional separation with $Z=\emptyset$ the only question is whether a maximum avoids $S$, and $A$ already does.
We test for enlargement on $Y$.
If none is possible, we take the greatest maximum $M$ there.
Let $L$ be the set of terminals allowed by $M$.
Since moving up preserves each allowed terminal, $L$ consists of all terminals allowed by at least one local maximum.

Suppose first that $L$ is nonempty.
We fix $M$ and test for enlargement on $H=R\cup L$.
If an enlargement exists, we perform it with $M$ fixed.
Suppose there is none.
When $L=S$, the partition into $Y$ and $H$ gives the required bounds.
When $L$ has one element, let $e$ be the terminal outside $L$.
If no maximum on $H$ avoids $N_G(e)$, we keep the same two projections, ignoring $e$.
Whenever $e$ is present, each part loses at least one, since $M$ does not allow $e$.
Thus the total loss, which is the sum of the two losses minus the occupancy of $e$, bounds each loss.
As for a cut vertex, there is no first failure and $e$ is absent at every maximum.
The same reasoning applies to a fitting set of size $s$, by \cref{it:tj2-structure-b,it:tj2-structure-c} on the two parts.

If some maximum on $H$ avoids $N_G(e)$, we reach it with $M$ fixed.
We test $Y+e$ for enlargement from $M$.
An enlargement can be taken increasing by \cref{sec:tj2-bip}, since a decreasing one would use only $Y$.
Along the increasing sequence no neighbor in $Y$ of a terminal in $L$ becomes occupied.
Thus we can perform it with the chosen maximum on $H$ fixed.
If there is no enlargement, $Y+e$ and $H$ give a partition with the required upper bounds.

In all these situations, all maxima on $H$ occur with $M$ fixed.
On the other part it suffices that every global maximum projects to a local maximum.
Indeed, a fitting restriction then satisfies the local record, since all its vertex and edge conditions hold on the projections.
The two local bounds sum to $s$.
At equality, the restrictions cannot be enlarged by \cref{it:tj2-structure-b} on the two parts.
For any maximum omitting $S$, its restriction to $Y$ is a maximum in the original component on $Y$.
Even if the projection uses $Y+e$, the monotone sequence in that bipartite graph between endpoints omitting $e$ never uses $e$.
The same holds for fitting sets of size $s$ omitting $S$, by \cref{sec:tj2-bip}.
Hence all maxima omitting $S$ can be connected through $M$ and the component on $H$.

Suppose next that $L$ is empty.
We test each nonempty part among $X,Z$ for enlargement.
If these tests fail, we ask whether one of these parts, say $P$, has a maximum avoiding the neighbors of both terminals.
If it does, we reach this maximum and test for enlargement on $V(G)\minus P$ with it fixed.
If this also fails, the two parts give the size bounds and exclude enlargement exactly as above.
All local maxima occur on both parts, since the original set omits $S$.
The global maxima omitting $S$ are connected by first bringing $P$ to the chosen maximum and then changing its complement.
For the avoidance and vertex assertions we take $H=V(G)\minus X$ when $P=X$, and $H=Z$ when $P=Z$.
In the latter situation, the original tokens outside $Z$ omit $S$ and allow all changes on $Z$.

We may therefore suppose that no nonempty part among $X,Z$ has such a maximum.
Let $E\subseteq S$ consist of the terminals $e$ for which each of these parts has a maximum avoiding $N_G(e)$.
For each $e\in E$ we can attain these maxima independently, then test for enlargement on $Y+e$ from $M$.
If none is possible, there is also no enlargement on $Y\cup E$ with the terminals made adjacent, by \cref{lem:tj2-exclusive} when $|E|=2$ and by the tests otherwise.
We denote this last graph by $J$.
It has treewidth at most two, by contracting a path outside $Y$ when an edge must be added.
Every local maximum on $J$ omitting $S$ is reachable in $Y$ alone, by \cref{lem:tj2-exclusive} or \cref{sec:tj2-bip}.
In particular, none allows either terminal.

We project onto $X$, $Z$ and $J$.
In $J$ we retain a terminal only when it belongs to $E$ and is the only occupied terminal.
A change at a terminal therefore changes at most one vertex of $J$, even when the second terminal becomes occupied.
The total loss is the sum of the three losses minus the number of occupied terminals omitted from the projection.
The following bounds explain why this omission is possible.
\begin{itemize}
\item When just one occupied terminal is omitted, the projection on $J$ omits both.
It loses at least one, since the interior allows the occupied terminal.
At least one other part loses one or more by the definition of $E$.
\item When both terminals are occupied, $ab$ is absent and both $X$ and $Z$ are nonempty.
Each loses at least one, since neither has a maximum allowing both terminals.
The projection on $J$ again loses at least one.
\end{itemize}
Thus the total loss always bounds each projected loss.
To rule out a first violation when a vertex outside $S$ changes occupancy, we need only the bounds on the unchanged projections.
The same applies when adding the second terminal removes a token from the projection on $J$, since $X$ and $Z$ already allow both terminals.
Removing the only occupied terminal when it belongs to $E$ increases both the loss on $J$ and the total loss by one.
All other terminal changes leave the projected size unchanged or increase it.
Hence the projections are feasible.
There is no enlargement, and no maximum has an occupied terminal omitted from its projection.
All maxima on $X$ and $Z$ occur with the initial set on $Y$ and both terminals absent.
Every global maximum omitting $S$ restricts to a maximum reachable on $Y$ alone.
We can therefore connect such maxima part by part.

Consider now a fitting set $W$.
It cannot contain both terminals.
If $ab$ is absent, its restriction to $X$ would then avoid all neighbors of $S$ there, contradicting \cref{it:tj2-structure-c} on $X$.
It also cannot use a terminal outside $E$, since no maximum uses one.
Thus it restricts to an independent set in $J$ fitting the local record.
The possible extra edge $ab$ imposes no requirement to meet it, since we started with both terminals absent.
All three restrictions satisfy the local size bounds, which sum to $s$.
At equality we may repeat the projection argument.
Indeed, \cref{it:tj2-structure-b,it:tj2-structure-c} on $X,Z$ preserve the failed avoidance tests.
On $J$ every new maximum omitting $S$ fits the original local record, by \cref{it:tj2-structure-b} there.
By \cref{lem:tj2-exclusive} or \cref{sec:tj2-bip}, it is reachable on $Y$ alone and hence still allows neither terminal.
Consequently, the required bounds also hold for components reached from fitting sets.
Here we take $H=Z$ with the original tokens fixed outside it.

In each argument, $H$ contains $Z$, and every maximum on $H$ occurs with fixed outside tokens avoiding $S$ and having no neighbor in $H$.
Thus the vertex and avoidance assertions follow as for starting sets that occupy a terminal.
For \cref{it:tj2-structure-d}, take a maximum of the first component omitting $S$.
It fits the record of the second component, so \cref{it:tj2-structure-c} applied to that component gives a maximum omitting $S$ there as well.
We apply the argument for equal records to $H$.
When $L\ne\emptyset$, we can use $M$ with both components.
For $L=\emptyset$, if a part $P$ allows both terminals at a maximum, we identify both local components of the partition and use the same maximum on $P$.
Otherwise, we identify the components on $X$ and $Z$ separately, and the restrictions to $Y$ with both terminals absent are connected by \cref{lem:tj2-exclusive} or \cref{sec:tj2-bip}.
Combining the local sequences connects the two maxima.
This completes the induction for \cref{lem:tj2-structure}.

\subsection{Enlargement and the polynomial-time algorithm}\label{sec:tj2-algorithm}

In this section, we turn the proof of \cref{lem:tj2-structure} into an algorithm that finds a reachable larger set whenever one exists, and we complete the proof that \prob{Token Jumping} can be solved in polynomial time on graphs of treewidth at most two.
We first construct a maximum avoiding a prescribed set $D$ under the hypothesis of \cref{lem:tj2-structure}\cref{it:tj2-structure-c}.
In each recursive call, adding a new vertex adjacent precisely to the vertices to be avoided must preserve the bound on treewidth.
The contractions in the proof of \cref{lem:tj2-structure} ensure this whenever we impose additional requirements on a smaller graph.
We then use this construction to enlarge the current set.
Throughout the algorithm we compute records and detect the possibility of enlargement by the iteration in \cref{sec:tj2-comparison}.
Thus testing a smaller graph does not require a recursive call to construct a set.

Given a record, we can find a fitting set of any specified size with prescribed vertices present or absent, if one exists.
For completeness, we use a nice tree decomposition with introduce edge nodes, of width at most two, computed as described before \cref{lem:tj2-dp}.
For each node $\nu$, we store the pairs $(\Lambda,\ell)$ such that some set $W\subseteq V_\nu$ that is independent in $G_\nu$ satisfies the prescribed conditions on $V_\nu$, $F\cap V_\nu\subseteq W\subseteq U$, meets every edge of $T$ in $G_\nu$, and has $W\cap\mathcal B_\nu=\Lambda$ and $|W\minus\mathcal B_\nu|=\ell$.
\begin{itemize}
  \item \textbf{Leaf.} The table contains only $(\emptyset,0)$.
  \item \textbf{Introduce vertex $v$.} For each pair $(\Lambda,\ell)$ of the child, we output $(\Lambda,\ell)$ and $(\Lambda\cup\{v\},\ell)$, subject to the conditions at $v$.
  \item \textbf{Introduce edge $uv$.} We keep the pairs $(\Lambda,\ell)$ in which $\Lambda$ does not contain both $u$ and $v$, and in which $\Lambda$ meets $uv$ if $uv\in T$.
  \item \textbf{Forget $v$.} For each pair $(\Lambda,\ell)$ of the child, we output $(\Lambda\minus\{v\},\ell+1)$ if $v\in\Lambda$, and $(\Lambda,\ell)$ otherwise.
  \item \textbf{Join.} We combine pairs $(\Lambda,\ell_1)$ and $(\Lambda,\ell_2)$ of the two children into $(\Lambda,\ell_1+\ell_2)$.
\end{itemize}
The rules are correct by the same induction as in the proof of \cref{lem:tj2-dp}.
At the root, we check the pair $(\emptyset,\ell)$ for the specified size $\ell$.
The tables have polynomial size, and we keep a witness for each pair.
For a bipartite graph, \cref{sec:tj2-bip} guarantees reachability of any fitting set.
We obtain the greatest maximum by occupying the vertices of $U\cap Q$ and $F\cap P$.

Let $A$ be a maximum in a component $C$.
If there is no fitting set of size $s$ avoiding $D$, no maximum avoids $D$.
Otherwise, let $W$ be such a set.
We know from \cref{lem:tj2-structure}\cref{it:tj2-structure-c} that the required maximum exists.
If $A$ already avoids $D$, we return $A$.
On a bipartite graph we can return $W$ itself.
On an odd cycle we use the bipartition after deleting $D$, as in \cref{sec:tj2-split}.
For disconnected graphs and cut vertices we use the combinations in \cref{sec:tj2-split}.
The record tells us whether a cut vertex $u$ is compulsory, always absent, or optional.
In the optional case two fitting sets of size $s$ with different occupancies of $u$ determine $P_j$ as described there.
We use the occupancy in $W$ when the avoidance argument needs a choice.
The recursive calls on the parts start at the corresponding restrictions of $A$.

Suppose that $G$ is 2-connected and nonbipartite.
When $D=\{r\}$ and $G-r$ is bipartite, we consider the first maximum omitting $r$ in a chain given by \cref{lem:tj2-structure}\cref{it:tj2-structure-a} from $A$ to such a maximum.
Until the last monotone sequence in this prefix, $r$ stays fixed.
Thus the starting set of this last sequence consists of $r$ and a maximum reachable from $A\minus\{r\}$ in the graph obtained by deleting $r$ and its neighbors.
This graph is bipartite.
Conversely, we can use any fitting set there together with $r$.
Given its local record $(U,F,T)$, we prescribe $(U+r,F+r,T)$ for the starting set in $G$.
By \cref{lem:tj2-order,lem:tj2-dp} we can find an endpoint omitting $r$ by specifying size $s$ at both ends.
The matching exists since $A$ cannot be enlarged.

In the remaining cases we use \cref{lem:tj2-separation}, placing $D$ in $Z\cup S$.
The construction is polynomial, since the successive degree-two deletions and their series and parallel compositions are explicit.
When $Z=\emptyset$ we have $D=S$.
We follow the tests for starting sets that occupy a terminal until both terminals are absent.
Each successful change decreases their number, and we cannot stop earlier since a maximum omitting $S$ exists.
Here all the tested graphs are bipartite.
In particular, $R=X$, the graph on $X\cup S$ is bipartite, and we test $Y\cup S$ only if $ab$ is absent.
We also use this procedure when a smaller graph consists just of these two sides.

Suppose $Z\ne\emptyset$.
We give details on how to choose the part $H$ used in the proof, since the algorithm starts at $A$ and need not know a reachable maximum of minimum occupancy on $S$.
We try a proper subset $H$ of $V(G)$ and a set $B$ of fixed outside tokens avoiding $D$ with no neighbors in $H$.
We require $B$ to be independent and $B\cup A_H$ to have size $s$.
We check that $B\cup A_H$ cannot be enlarged and that its component has the same record as that of $A$.
We also require $A_H$ to be a local maximum with a fitting set of its size avoiding $D\cap H$.
All these tests use the iteration and the bag computation above.
If they succeed, \cref{lem:tj2-structure}\cref{it:tj2-structure-d} places $B\cup A_H$ in $C$.
We make one recursive call on $H$ starting from $A_H$ to avoid $D\cap H$, and add $B$ to the answer.
The size conditions ensure the correct lower bound.
Adjoining a vertex with neighborhood $D\cap H$ preserves the treewidth bound, since the augmented graph on $H$ is an induced subgraph of the augmented graph on $G$.
We show that at least one choice succeeds.

If no fitting set of size $s$ omits $S$, either both terminals are compulsory or there is a fitting set of size $s$ using only $a$, up to symmetry.
In the former situation we take $H=V(G)\minus X$ and $B=A_X$.
Indeed, $a$ and $b$ are then nonadjacent, so $X$ contains the interior of an odd $a,b$-path by \cref{lem:tj2-separation}.
In the latter we take the restriction of any such fitting set to $Y+a$.
By the argument for starting sets that occupy a terminal, it belongs to the component used to obtain $M+a$.
Even when the larger projection uses $Y\cup S$, the bipartite monotone sequence between maxima omitting $b$ keeps $b$ absent.
We can therefore compute $M$ and take $B=M$, with $H=R+a$ if $M$ does not allow $b$ and $H=R\cup S$ otherwise.

If a fitting set of size $s$ omitting $S$ exists, we choose one such set $W_0$ and try the following possibilities.
\begin{itemize}
\item If the restriction of $W_0$ to $Y$ cannot be enlarged there, we compute the greatest maximum $M$ from that restriction and the set $L$ it allows.
For nonempty $L$ we try $H=R\cup L$ and $B=M$.
This choice succeeds whenever the first argument for starting sets that avoid both terminals applies, because that argument puts $(W_0)_Y$ in the correct local component.
\item If $X$ is nonempty, we try $H=V(G)\minus X$ with a maximum reachable on $X$ from $A_X$ avoiding all neighbors of $S$, provided $A_X$ cannot be enlarged on $X$ and such a maximum exists.
The graph on $X$ is bipartite.
This choice covers the use of $P=X$ in the argument for starting sets that avoid both terminals.
\item We also try $H=Z$ with $B=A_X\cup (W_0)_Y$.
This choice covers the last argument for starting sets that avoid both terminals, since $(W_0)_Y$ is reachable with both terminals absent.
For the remaining possibility $P=Z$, the projection of $A$ on $V(G)\minus Z$ is a maximum in a component with a maximum avoiding $S$.
We check these conditions by the record on $V(G)\minus Z$ and \cref{lem:tj2-structure}\cref{it:tj2-structure-c}.
Here a vertex adjacent to both terminals can be obtained by contracting a component of $Z$ and deleting the others.
Indeed, each such component has neighbors at both terminals by 2-connectivity.
If they hold, we use the procedure for two sides with no $Z$ to find such a maximum as $B$.
\end{itemize}
These choices only require a recursive call after the tests succeed.
They avoid any assumption that $W$ or $W_0$ belongs to $C$.

We next suppose that $A$ can be enlarged.
On a bipartite graph or an odd cycle, \cref{sec:tj2-bip,sec:tj2-split}, respectively, give a monotone enlargement, which we find by \cref{lem:tj2-order,lem:tj2-dp} with starting set $A$.
More generally, we follow the tests in \cref{sec:tj2-split} from $A$, using an unrestricted separation with $Z\ne\emptyset$ when needed.
We can first check for an immediate addition.
Whenever the proof uses a local maximum avoiding a set of vertices, we construct it by the preceding procedure.
If a local enlargement is possible, we make one recursive call for that enlargement and keep the indicated outside tokens fixed.
In the test on $Y+e$ requiring an increasing sequence, we use \cref{lem:tj2-dp} directly.
For the fixed starting set $A'$ of this test, we require the endpoint to omit $P\minus A'$ and contain $Q\cap A'$.
Monotonicity then ensures that no vertex in $P$ is added and no vertex in $Q$ is removed.
The proof of \cref{lem:tj2-order} keeps a subset of the original changes, so these restrictions still hold after matching.
We repeat the tests at the same separation only after decreasing the number of occupied separating vertices.
The proof of \cref{lem:tj2-structure}\cref{it:tj2-structure-a} shows that the tests cannot all fail.
Thus the algorithm returns a reachable set of size $s+1$.

\jumpPoly*
\begin{proof}
We prove the theorem by combining the search in \cref{sec:tj2-search}, the comparison in \cref{sec:tj2-comparison} and the construction above.
After each successful test, this construction gives the reachable set of size $s+1$ that the search requires.
Correctness in all three cases follows from \cref{sec:tj2-search,sec:tj2-comparison}.
It remains to bound the running time.

We obtain a width-two decomposition as described before \cref{lem:tj2-dp}.
The iteration in \cref{sec:tj2-comparison} makes polynomially many calls to \cref{lem:tj2-dp}.
Each call takes polynomial time because $q<3\lceil\log_2(n+1)\rceil$, where $n$ is the number of vertices of the input graph.
This bound also applies to calls on smaller graphs, since they keep the same value of $q$.
The recursive construction avoiding $D$ has one smaller call or branches into disjoint parts, possibly sharing a cut vertex.
At a branching step the sum of the quantities $|V|-1$ over the vertex sets $V$ of the children is at most that of the parent.
Thus there are at most $n$ calls of size at least two at each depth, at most $n$ children per call, and depth at most $n$.
One enlargement makes at most $n$ enlargement calls in total, since each call makes at most one further enlargement call on a smaller graph, and each call uses polynomially many tests and avoidance constructions.
Since each search increases the size at most $n$ times, the whole algorithm runs in polynomial time.
\end{proof}

\section{\prob{Token Jumping} on graphs of treewidth three}\label{sec:tj3}

In this section, we prove that \prob{Token Jumping} is $\mathsf{PSPACE}$-complete on graphs of treewidth exactly three, even when a width-three tree decomposition is provided.
For hardness, we reduce from \prob{st-Conn}$(S_3)$.
We construct a graph and two independent sets whose tokens encode assignments.
The difficulty is to respect every clause while keeping the treewidth at three.
We choose the number of tokens so large that, along every sequence from $I_s$, every token-jump acts like a token-slide.
This lets us use a \emph{clock}, a part of the graph that forces the tokens on a list of pairs of vertices to go together through the four possible occupancy patterns of a pair.
We call one round through these patterns a turn.
The clock runs from its first turn to its last and back.
Abbas et al.~\cite{Abbas2026} also use a clock to check the clauses one at a time.
The tokens encode two assignments.
The first can change only at the first turn, and the second only at the last.
The clock can go from one of these turns to the other only if both assignments satisfy the formula and differ in at most one variable.

We first state the source problem, write this condition as a conjunction of clauses, and give each occurrence of a literal in it its own turn (\cref{sec:tj3-source}).
We then build gadgets that count turns, restrict a count to an interval, bound it from above and exclude one of its values, and we combine them into gadgets that change a variable or check a clause only at prescribed turns (\cref{sec:tj3-gadgets}).
Next, we attach these gadgets to the clock to obtain the graph of the reduction and its two independent sets.
We show that, along every sequence from $I_s$, every token-jump acts like a token-slide and all pairs of the clock make their turns together (\cref{sec:tj3-clock}).
During each passage, that is, each move of the clock from one end to the other, every clause must then be checked at least once, at the turn of one of its occurrences, whose literal must be true; from this we derive that the reduction preserves reachability in both directions (\cref{sec:tj3-correct}).
Finally, we show that the graph has treewidth exactly three and can be built in polynomial time (\cref{sec:tj3-width}).

\subsection{Setting up the reduction}\label{sec:tj3-source}

In this section, we set up the reduction.
We state the source problem and simplify its formula, define the condition that the two assignments must satisfy, and give each literal occurrence of this condition its own turn.
We reduce from the $\PSPACE$-complete problem \prob{st-Conn}$(S_3)$ of Gopalan et al.~\cite{Gopalan2009}.
Here, $S_3$ consists of the four relations defined by the 3-clauses whose first $i$ literals are negated, for $0\le i\le 3$.
A \emph{CNF$(S_3)$-formula} is a conjunction of clauses, each of which applies a relation of $S_3$ to three arguments that are variables or the constants $0$ and $1$.
For example, $(\neg x\lor y\lor 0)\land(\neg y\lor\neg y\lor x)$ is a CNF$(S_3)$-formula.
The first clause applies the relation for $i=1$ to $(x,y,0)$, and the second applies the relation for $i=2$ to $(y,y,x)$.
A \emph{solution} of a formula is an assignment to its variables that satisfies all its clauses.
The \emph{solution graph} of a formula has its solutions as vertices, and two solutions are adjacent when they differ in exactly one variable.

\defprob{\prob{st-Conn}$(S_3)$}
{A CNF$(S_3)$-formula and two of its solutions $s$ and $t$.}
{Is there a path from $s$ to $t$ in the solution graph of this formula?}

Since a clause may contain constants and repeated variables, we first simplify the formula.
We evaluate the constant arguments, delete clauses containing a true constant or two complementary literals, and drop false constants and repeated copies of a literal.
No empty clause results since $s$ satisfies the formula.
We retain the original set of variables, even those that no longer occur, so the solution graph is unchanged.
To ensure that at least one clause remains, we add a new variable and a unit clause forcing it to be true.
Every solution has a unique extension, and the added coordinate never changes.
Let $\varphi$ be the resulting formula, and let $s,t$ also denote the extended solutions.

We use two copies of the variables of $\varphi$.
For assignments $\alpha,\beta$ to the respective copies, we want to test the condition
\begin{equation}\label{eq:tj3-relation}
  \Phi(\alpha,\beta)=
  \varphi(\alpha)\wedge\varphi(\beta)\wedge
  \bigl(|\{i:\alpha_i\ne\beta_i\}|\le 1\bigr).
\end{equation}
We express the last condition by four clauses for each pair of distinct coordinates.
There are four ways in which the two copies can disagree at both coordinates.
For each such choice of four bits, we add the disjunction of the four literals that are false on the chosen bits.
Thus, $\Phi$ is a conjunction of nonempty clauses with at most four literals each.
We number its literal occurrences from $1$ to $m$ in clause order and let $D=2m+2$.

The clock will run from turn $0$ to turn $D$ and back.
Only at $0$ can we change the first copy, and only at $D$ can we change the second.
We call a move of the clock from one end to the other a passage, and define it precisely in \cref{sec:tj3-correct}.
During each passage, we must certify a true occurrence in every clause of $\Phi$.
We test clauses only at even turns.
Each variable will be represented by a pair of vertices, and we call the number of turns made by a pair its count; \cref{sec:tj3-gadgets} defines it precisely.
When we test a clause at turn $2p$ during a passage, each variable of value $\gamma\in\{0,1\}$ will have count $2p+\gamma$.
For occurrence $p$, we exclude the count $2p$ if the literal is positive and $2p+1$ if it is negative.
Thus, occurrence $p$ prevents the test at turn $2p$ exactly when its literal is false.
No other occurrence prevents this test, since the pairs $\{2p,2p+1\}$ for distinct occurrences are disjoint.
Apart from the second copy, the passages from $D$ to $0$, and the representation of variables by pairs of vertices, Abbas et al.~\cite{Abbas2026} use this plan in their treewidth-four construction.
The difficulty is to show that the counts encode Boolean values on every passage, even if the clock changes direction along the way.

\subsection{Building the gadgets}\label{sec:tj3-gadgets}

In this section, we build the gadgets of the reduction and prove their local properties.
These gadgets count the turns of a pair of vertices, restrict a count to an interval, bound a count from above, and exclude one value of a count.
Combining them, we obtain gadgets that change a variable or check a clause only at prescribed turns.
Let $G$ denote the graph of the reduction.
For counting purposes, we use an auxiliary graph $\widehat G$ obtained by adding one edge in each gadget that excludes a count.
We specify these edges when we construct these gadgets.
In $\widehat G$, we will bound the size of an independent set by the size $k$ of our initial set.
Every independent $k$-set of $\widehat G$ is then maximum.
As observed by Bonsma, Kami\'nski, and Wrochna~\cite{BonsmaKaminskiWrochna2014}, every jump between two maximum independent sets is a slide, so every jump between independent $k$-sets of $\widehat G$ is a slide in $\widehat G$. 
We will prove separately that, along every sequence from our initial set, no jump in $G$ can be the first to violate one of the added edges.

We build $G$ from subgraphs called \emph{gadgets}, each with an ordered pair $P=(a,b)$ of nonadjacent vertices called its \emph{terminals}.
In formulas involving token counts, a vertex also denotes its occupancy bit, which is $1$ if the vertex is occupied and $0$ otherwise.
For bits $x,y$, the disjunction $x\vee y$ has value $\max\{x,y\}$.
We use $10$, for instance, for the pattern in which only the first terminal is occupied.
We prove the following bound for independent sets of $\widehat G$.
For each gadget, the number of tokens on its internal vertices is at most
\begin{equation}\label{eq:tj3-bound}
   C-ab,
\end{equation}
where $C$ depends only on the gadget.
The terminals and any external vertices used to restrict moves are excluded from this count.
All vertices are private to their gadget except for explicitly specified identifications and attachments.
We call a bound \emph{tight} when equality holds.
The global bound in \cref{lem:tj3-saturation} will force tightness at every level of the construction.
Until then, our restrictions on moves concern sequences of slides in $\widehat G$ along which the indicated bounds are tight.

Since the terminals are nonadjacent, a slide changes at most one of their bits.
We orient the cycle of patterns of $P$ as
\begin{equation}\label{eq:tj3-orientation}
  10\longrightarrow 11\longrightarrow 01\longrightarrow 00\longrightarrow 10,
\end{equation}
except where we explicitly use the reverse orientation.
Starting at $10$ with an assigned multiple of four, the \emph{height} $h(P)$ increases by one at a forward step, decreases by one at a backward step, and stays unchanged at a repetition.
At pattern $10$, we call $h(P)/4$ the \emph{count} of $P$.
A forward circuit adds one to the count even though the terminal pattern returns to $10$.
Our use of signed changes is inspired by the paths of columns of Abbas et al.~\cite{Abbas2026}.
Their construction also restricts heights to intervals, bounds them from above, and excludes single heights.
Our gadgets for these purposes and the auxiliary graph $\widehat G$ are new.

Tightness of \cref{eq:tj3-bound} determines which steps require a token from outside the gadget.
On the step $10\to11$, the gadget must supply a token to $b$, and on $11\to01$, it must receive the token from $a$.
On $01\to00$ and $00\to10$, the internal count stays fixed, so the exchange is with the exterior.
All these steps can also be read backwards.
When describing a local sequence, we specify any required exterior exchange.
Before a step shared by several gadgets, we make the required internal slides in each while keeping the terminals fixed.
The exchange itself is a single move, after which we may finish the internal slides in each gadget.
We will check the shared exchanges and the extra edges to external vertices when combining the gadgets.

The simplest example of \cref{eq:tj3-bound} is a path $adeb$ with internal vertices $d,e$.
Its internal maximum is $1-ab$.
If exactly one terminal is occupied, the internal token must be next to the other terminal.
If both terminals are empty, we can slide the internal token to either position.

To keep a record of the number of turns, we use the number of disagreements in a word of bits.
We construct a graph in which changing an interior bit can only move a disagreement from one side of the bit to the other.
A change at the first bit can remove or create a disagreement.

\begin{figure}[ht]
\centering
\begin{adjustbox}{max width=\textwidth}
\begin{tikzpicture}[x=1.25cm,y=1.12cm,label distance=4pt,
  vx/.style={circle,draw,fill=white,minimum size=3.4mm,inner sep=0pt,outer sep=0pt},
  tok/.style={vx,path picture={\fill[black] (path picture bounding box.center) circle (1.05mm);}},
  term/.style={draw=teal!70!black,line width=1.3pt},
  every label/.style={font=\footnotesize,inner sep=1pt}]
\node[vx,term,label={[label distance=5.5pt]above:$Z_{-1}$}] (Zm) at (0,0) {};
\fill (Zm.center) circle (1.05mm);
\node[vx,term,label={[label distance=5.5pt]left:$Y_0$}] (Y0) at (1.6,0) {};
\node[tok,label=above:$Z_0$] (Z0) at (3.2,0) {};
\node[vx,label=left:$Y_1$] (Y1) at (4.8,0) {};
\node[tok,label=above:$Z_1$] (Z1) at (6.4,0) {};
\node[vx,label=left:$Y_2$] (Y2) at (8,0) {};
\node[tok,label=right:$Z_2$] (Z2) at (9.6,0) {};

\foreach \i/\j/\x in {0/m/1.6,1/0/4.8,2/1/8}{
  \node[tok,label=left:$u_{\i}$] (u\i) at (\x,-1.23) {};
  \node[vx,label={[label distance=3.4pt]above left:$w_{\i}$}] (w\i) at (\x+0.83,-1.23) {};
  \node[tok,label={[label distance=2pt]right:$v_{\i}$}] (v\i) at (\x+0.83,-0.38) {};
  \node[vx,label=below:$d_{\i}$] (d\i) at (\x-0.60,-2.16) {};
  \node[vx,label={[label distance=4.5pt]below:$e_{\i}$}] (e\i) at (\x+0.95,-2.16) {};
  \foreach \p/\q in {Y\i/u\i,u\i/w\i,w\i/v\i,v\i/Y\i,u\i/d\i,d\i/e\i,e\i/u\i,d\i/Z\j,e\i/Z\i}
    \draw (\p)--(\q);
}
\foreach \i/\j/\x in {0/1/1.6,1/2/4.8}{
  \node[tok,label=above:$a_{\i}$] (a\i) at (\x+0.7,1.04) {};
  \node[vx,label=above:$b_{\i}$] (b\i) at (\x+2.5,1.04) {};
  \foreach \p/\q in {Y\i/a\i,a\i/b\i,b\i/Y\j} \draw (\p)--(\q);
}
\node[vx,label=above:$c$] (c) at (9.6,1.04) {};
\node[tok] (lc) at (10.4,1.04) {};
\node[tok] (ly) at (8,1.04) {};
\foreach \p/\q in {Y2/c,Z2/c,c/lc,Y2/ly} \draw (\p)--(\q);
\end{tikzpicture}
\end{adjustbox}
\caption[The counter for $n=2$]{The counter for $n=2$ with one initial placement.
The word vertices $Z_{-1},Y_0,\ldots,Z_2$ are pairwise nonadjacent.
The two vertices with thick outlines, $Z_{-1}$ and $Y_0$, are the terminals.
Dots mark tokens.
The word is $1010101$, and $13$ of the $14$ tokens are on internal vertices.}
\label{fig:tj3-counter}
\end{figure}
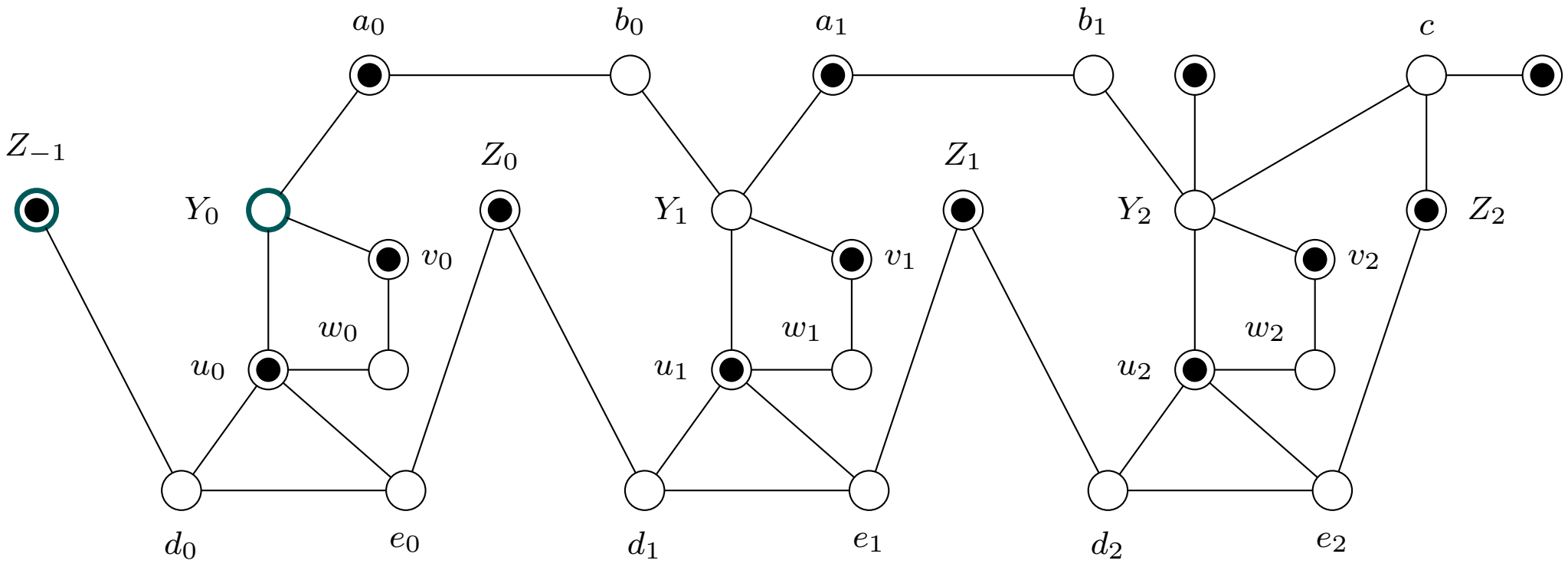

For an integer $n\ge 1$, the word consists of the occupancy bits of the pairwise nonadjacent vertices $Z_{-1},Y_0,Z_0,Y_1,Z_1,\ldots,Y_n,Z_n$.
The terminals are $(Z_{-1},Y_0)$.
For each $0\le i\le n$, we add the path $u_iw_iv_i$ and the triangle on $u_i,d_i,e_i$.
We join $Y_i$ to both $u_i$ and $v_i$, and add the edges $Z_{i-1}d_i$ and $Z_i e_i$.
A single token on the triangle prevents $Z_{i-1},Y_i,Z_i$ from being occupied simultaneously, as in Abbas et al.~\cite{Abbas2026} and in the OR gadget of Hearn and Demaine~\cite{HearnDemaine2005}. 
For each $0\le i<n$, we also add the path $Y_ia_ib_iY_{i+1}$.
To fix the last two bits, we add a vertex $c$ adjacent to $Y_n$ and $Z_n$, and a separate leaf at each of $c$ and $Y_n$.
We call this graph the \emph{counter}.
\Cref{fig:tj3-counter} shows how the paths and triangles attach to the vertices of the word for $n=2$.

The following bound explains the choice of the two kinds of subgraphs on consecutive triples.
It also tells us which triples to avoid when moving tokens.

\begin{lemma}\label[lemma]{lem:tj3-word}
The counter satisfies \cref{eq:tj3-bound} with $C=4n+5$.
A word occurs at equality if and only if it ends in $01$, no triple centered at a $Y_i$ is $010$, and no triple centered at a $Z_i$ is constant.
For a fixed such word, all placements attaining equality are connected by slides outside the word.
\end{lemma}
\begin{proof}
We prove the bound and the characterization of equality by first maximizing the number of tokens off the word and then summing one inequality per consecutive triple of the word.
For the triple $xyz$ on $Z_{i-1},Y_i,Z_i$, the five added vertices contain at most two tokens, one on the triangle and one on the edge $w_iv_i$.
If $y=0$, we may occupy $u_i,v_i$.
If $y=1$, we may occupy $w_i$ and whichever of $d_i,e_i$ has an empty neighbor in the word, if either does.
Thus, the maximum is $2-xyz$.
At this maximum, when $y=0$, we can first move a token on $w_i$ to $v_i$ and then move the triangle token to $u_i$, whenever needed.
When $y=1$, any choice between $d_i$ and $e_i$ can be changed by one slide.
The internal vertices of the path from $Y_i$ to $Y_{i+1}$ contribute at most $1-Y_iY_{i+1}$, with the same freedom to change a choice.

For bits $x,y,z$, we have
\begin{align*}
 x+y+z-(x\vee y)-(y\vee z)-xyz&=-y(1-x)(1-z)\le 0,\\
 x+y+z-xy-yz-xz&\le 1.
\end{align*}
The first inequality is strict only at $010$.
The second left-hand side is the number of ones minus the number of pairs of ones, so the second inequality is strict exactly on constant triples.
We use the first inequality at each $Y_i$ and the second at each internal $Z_i$.
Every consecutive pair except the first and last occurs with both a disjunction and a product.
Their sum is the sum of the two bits, so cancellation leaves each word bit once and subtracts the two end disjunctions.
The remaining subtracted terms are precisely the products in the bounds on the added triangles, edges and paths.
We add their constants $2(n+1)+n$ to the sum $n$ of the right-hand sides.
Subtracting the two terminals replaces the first disjunction by $-Z_{-1}Y_0$.
Thus, before adding $c$ and the leaves, the number of internal tokens is at most $4n+2-Z_{-1}Y_0+(Y_n\vee Z_n)$.
The vertex $c$ and the two leaves contribute at most $2-Y_n$.
Hence, the claimed bound holds, and equality requires $Y_n=0$ and $Z_n=1$.
These bits force $c$ to be empty and allow both leaves to be occupied.
For every word satisfying the stated conditions, taking the local maxima simultaneously therefore gives equality.
The slides described above can be made independently in each subgraph, which proves the last assertion.
\end{proof}

We orient the terminals of the counter in the reverse order $10,00,01,11,10$.
The initial word has every $Z_i$ occupied and every $Y_i$ empty, and the initial height is zero.
Let $H$ denote the height of the counter terminals and let $\kappa$ be the number of consecutive pairs of unequal bits in the word.
The following identity recovers the height from the word, even if a sequence changes direction.

\begin{lemma}\label[lemma]{lem:tj3-height}
Along every sequence starting at the initial word with the counter bound tight, we have $\kappa=2n+2-\lceil H/2\rceil$ and $0\le H\le 2n+1$.
\end{lemma}
\begin{proof}
To prove the identity, we track how each change of a bit affects the number $\kappa$ of disagreements, and we then derive the bounds on $H$ from the identity.
We first show that every change of an interior bit interchanges a disagreement and an agreement.
Since the word vertices are pairwise nonadjacent, at most one changes in a slide.
If the neighbors of an internal $Z_i$ in the word agree, then changing it would make one of the two words have a constant triple.
If the neighbors of $Y_i$ are both zero, then a change encounters the forbidden triple $010$.
When they are both one, the triple $101$ forces both $u_i$ and $v_i$ to be occupied at the local maximum.
A single move cannot remove both tokens to occupy $Y_i$.
By reversibility, a change is impossible in either direction.
Thus, every changing interior bit has unequal neighbors, as required.

The last bit is fixed, and a forward change of $Z_{-1}$ replaces a disagreement by an agreement.
Such a change takes an even height to the next odd height, and forward steps from odd heights change $Y_0$.
Since initially all $2n+2$ pairs disagree, the identity follows for forward steps and their reverses.
At height $-1$, the first two bits would agree despite $\kappa=2n+2$.
At height $2n+2$, the first two bits would disagree by parity, as would the last two by \cref{lem:tj3-word}.
Each of the $n$ triples centered at an internal $Z_i$ would contribute at least one further disagreement, contradicting $\kappa=n+1$.
Heights change by at most one, so neither bound can be crossed.
\end{proof}

For the construction of a sequence, we also need to know how to realize the changes of the word.
In particular, we must specify where the token comes from when a bit becomes one.

\begin{lemma}\label[lemma]{lem:tj3-bit}
Suppose that two words satisfying the conditions of \cref{lem:tj3-word} differ in one bit, which is either the first bit or a bit with unequal neighbors in the word.
With no external restrictions, we can pass between their placements at equality by slides, using the exterior exchange prescribed by \cref{eq:tj3-bound} if one is needed.
\end{lemma}
\begin{proof}
In order to pass between the two placements, we find a token that can slide to the vertex that becomes occupied, taken from inside the counter when possible and from the exterior otherwise.
By reversibility, we need only explain how to occupy a previously empty vertex.
By \cref{lem:tj3-word}, we may prepare the vertices off the word in any maximizing placement.
\begin{itemize}
  \item \textbf{Case 1 (a change of $Y_i$).}
  We occupy $w_i$ and whichever of $d_i,e_i$ is adjacent to the empty $Z$-vertex.
  On the side of this zero, the next $Y$-bit, if present, must be one, since otherwise the old word contains $000$ centered at the zero.
  Thus, the token inside the path joining these two $Y$-vertices is next to $Y_i$ and can slide to it.
  On the side of the one, the next $Y$-bit, if present, must be zero to avoid $111$ in the new word.
  On this path, if present, we place the internal token next to that zero.
  If the side of the zero has no next $Y$-bit, then $i=0$ and $Z_{-1}=0$, so the exterior supplies the token.
  \item \textbf{Case 2 (a change of $Z_i$).}
  For each zero $Y_j$ next to $Z_i$ in the word, we keep $u_j,v_j$ occupied.
  For a one $Y_j$ next to $Z_i$ in the word, the other neighboring $Z$-bit must be one to avoid $010$ in the old word.
  The triangle token next to $Z_i$ can therefore slide to $Z_i$, leaving $w_j$ occupied.
  There is exactly one such supplier unless the changing vertex is $Z_{-1}$ and $Y_0=0$.
  In that event, the exterior supplies the token.
\end{itemize}
In each case, the new placement attains every local maximum, so the remaining slides are available by \cref{lem:tj3-word}.
\end{proof}

We now describe the placements used at successive counts.
For $L\ge 1$, let $j_1,\ldots,j_L$ be decreasing indices from $\{2,\ldots,n-1\}$ with consecutive indices differing by at least two.
At count $q$ with $0\le q\le L$, our \emph{canonical word} has all $Z$-bits equal to one, and its only ones among the $Y$-bits are at $j_1,\ldots,j_q$.
Whenever there is a choice off the word, we take a fixed maximizing placement, for example the first in the order of the vertex names.
Each turn fills $Y_0$ and moves the new one to the next prescribed position.

\begin{lemma}\label[lemma]{lem:tj3-advance}
With no external restrictions, the counter can advance from height zero to $4L+3$ in the reverse orientation, visiting the canonical placements at heights $4q$ for $0\le q\le L$.
\end{lemma}
\begin{proof}
We build the sequence one turn at a time and realize every change of the word by \cref{lem:tj3-bit}.
Starting at a canonical word, the first three steps $10\to00\to01\to11$ affect only the terminals in the word.
The bits $Z_0,Y_1$ are $1,0$, respectively, so these changes are allowed by \cref{lem:tj3-bit}.
We stop here if $q=L$.
Otherwise, the new one at $Y_0$ must move to $Y_{j_{q+1}}$.

To move a one from $Y_i$ to $Y_{i+1}$, we first clear $Z_i$, then occupy $Y_{i+1}$, clear $Y_i$, and occupy $Z_i$ again.
The triple on $Y_i,Z_i,Y_{i+1}$ changes as $110\longrightarrow100\longrightarrow101\longrightarrow001\longrightarrow011$.
Throughout this operation the two outer $Z$-bits are one, and the next $Y$-bit on either side, when present, is zero.
Indeed, all previously placed ones are at least two positions beyond the destination $j_{q+1}$.
Hence, the changing bits have unequal neighbors and all affected triples satisfy \cref{lem:tj3-word}.
By \cref{lem:tj3-bit}, the operation is possible.
Clearing $Y_0$ completes the turn, and the remaining changes keep the terminals fixed.
At the destination we restore the canonical placement off the word by \cref{lem:tj3-word}.
\end{proof}

We use the counter in two ways.
First, we want to occupy an external vertex $g$ only at counts in an integer interval $[\lambda,\mu]$, where $0\le\lambda\le\mu\le M$ and $M\ge 1$.
We take $n=3M+2$ and use the $M$ indices $j_t=3(M-t+1)$ for $1\le t\le M$.
We join $g$ to all $Y_i$ with $i\ge 1$ except $Y_{j_1},\ldots,Y_{j_\mu}$, and to $Z_{j_t}$ for $1\le t\le\lambda$.
These are all its neighbors internal to the counter.
We also join $g$ to the first terminal $Z_{-1}$.
The test will be made at pattern $00$, immediately after the first step of a turn.

\begin{lemma}\label[lemma]{lem:tj3-interval}
Along a sequence as in \cref{lem:tj3-height}, if $g$ is occupied at pattern $00$ and height $4q+1$, then $\lambda\le q\le\mu$.
Conversely, for each such $q$, we can prepare the canonical placement at height $4q$ so that $g$ can be occupied in the very step $10\to00$, subject to its neighbors outside the counter.
\end{lemma}
\begin{proof}
To prove the first assertion, we show that occupying $g$ forces the number of occupied $Y$-vertices to lie between $\lambda$ and $\mu$, and that this number equals $q$.
We count the ones among the $Y$-bits in two ways.
When $g$ is occupied, the only possible ones are at the first $\mu$ prescribed positions.
At each of the first $\lambda$ positions, both $Z_{j_t}$ and $Y_{j_t+1}$ are zero, so \cref{lem:tj3-word} forces $Y_{j_t}=1$.
Let $f$ be the number of occupied $Y$-vertices.
They are isolated in the list of $Y$-bits, with $Y_0=Y_n=0$.
Thus, exactly $2f$ of the $n$ consecutive pairs of $Y$-bits differ.
Each differing pair contributes one disagreement through the intervening $Z$-bit.
Each equal pair is $00$ and contributes two, since the intervening bit must be one.
The first pair of the word agrees and the last disagrees, so $\kappa=2n+1-2f$.
By \cref{lem:tj3-height}, we obtain $q=f$.

Conversely, at the canonical word of count $q$ we clear each $Z_{j_t}$ with $1\le t\le\lambda$.
Its neighboring $Y$-bits are $1,0$, and the $Z$-bit preceding the occupied $Y$-vertex remains one.
Thus, each change is allowed by \cref{lem:tj3-bit} and leaves the terminals fixed.
All internal neighbors of $g$ are now empty.
The step $10\to00$ releases the token of $Z_{-1}$ to the exterior, so it may go directly to $g$.
The preparations are disjoint from the first triple and can be undone once $g$ is empty.
\end{proof}

Second, we need an upper bound on the height of a pair $P=(z,y)$ in the usual orientation of \cref{eq:tj3-orientation}.
For a positive integer $K$, we take a counter with $n=2K+1$ and prescribed positions $2K,2K-2,\ldots,2$, without $g$.
Let $X,Y$ denote its terminals.
We add the edges $yX$ and $zY$ to reverse the orientation seen from $P$.
We call the resulting gadget on $P$ a \emph{cap} with parameter $K$.
Its canonical placement at a count from $0$ to $K$ uses pattern $10$ at both pairs and the canonical word of that count.

\begin{lemma}\label[lemma]{lem:tj3-cap}
The cap satisfies \cref{eq:tj3-bound}.
Starting at a canonical placement with both heights four times its count, every sequence with tight bounds satisfies $-1\le h(P)\le 4K+3$.
Along every such sequence, the counter satisfies the identity of \cref{lem:tj3-height}.
Whenever $P$ has pattern $10$, its height equals that of the counter terminals and is determined by the counter word.
From the canonical placement of count zero, one can advance $P$ to height $4K+2$, using the prescribed exterior exchanges and visiting all the canonical placements in order.
\end{lemma}
\begin{proof}
The idea is that $P$ and the counter terminals $(X,Y)$ can only go together around a cycle of six joint patterns, so that the height of $P$ follows that of the counter, which \cref{lem:tj3-height} controls.
The contribution of $X,Y$ after subtracting the counter constant is at most $X+Y-XY$.
Its maximum subject to $yX=zY=0$ is $1-zy$, since at least one of $X,Y$ can be occupied unless $z=y=1$.
At equality, the possible patterns of $P$ and $(X,Y)$ in cyclic order are $(10,10)$, $(11,00)$, $(01,01)$, $(00,01)$, $(00,11)$ and $(00,10)$.
Indeed, for $P$ nonempty the two edges force the indicated choice at equality, and for $P$ empty the other pair must be nonempty.

A change of just one bit joins consecutive patterns in this cyclic order.
The only edges joining two of the four vertices are $yX$ and $zY$.
Exchanging along either of them when $(X,Y)$ enters or leaves $11$ would change the required internal count of the counter without changing any of its internal vertices.
The remaining exchanges are precisely those joining the first pattern to the second and the second to the third.
Thus, up to repetitions, every sequence projects to a walk on this cycle.
One forward circuit adds four to both heights.
The first two steps advance both pairs, the third and sixth advance only $P$, and the fourth and fifth advance only $(X,Y)$.
Consequently, the heights agree whenever $P$ is nonempty and differ by at most one otherwise, including on walks with reversals.

The identity and bounds of \cref{lem:tj3-height} also hold from a canonical placement of positive count, by prefixing the local sequence of \cref{lem:tj3-advance}.
At $10$ both heights are multiples of four, so the identity determines their common value.
Hence, the height of $P$ is at least $-1$ and cannot reach $4K+4$, where the heights would agree.
Conversely, we follow \cref{lem:tj3-advance} on the counter, using $X\to y$ and $z\to Y$ for its first two steps in each circuit.
The third and sixth steps on the cycle of patterns of $P$ and $(X,Y)$ use exterior exchanges at $P$.
The counter itself supplies $X$ and receives $Y$ on the fourth and fifth steps.
The last canonical placement allows the first two steps of another circuit, as required.
\end{proof}

For a literal occurrence, we want to forbid just one count when a common vertex $r$ is occupied.
We encode a count by the position at which a row of choices changes from one value to the other.
A turn can shift this position by one.
At the forbidden position, we force a neighbor of $r$ to be occupied.

We will need to prevent both simultaneous occupancy of two vertices and a jump directly from one to the other.
For this purpose, a \emph{delayed contact} of vertices $v,v'$ consists of two paths of length three joining them, each with its own new internal vertices.
We count the ends of each internal edge as a clique with room for one token.
We call a clique \emph{full} if it contains one token.
When both ends of a delayed contact are occupied, both cliques are empty.
When both cliques are full and one end is occupied, the other end has two occupied neighbors.
In particular, one jump cannot occupy the other end even if it vacates the first.
With both ends empty, we can slide each internal token along its edge to prepare for either choice of end.

For three vertices called \emph{contacts}, we use a triangle of three new vertices, one for each contact, as in the counter.
We join each triangle vertex to its contact by an edge, except where we specify a delayed contact instead.
We say the triangle \emph{chooses} a contact when the corresponding triangle vertex is occupied.
When the triangle and all internal edges of delayed contacts are full, the triangle must choose an empty contact.
With the contacts fixed, we can change to any other empty contact by preparing its two paths if necessary and sliding within the triangle.

Let $(a,b)$ be the terminals in the usual orientation.
We introduce a vertex $Y$ adjacent to $a$ and let $Z$ denote $b$.
We call $Y,Z$ the \emph{flags}, and a flag is \emph{active} when occupied.
Their role is to force one vacancy in the row or in a triangle, allowing the position encoded by the row to change.

For an integer $L\ge 1$, we use primary cliques at positions $0,\ldots,L+1$.
The end cliques are the singletons $\{p_0\}$ and $\{q_{L+1}\}$.
For $1\le i\le L$, the primary clique is an edge $p_iq_i$.
We add an edge $\ell_i h_i$ and the edges $p_i h_i$ and $q_i\ell_i$.
When both cliques at this position are full, the only choices are $\{p_i,\ell_i\}$ and $\{q_i,h_i\}$.
Thus, changing the choice requires a vacancy.

The \emph{gap} $i$ lies between positions $i$ and $i+1$ for $0\le i\le L$.
Each gap has two triangles $W_i^Y,W_i^Z$.
We mark the gap $j$ whose count we wish to exclude, where $0\le j\le L$.
At every other gap, $W_i^Y$ has contacts $Y,p_i,q_{i+1}$ with the last one delayed, and $W_i^Z$ has contacts $Z,q_{i+1},p_i$ with the last one delayed.
Thus, if $p_i$ and $q_{i+1}$ are both occupied, each full triangle must choose its flag whenever all the internal edges of the delayed contacts are full.

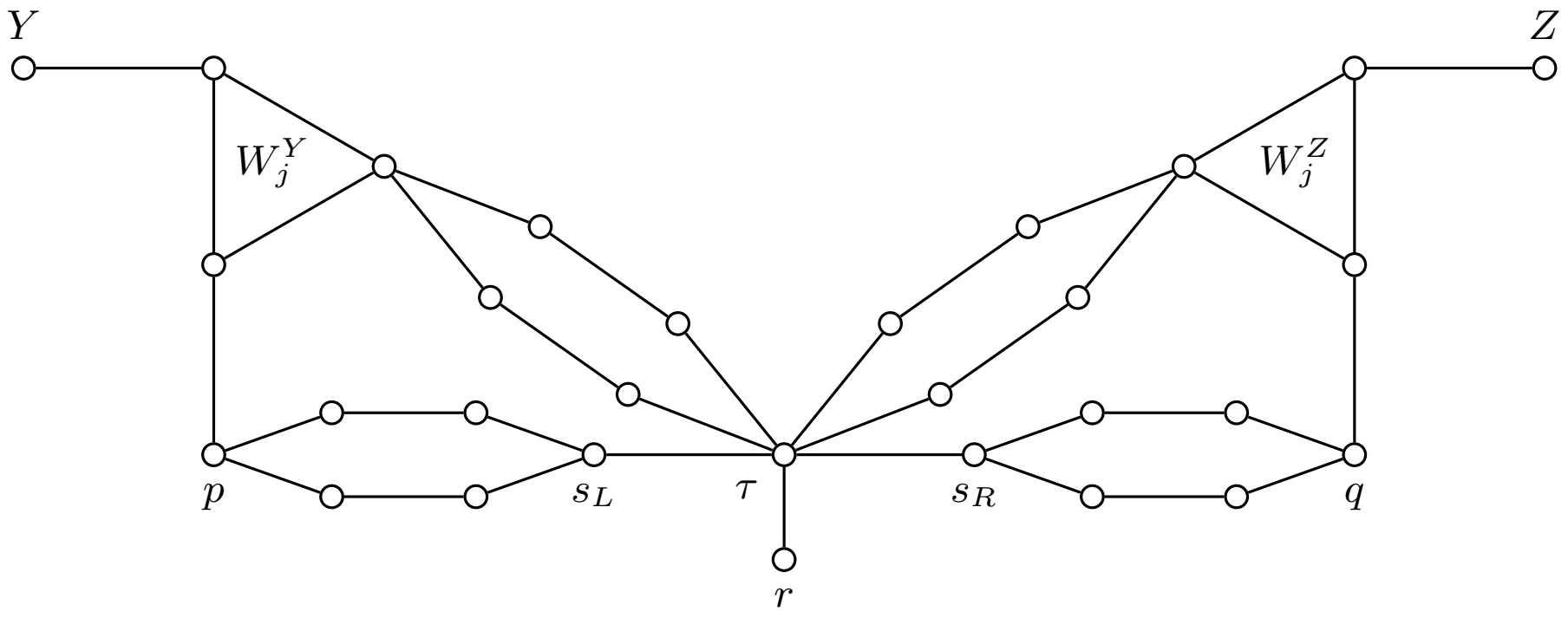
\begin{figure}[ht]
\centering
\begin{adjustbox}{max width=\textwidth}
\begin{tikzpicture}[vertex/.style={circle,draw,fill=white,inner sep=0pt,minimum size=4.8pt},font=\small,semithick]
  \node[vertex,label=below left:$\tau$] (t) at (0,0) {};
  \node[vertex,label=below:$r$] (r) at (0,-.8) {};
  \draw (r)--(t);
  \foreach \side/\sign/\name/\flag in {L/-1/p/Y,R/1/q/Z}{
    \begin{scope}[xscale=\sign]
      \node[vertex,label=below:{$s_{\side}$}] (s\side) at (1.45,0) {};
      \node[vertex,label=below:{$\name$}] (p\side) at (4.35,0) {};
      \node[vertex,label=above:{$\flag$}] (y\side) at (5.8,2.95) {};
      \node[vertex] (a\side) at (4.35,2.95) {};
      \node[vertex] (b\side) at (4.35,1.45) {};
      \node[vertex] (c\side) at (3.05,2.2) {};
      \draw (t)--(s\side);
      \foreach \x/\y in {p/b,b/a,a/y,a/c,c/b} \draw (\x\side)--(\y\side);
      \node at (3.9,2.23) {$W_j^{\flag}$};
      \foreach \i/\d in {a/1,b/-1}{
        \node[vertex] (l\side\i) at (2.35,{.32*\d}) {};
        \node[vertex] (m\side\i) at (3.45,{.32*\d}) {};
        \draw (s\side)--(l\side\i)--(m\side\i)--(p\side);
        \node[vertex] (u\side\i) at ({1-.19*\d},{.73+.27*\d}) {};
        \node[vertex] (v\side\i) at ({2.05-.19*\d},{1.47+.27*\d}) {};
        \draw (t)--(u\side\i)--(v\side\i)--(c\side);
      }
    \end{scope}
  }
\end{tikzpicture}
\end{adjustbox}
\caption{The marked gap in $G$, with $p=p_j$ and $q=q_{j+1}$.
Each delayed contact consists of two paths of length three.
Only $\widehat G$ has the additional edge $s_Ls_R$.}
\label{fig:tj3gap}
\end{figure}

At the marked gap, let $p=p_j$ and $q=q_{j+1}$.
We add the path $s_L\tau s_R$ and the edge $r\tau$.
We use delayed contacts of $s_L$ with $p$ and of $s_R$ with $q$.
The triangles $W_j^Y,W_j^Z$ have contacts $Y,p,\tau$ and $Z,q,\tau$, respectively, with $\tau$ delayed in both.
We call the path on $s_L,\tau,s_R$ the \emph{selector}.
Only in $\widehat G$ do we add the edge $s_Ls_R$, making the selector a clique.
If $p,q$ are both occupied and all cliques are full, the selector must occupy $\tau$, so the two triangles again have to choose their flags.
\Cref{fig:tj3gap} shows how the selector replaces a primary contact of each triangle by a delayed contact with the common vertex $\tau$.

Together these vertices form the \emph{exclusion gadget}.
In $\widehat G$, its internal vertices other than $Y$ are partitioned into $B=8L+13$ cliques.
Indeed, there are $2L+2$ cliques at the positions, six at each unmarked gap, and eleven at the marked gap, including the internal edges of the delayed contacts.
We call an empty clique of this partition a \emph{vacancy}.

\begin{lemma}\label[lemma]{lem:tj3-exclusion}
In $\widehat G$, the exclusion gadget satisfies \cref{eq:tj3-bound} with $C=B$.
At equality, there are no vacancies if both flags are inactive, and exactly one vacancy otherwise.
\end{lemma}
\begin{proof}
The $B$ cliques hold at most one token each, so we only need to show that an active flag forces a vacancy.
If all cliques are full, then the primary choices begin with $p_0$ and end with $q_{L+1}$.
At some gap $i$, both $p_i$ and $q_{i+1}$ are occupied.
As shown above, both triangles at this gap must choose their flags, so neither flag can be active.
Including $Y$ in the count, we therefore have at most $B+Y-(Y\vee b)=B-(1-Y)b\le B-ab$ internal tokens, since $aY$ is an edge.
Equality requires exactly $Y\vee b$ vacancies.
\end{proof}

We next show that moving the vacancy along the row records the height of the terminals.
We describe a placement by the primary choices and the location of its vacancy, if any.
For $0\le i\le L$, let $\mathsf U_i$ mean that all cliques are full, with $p$-choices through position $i$ and $q$-choices thereafter.
The symbols $\mathsf Y_i$ and $\mathsf Z_i$ specify the same primary choices with the sole vacancy in $W_i^Y$ and $W_i^Z$, respectively.
For $0\le i\le L+1$, let $\mathsf E_i$ mean that the only vacancy is at primary position $i$, with $p$-choices before it and $q$-choices after it.
A superscript gives the terminal pattern.
For $0\le i\le L$, the \emph{canonical placement} at count $i$ is of type $\mathsf U_i^{10}$, with every triangle choosing its flag, the selector at $\tau$, and a fixed compatible choice on each internal edge of a delayed contact.
Here, $r$ is empty.

The next lemma shows why both the doubled paths and the extra edges of $\widehat G$ are useful.
The doubled paths prevent a vacancy from moving directly between primary positions and will also prevent a jump from occupying both ends of the selector.

\begin{lemma}\label[lemma]{lem:tj3-row}
Suppose that a sequence of slides in $\widehat G$ starts at a canonical placement with initial height four times its count and keeps all bounds tight.
Up to repetitions, the recorded types form a walk on the path obtained by joining the successive segments
\begin{equation}\label{eq:tj3-rowpath}
 \mathsf U_i^{10}
 \!-\!\mathsf Z_i^{11}
 \!-\!\mathsf E_{i+1}^{11}
 \!-\!\mathsf E_{i+1}^{01}
 \!-\!\mathsf E_{i+1}^{00}
 \!-\!\mathsf Y_{i+1}^{00}
 \!-\!\mathsf U_{i+1}^{00}
 \!-\!\mathsf U_{i+1}^{10}
\end{equation}
for $-1\le i\le L$, omitting end terms with undefined subscripts.
In particular, at pattern $10$ and height $4i$, the placement has type $\mathsf U_i^{10}$, and $r$ must be empty if $i=j$.
Throughout the sequence, if one end of the selector is occupied, the other has two occupied neighbors in $G$.
\end{lemma}
\begin{proof}
To show that the recorded types follow \cref{eq:tj3-rowpath}, we track the vacancy of \cref{lem:tj3-exclusion} and show that it can move only between consecutive types of this path; we then check the terminal patterns and the two ends of the selector.
We first locate the vacancy when a flag is active.
Then we show that the triangles next to a primary vacancy determine how it can be filled.
By equality in \cref{lem:tj3-exclusion}, at $10$ both flags are inactive, at $11$ only $Z$ is active, and at $01$ both are active.
At $00$, only $Y$ can be active, and both flags may be inactive.

Suppose that a flag is active.
By \cref{lem:tj3-exclusion}, there is one vacancy.
No delayed contact has both ends occupied, since this would require two vacancies.
At every gap $i$ with $p_i,q_{i+1}$ occupied, the triangle for each active flag must be empty, unless the gap is marked and the selector is empty.
Indeed, at the marked gap a full selector is then forced to $\tau$.
Thus, two such gaps would require two different vacancies.

If a primary position $i$ is empty, no such gap remains.
The row to the left must consist entirely of $p$-choices, since it starts with $p_0$ when nonempty and cannot change from $p$ to $q$.
The same argument from the right gives only $q$-choices there.
If all primary positions are full, there must be exactly one change from $p$ to $q$, and hence none from $q$ to $p$.
The vacancy must be in the corresponding triangle for the single active flag, or in the marked selector.
In particular, no internal edge of a delayed contact and no edge $\ell_i h_i$ can be empty.

The selector cannot become empty along our sequence.
With that vacancy, both $p,q$ would be occupied, giving each of $s_L,s_R$ two occupied neighbors.
The triangle for an active flag at the marked gap would have to choose $\tau$, giving $\tau$ two occupied neighbors as well.
No single move could fill the selector, even by removing one of these neighbors.
By reversibility, no first move emptying it is possible.

Suppose now that the vacancy is at primary position $i$ and $Y$ is active.
We examine only the choices present at this position, so the argument includes the two singletons.
\begin{itemize}
  \item If $p_i$ exists, then $q_{i+1}$ is occupied, forcing $W_i^Y$ to choose $p_i$ at an unmarked gap.
  At the marked gap the same conclusion holds when the selector occupies $\tau$.
  The only alternative there is $s_L$, which gives $p_i$ two occupied neighbors.
  \item If $q_i$ exists, then $p_{i-1}$ is occupied, forcing $W_{i-1}^Y$ to choose its delayed contact $q_i$ at an unmarked gap.
  At the marked gap the selector cannot occupy $s_L$ because of $p_{i-1}$, or $\tau$ because the triangle would have no choice.
  Thus, it occupies $s_R$.
  In both situations, $q_i$ has two occupied neighbors.
\end{itemize}
Consequently, the only possible insertion is at $p_i$, by emptying $W_i^Y$.
Reading the row from right to left and interchanging $p,q$ and $Y,Z$ gives the corresponding restriction for active $Z$.
Only $q_i$ can then be inserted, by emptying $W_{i-1}^Z$.
When both flags are active, neither insertion is possible.

Conversely, an empty $W_i^Y$ has $Y$ and $p_i$ occupied, and its delayed alternative faces two occupied neighbors because $q_{i+1}$, or $\tau$ at the marked gap, is occupied.
It can therefore be filled only from $Y$ or $p_i$.
An empty $W_i^Z$ can likewise be filled only from $Z$ or $q_{i+1}$.
These moves account for all changes of the vacancy.
Indeed, no flag is adjacent to a primary vertex, and every full primary position retains its choice as long as it stays full, by the edge $\ell_i h_i$ or the singleton restriction.
Thus, both initially and on returning from a triangle vacancy, a full row retains its ordered form until another vacancy is created.

It remains to check the superscripts.
While both flags stay inactive, the only terminal that can change is $a$.
An exchange $a\to Y$ from $10$ would activate $Y$ without creating the required vacancy.
With $a=b=0$, a change of $Y$ must exchange a token with a triangle, since $a$ and the flag choices of the triangles are its only neighbors.
With a triangle vacancy, its active flag determines the terminal pattern.
With a primary vacancy, switching directly between the two single active flags is impossible since $Y,Z$ are nonadjacent.
Activating both from $11$ requires the exchange $a\to Y$, and from $00$ it requires occupying $b$.
These are precisely the changes allowed by \cref{eq:tj3-rowpath}, in either direction.
The two ends of the path include the vacancies at positions $0$ and $L+1$.
Along a segment from $\mathsf U_i^{10}$ to $\mathsf U_{i+1}^{10}$ the terminal pair makes one forward turn.
Backtracking cancels signed changes, proving the height assertion.
At $\mathsf U_j^{10}$ the selector is forced to $\tau$, which is adjacent to $r$.

It remains to check the two ends of the selector.
In every type of \cref{eq:tj3-rowpath}, at least one of $p,q$ is occupied.
Indeed, even in $\mathsf E_i$ the two positions next to the vacancy use a $p$ on the left and a $q$ on the right, whenever present.
Moreover, all internal edges of delayed contacts are full.
If the selector occupies $s_L$, then $p$ is empty, so $q$ is occupied.
Consequently, $s_R$ has two occupied neighbors in $G$ on its paths to $q$.
A jump in $G$ cannot occupy $s_R$ while retaining $s_L$.
Interchanging left and right gives the other direction.
\end{proof}

We still need to realize a turn using only edges present in $G$.
The key is to move the selector away from $\tau$ as soon as the marked gap permits it, so that either triangle can choose $\tau$.

\begin{lemma}\label[lemma]{lem:tj3-rowmoves}
With $r$ empty, the exclusion gadget can follow \cref{eq:tj3-rowpath} from the canonical placement of count $i$ to that of count $i+1$ for $0\le i<L$, using the prescribed exterior exchanges.
At each canonical placement of count different from $j$, we can make $\tau$ empty while fixing the terminals, and undo the preparation after $r$ is vacated.
\end{lemma}
\begin{proof}
We realize the segment of \cref{eq:tj3-rowpath} from count $i$ to count $i+1$ by moving the vacancy through primary position $i+1$, using the direct contacts of $W_i^Z$ and $W_{i+1}^Y$ to empty and refill this position.
Whenever we occupy an end of a delayed contact, we first prepare its two paths with both ends empty.
The paths have private interiors, so these preparations are independent.

Initially, both flags are empty.
If $j\ne i$, one of $p,q$ is empty, so we can slide the selector token from $\tau$ to the corresponding end of the selector.
This move also proves the assertion about making $\tau$ empty at a fixed count.
At each unmarked gap other than $i$, we move the $Z$-triangle token to the choice of an empty primary vertex.
At the marked gap, if different from $i$, the $Z$-triangle can choose $\tau$.
The only $Z$-triangle now choosing $Z$ is $W_i^Z$.
Its token slides to $Z=b$, giving pattern $11$, and the token on $q_{i+1}$ slides into this triangle at its direct contact.
If $j=i$, we can now slide the selector token from $\tau$ to $s_R$ since $q_{i+1}$ is empty and neither triangle chooses $\tau$.

With primary position $i+1$ empty, we slide the token from $h_{i+1}$ to $\ell_{i+1}$.
Every unmarked gap now has an empty primary contact, and the marked gap has $\tau$ empty.
We move each $Y$-triangle token to such a choice, using specifically the direct contact $p_{i+1}$ in $W_{i+1}^Y$ even if that gap is marked.
Thus, we can slide from $a$ to $Y$, giving pattern $01$.
The exterior receives the token from $b$, giving $00$.
We return every $Z$-triangle to its flag.

To insert $p_{i+1}$, the only possible obstruction besides its own $Y$-triangle is the selector when $j=i+1$.
In that event, neither triangle at the marked gap chooses $\tau$, so the selector token can return to $\tau$ before the insertion.
We slide from $W_{i+1}^Y$ to $p_{i+1}$ and from $Y$ to the vacant triangle at its flag contact.
The exterior now supplies $a$.
With both flags empty, we return all triangles to their flag choices, restore the selector to $\tau$ if necessary, and restore the canonical choices on the paths.
All selector moves used an edge of the path $s_L\tau s_R$.
\end{proof}

Each variable needs a cap and one exclusion gadget per occurrence.
If we identified all their terminals, several gadgets would need to supply a token in the same move.
Instead, we distribute the steps of one pair among two other pairs and repeat this construction along a binary tree.

For terminals $(u,v)$ we add two vertices $c,d$.
The two child gadgets have terminals $(u,c)$ and $(d,v)$.
We also add a path of length three joining $d$ and $c$ with two new internal vertices.
There are no edges among $u,v,c,d$.
All pairs use the usual orientation.
At a canonical placement the three pairs have pattern $10$ and the same count, with $c=0$ and $d=1$.

\begin{lemma}\label[lemma]{lem:tj3-split}
If both child gadgets satisfy \cref{eq:tj3-bound}, the combined gadget does as well.
Along a sequence with tight bounds starting at a canonical placement, whenever $(u,v)$ has pattern $10$ or $01$, both child pairs have its pattern and height.
Conversely, we can realize a forward turn, or its first two steps, whenever both children can realize the corresponding sequences and the prescribed exterior exchanges are available.
\end{lemma}
\begin{proof}
To prove the lemma, we show that at equality the bits $u,v,c,d$ can only go around a cycle of eight words, along which the two children take their steps in a fixed order.
After subtracting the child constants and the constant of the path, the contribution is at most $c(1-u)+d(1-v)-cd\le 1-uv$.
At $10$ equality forces $(c,d)$ to be $01$, and at $01$ it forces $10$.
At $11$ it forbids only $11$ for $(c,d)$, and at $00$ it forbids only $00$.
Since at most one of the four bits changes at a time, the possible changes form a cycle in the order $1001$, $1101$, $1100$, $1110$, $0110$, $0010$, $0011$, $0001$, $1001$ of the words $uvcd$.
Indeed, with $(u,v)$ equal to $11$ or $00$, the three choices for $(c,d)$ form a path from $01$ to $10$.
The two remaining words join the corresponding ends of these paths.
On the first half of the cycle the right child takes two forward steps and then the left child does the same.
The second half has the same order of steps.
Hence, the three heights agree at the ends of each half, and retracing steps preserves this conclusion.

To follow the cycle, a change of $u$ or $v$ uses the corresponding child and the prescribed exchange at the parent.
For a change of $c$, the bits $u,d$ are opposite, and for a change of $d$, the bits $v,c$ are opposite.
By \cref{eq:tj3-bound}, the gadget whose other terminal is occupied must exchange a token with the changing vertex.
The other gadget needs no internal change of count.
We prepare both before making that exchange.
The path always permits this preparation, since its internal token can move freely when both ends are empty.
These moves realize the entire cycle or the first half, and reversing the sequence realizes the corresponding backward steps.
\end{proof}

Using a binary tree with a cap of parameter $K$ and any number of exclusion gadgets as leaves, we obtain a gadget on a single pair $P$.
We allow the cap alone.
All exclusion gadgets use the same $r$ and have $L>K$.
By repeated application of \cref{lem:tj3-split}, at pattern $10$ every test sees the count of $P$.
Moreover,
\begin{equation}\label{eq:tj3-limits}
  -1\le h(P)\le 4K+3.
\end{equation}
Indeed, heights $-2$ and $4K+4$ have patterns $01$ and $10$, respectively, so either height would also occur at the cap, contradicting \cref{lem:tj3-cap}.
Starting at a canonical count in $[0,K]$, a walk cannot cross these two forbidden heights.
When $r$ is empty, we apply \cref{lem:tj3-split} recursively.
From a canonical count $i$ with $0\le i<K$ we can make a full forward turn.
At $i=K$ we can still make its first two steps.
At a canonical count different from all marked indices, we can prepare all the selectors independently to allow $r$ to be occupied.
We keep the pairs fixed throughout such a test.

We use the difference between an output count and an input count either to store a variable, as in the variable gadgets of Abbas et al.~\cite{Abbas2026}, or to record a successful clause test.
Ordinarily the two counts advance together.
We need a second way to move the tokens that changes only the output count, and we must confine such changes to a specified interval of input counts.

\begin{figure}[ht]
\centering
\begin{adjustbox}{max width=\textwidth}
\begin{tikzpicture}
\begin{scope}[patternvertex/.style={draw,rounded corners=2pt,align=center,minimum width=15mm,inner sep=5pt},font=\small,semithick]
  \foreach \letter/\word/\xpos/\ypos in {
      A/10010/0/0,B/10110/-2.15/0,C/10100/-4.3/0,
      D/01100/-6.45/-.98,E/01000/-4.3/-1.96,
      F/01010/-2.15/-1.96,G/00010/0/-1.96,
      H/10001/2.5/0,I/00001/2.5/-1.96}{
    \node[patternvertex] (\letter) at (\xpos,\ypos) {$\mathsf{\letter}$\\[-1pt]$\word$};
  }
  \foreach \x/\y in {A/B,B/C,C/D,D/E,E/F,F/G,G/A,A/H,H/I,I/G} \draw (\x)--(\y);
  \draw[line width=1.4pt] (C.north) to[out=66,in=114,looseness=.55] (H.north);
\end{scope}
\begin{scope}[shift={(-6.8,3.1)},scale=1.25,label distance=3.5pt,
  vx/.style={circle,draw,fill=white,minimum size=3.4mm,inner sep=0pt,outer sep=0pt},
  every label/.style={font=\small,inner sep=1pt}]
  \node[vx,label=above:$a$] (a) at (0,0) {};
  \node[vx,label=above:$x$] (x) at (1.3,0) {};
  \node[vx] (ux2) at (2.1,0.55) {};
  \node[vx] (ux1) at (3.1,0.55) {};
  \node[vx] (xu2) at (2.1,-0.55) {};
  \node[vx] (xu1) at (3.1,-0.55) {};
  \node[vx,label=above:$u$] (u) at (3.9,0) {};
  \node[vx,label=right:$y$] (y) at (5.1,0.55) {};
  \node[vx,label=right:$z$] (z) at (5.1,-0.55) {};
  \foreach \p/\q in {a/x,u/z,u/ux1,ux1/ux2,ux2/x,u/xu1,xu1/xu2,xu2/x} \draw (\p)--(\q);
  \draw[line width=1.4pt] (u)--(y);
  \node[anchor=west,align=left,font=\small] at (5.95,0)
    {$Q=(a,y)$ \quad input\\
     $P=(z,y)$ \quad output\\
     $R=(z,x)$ \quad interval counter, reverse orientation\\
     test vertex $u$, test edge $uz$};
\end{scope}
\node[font=\small] at (-7.6,3.6) {(a)};
\node[font=\small] at (-7.6,0.9) {(b)};
\end{tikzpicture}
\end{adjustbox}
\caption[The gadget and the changes of its five bits]{(a) The two paths of length three joining $u$ and $x$ form a delayed contact.
The gadgets attached to $P$ and $R$ are omitted.
(b) Possible changes of the five bits $a,x,y,z,u$ when the bound is tight.
Only a move along the bold edge $\mathsf{HC}$ changes the difference stored by the gadget.
The step from $\mathsf H$ to $\mathsf C$ slides a token from $u$ to $y$ along the bold edge in (a).}
\label{fig:tj3cycle}
\end{figure}
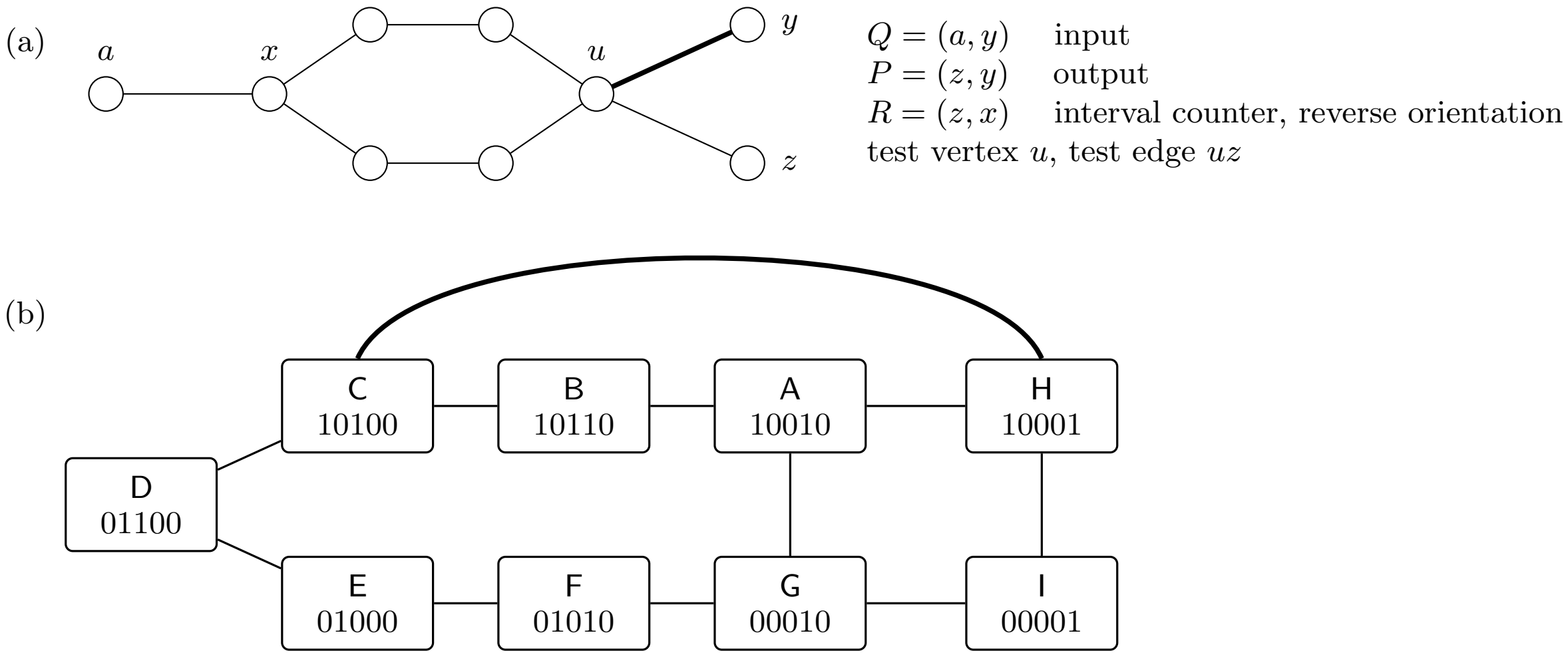

The input pair $Q=(a,y)$ uses the usual orientation.
We add vertices $x,z,u$, the edges $ax,uy,uz$, and a delayed contact of $u$ with $x$.
In particular, $ux$ is not an edge.
On the output pair $P=(z,y)$ we use the combined gadget of \cref{lem:tj3-split} with a cap of parameter $K$.
On $R=(z,x)$ we use the counter of \cref{lem:tj3-interval} with interval $[\lambda,\mu]$, test vertex $g=u$, and the reverse orientation.
Its first terminal is $z$, so $uz$ is the edge used for the test.
The only additional edges to internal vertices will join external vertices to $u$ or to the selectors of exclusion gadgets on $P$.
\Cref{fig:tj3cycle}(a) shows how the input and output pairs share $y$ and how the output pair and the interval counter share $z$.

We describe the possible changes by recording the five bits in the order $a,x,y,z,u$.
The labels $\mathsf A$ through $\mathsf I$ in \cref{fig:tj3cycle}(b) refer to the five-bit words shown there and leave all other vertices unspecified.
The two cycles $\mathsf{ABCDEFGA}$ and $\mathsf{AHIGA}$ share the edge $\mathsf{AG}$.
We show that the extra edge $\mathsf{HC}$ is the only one at which the stored difference can change.

\begin{lemma}\label[lemma]{lem:tj3-projection}
In $\widehat G$, the gadget on $Q$ satisfies \cref{eq:tj3-bound}.
At equality only the nine words in \cref{fig:tj3cycle}(b) can occur, and every slide changing the word follows an edge of the figure.
\end{lemma}
\begin{proof}
We prove the bound by cases on the bits $u$ and $z$, which also yields the nine words attaining it, and then determine the slides between these words.
We subtract the two constants of the gadgets on $P,R$ and the two tokens allowed on the internal edges of the delayed contact.
Occupying both $x,u$ would forfeit both of these tokens.
Thus, the remaining contribution is at most $x+z+u-xz-yz-2xu$.
We compare this expression with $1-ay$ using the edges $ax,uy,uz$.
\begin{itemize}
  \item If $u=1$, then $y=z=0$, so the expression is $1-x$.
  Equality requires $x=0$, giving $\mathsf H$ or $\mathsf I$.
  \item If $z=1$, then $u=0$, so the expression is $1-y$.
  Equality requires $a=1$ when $y=1$, giving $\mathsf B$.
  When $y=0$, the three choices for $a,x$ allowed by $ax$ give $\mathsf A,\mathsf F,\mathsf G$.
  \item If $u=z=0$, the expression is $x$.
  When $x=1$, the edge $ax$ forces $a=0$, giving $\mathsf D$ or $\mathsf E$.
  When $x=0$, equality requires $a=y=1$, giving $\mathsf C$.
\end{itemize}
In particular, all internal edges of the delayed contact are full at equality.

A slide changing only one of the five bits keeps $u$ fixed, since none of the seven words with $u=0$ has $x=y=z=0$.
Among those seven words, the changes of a single bit form the path $\mathsf{CBAGFED}$.
Indeed, with $z=1$ they form $\mathsf{BAGF}$, and with $z=0$ only $\mathsf D$ and $\mathsf E$ differ in one bit.
The changes of $z$ join $\mathsf B$ to $\mathsf C$ and $\mathsf F$ to $\mathsf E$.
With $u=1$ only $\mathsf{HI}$ is possible.
For changes of two bits, exchanging $u$ with $z$ gives $\mathsf{HA}$ or $\mathsf{IG}$, and exchanging $u$ with $y$ gives $\mathsf{HC}$.
An exchange on $ax$ would give either $\mathsf{CD}$ or $\mathsf{FA}$.
The latter changes $R$ between $11$ and $10$ without changing the number of tokens internal to its counter, contradicting tightness.
These are all the edges among the five vertices.
\end{proof}

At $\mathsf A$, all three pairs have pattern $10$.
We start with both $Q$ and $R$ at count zero and $P$ at a canonical count $j_0$, using the initial word on $R$.
Partway through a turn, the progress of $P$ within that turn can differ from that of $Q$ by one step.
For a word $V$ of \cref{lem:tj3-projection}, let $\delta(V)$ be $1$ on $\mathsf C,\mathsf F,\mathsf G$, be $-1$ on $\mathsf H$, and be zero elsewhere.
We use the \emph{offset}
\begin{equation}\label{eq:tj3-offsetdef}
   j=\bigl(h(P)-h(Q)-\delta(V)\bigr)/4
\end{equation}
to recover the difference of the counts at all stages of a turn.

\begin{lemma}\label[lemma]{lem:tj3-offset}
Along every sequence with tight bounds from the specified start, the offset is an integer.
It decreases by one on $\mathsf H\to\mathsf C$, increases by one on the reverse step, and is unchanged otherwise.
At $\mathsf A$ we have $h(Q)=h(R)$.
At $\mathsf H$ we have $h(Q)=4i$ and $h(R)=4i+1$ for some $\lambda\le i\le\mu$.
\end{lemma}
\begin{proof}
To determine how the offset changes, we compare the signed changes of the three heights first on the two cycles that remain when the edge $\mathsf{HC}$ is omitted, and then with $\mathsf{HC}$ restored.
On $\mathsf{ABCDEFGA}$ the steps advancing $Q$ are $\mathsf{AB},\mathsf{CD},\mathsf{DE},\mathsf{GA}$.
Those advancing $P$ are $\mathsf{AB},\mathsf{BC},\mathsf{DE},\mathsf{EF}$, and those advancing $R$ are $\mathsf{BC},\mathsf{CD},\mathsf{EF},\mathsf{FG}$.
Thus, each pair makes one forward turn.
On $\mathsf{AHIGA}$, the steps $\mathsf{AH}$ and $\mathsf{IG}$ change $P,R$ in opposite directions and undo one another.
The steps $\mathsf{HI}$ and $\mathsf{GA}$ likewise cancel for $Q$.

It follows that the net change of either height difference from $\mathsf A$ to a word $V$ is independent of the chosen walk avoiding $\mathsf{HC}$.
Indeed, we may replace each traversal of $\mathsf{IG}$ by the other path between its ends on $\mathsf{AHIGA}$, and then do the same for $\mathsf{GA}$ on $\mathsf{ABCDEFGA}$.
Neither replacement changes either difference, and the remaining edges form a tree.
For $h(P)-h(Q)$ this change is exactly $\delta(V)$.
On the first cycle, $P$ gains one step on $\mathsf{BC}$ and $\mathsf{EF}$ and loses it on $\mathsf{CD}$ and $\mathsf{GA}$, respectively.
On the path $\mathsf{AHI}$ it loses a step and regains it.

Restoring $\mathsf{HC}$ adds the circuit $\mathsf{AHCBA}$.
On this circuit $P$ makes one backward turn, while $Q$ and $R$ each take one step and retrace it.
Thus, using $\mathsf H\to\mathsf C$ instead of the path $\mathsf{HABC}$ subtracts four from $h(P)-h(Q)$ and leaves the change of $h(Q)-h(R)$ the same.
Since the initial offset is $j_0$, \cref{eq:tj3-offsetdef} gives the claimed integer changes.
Moreover, $h(Q)-h(R)$ is still determined by the word.
It is zero at $\mathsf A$ and $-1$ at $\mathsf H$, by the step $\mathsf A\to\mathsf H$.
At $\mathsf H$, the input $Q$ has pattern $10$, the pair $R$ has pattern $00$, and $u$ is occupied.
The interval restriction now follows from \cref{lem:tj3-interval}.
\end{proof}

For the converse, a canonical placement at input count $i$ and offset $j$ uses $\mathsf A$, the canonical placement of count $i$ on $R$, and that of count $i+j$ on $P$.
We use a fixed full placement on the two paths joining $u$ and $x$.
We assume $0\le i\le M$ and $0\le i+j\le K$.
We need the following two ways to move from such a placement.

\begin{lemma}\label[lemma]{lem:tj3-localmoves}
Suppose that the exterior permits the indicated terminal changes and exchanges, and that $r$ is empty if $P$ has exclusion gadgets.
\begin{enumerate}[(a)]
 \item We can advance $Q$ by two steps in the usual orientation.\label[eitem]{it:tj3-localmoves-a}
 If $i<M$ and $i+j<K$, we can continue to the canonical placement at count $i+1$ and offset $j$.
 \item If $\lambda\le i\le\mu$ and $i+j>0$, and the exterior permits occupying $u$, we can reach the canonical placement at count $i$ and offset $j-1$ without exchanging tokens with the exterior of $Q$.\label[eitem]{it:tj3-localmoves-b}
\end{enumerate}
\end{lemma}
\begin{proof}
In order to realize these moves, we follow the long cycle $\mathsf{ABCDEFGA}$ of \cref{fig:tj3cycle}(b) for an ordinary turn and the circuit $\mathsf{AHCBA}$ through $\mathsf{HC}$ to change the offset.
Before occupying $u$ or $x$, we prepare their delayed contact with both ends empty.
\begin{enumerate}[(a)]
 \item Along $\mathsf{ABCDEFGA}$, the gadget on $P$ first supplies $y$ and then receives $z$.
 The latter slide also gives the first step $10\to00$ on $R$.
 We exchange $a$ for $x$, reaching $\mathsf D$.
 Each of $Q,P,R$ has now advanced two steps, which is possible even at the last canonical count by \cref{lem:tj3-advance,lem:tj3-cap,lem:tj3-rowmoves,lem:tj3-split}.

 For a full turn, the exterior next receives $y$, giving $\mathsf E$.
 The counter on $R$ supplies $z$ and then receives $x$.
 Finally, the exterior supplies $a$.
 Both $P$ and $R$ have followed their forward turns, so their placements can be restored to the canonical ones for the new counts.
 \item We follow $\mathsf{AHCBA}$.
 By \cref{lem:tj3-interval}, we can prepare the test on $R$ before sliding from $z$ to $u$.
 The next slide takes this token from $u$ to $y$.
 The gadget on $P$ supplies $z$ and then receives $y$.
 In these four moves $P$ follows a backward turn, available by reversing a forward turn from count $i+j-1$.
 The pair $R$ has gone from $10$ to $00$ and back, and we undo its preparations after $u$ is empty.
 The pair $Q$ has gone from $10$ to $11$ and back without using any exterior token.
\end{enumerate}
At each shared step we prepare both affected pairs before making the indicated exchange.
Any gadget receiving or supplying no token keeps its internal count.
Once $u,x$ are both empty, we can restore the two paths joining them.
All the sequences are reversible.
\end{proof}

\subsection{Combining the gadgets}\label{sec:tj3-clock}

In this section, we combine the gadgets into the graph $G$ of the reduction and define the independent sets $I_s$ and $I_t$.
We then show that every sequence of token-jumps from $I_s$ consists of slides in $\widehat G$ and that all pairs of the clock make their turns together.
The clock coordinates an ordered list of pairs, one per clause, one per variable of each copy, and one per odd turn strictly between $0$ and $D$.
The last group prevents a clause from being checked at an odd turn.
Two adjacent vertices $w,r$ control all the tests.
Occupying $w$ prevents a change of a clause offset.
During each clause test, occupying $r$ will require all exclusion gadgets to allow their current readings.
Abbas et al.~\cite{Abbas2026} control their tests in the same way, with an edge $wr$, edges from $r$ to their clock, and an interval for each clause.

Let $N$ be the length of the list and let $Q_i=(\xi_i,\eta_i)$ for $1\le i\le N$ be its distinct input pairs.
We use a new vertex $\sigma$, the edges $\xi_i\eta_{i+1}$ for $1\le i<N$, and the paths $\eta_1s't'\sigma$ and $\sigma u'v'\xi_N$ with four new internal vertices.
We add the edges $wr,r\sigma$ and join $r$ to $\eta_i$ for every pair after the clause pairs.
Every counter for an interval uses $M=D+1$, and every exclusion gadget uses $L=D+4$ and the same vertex $r$.
Thus, $r$ is adjacent to the middle vertex $\tau$ of the selector in every exclusion gadget.
We attach the following gadgets in the indicated order, always with new internal vertices.

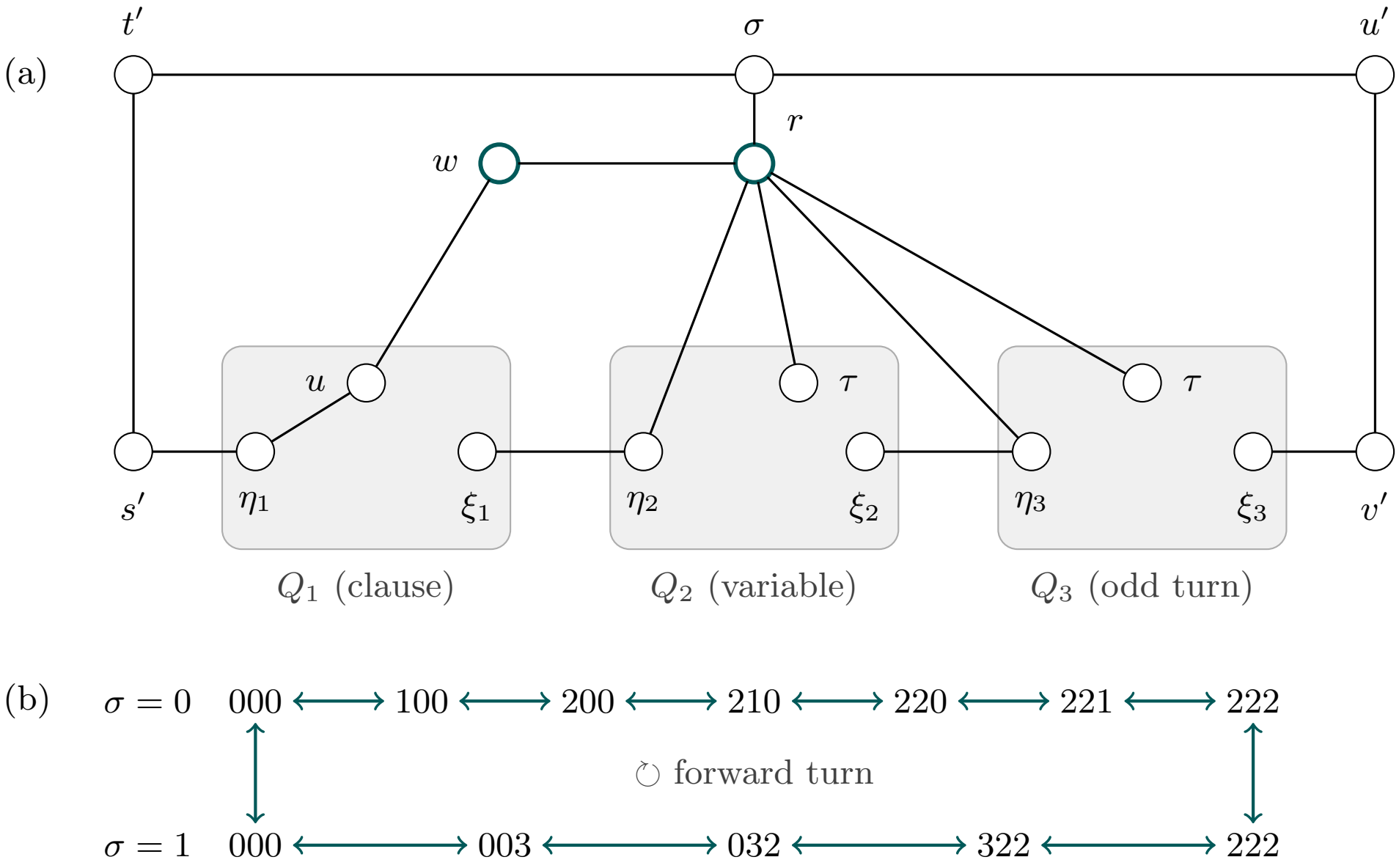
\begin{figure}[ht]
\centering
\begin{adjustbox}{max width=\textwidth}
\begin{tikzpicture}[font=\small,label distance=2pt,
  vtx/.style={circle,draw,fill=white,minimum size=3.4mm,inner sep=0pt,outer sep=0pt},
  ctl/.style={vtx,line width=1.1pt,draw=teal!70!black},
  gedge/.style={line width=0.6pt},
  gad/.style={rounded corners=5pt,fill=black!6,draw=black!32},
  note/.style={font=\small,text=black!75},
  wrd/.style={inner sep=1.5pt},
  lnk/.style={teal!70!black,line width=0.8pt,<->,shorten <=1pt,shorten >=1pt}]
\node[anchor=west] at (-2.4,3.4) {(a)};
\path[gad] (-0.3,-0.88) rectangle (2.3,0.95);
\path[gad] (3.2,-0.88) rectangle (5.8,0.95);
\path[gad] (6.7,-0.88) rectangle (9.3,0.95);
\node[note,anchor=north] at (1,-0.95) {$Q_1$ (clause)};
\node[note,anchor=north] at (4.5,-0.95) {$Q_2$ (variable)};
\node[note,anchor=north] at (8,-0.95) {$Q_3$ (odd turn)};
\node[vtx,label=below:$\eta_1$] (eta1) at (0,0) {};
\node[vtx,label=below:$\xi_1$] (xi1) at (2,0) {};
\node[vtx,label=below:$\eta_2$] (eta2) at (3.5,0) {};
\node[vtx,label=below:$\xi_2$] (xi2) at (5.5,0) {};
\node[vtx,label=below:$\eta_3$] (eta3) at (7,0) {};
\node[vtx,label=below:$\xi_3$] (xi3) at (9,0) {};
\node[vtx,label=below:$s'$] (sp) at (-1.1,0) {};
\node[vtx,label=above:$t'$] (tp) at (-1.1,3.4) {};
\node[vtx,label=above:$\sigma$] (sig) at (4.5,3.4) {};
\node[vtx,label=above:$u'$] (up) at (10.1,3.4) {};
\node[vtx,label=below:$v'$] (vp) at (10.1,0) {};
\node[ctl,label=left:$w$] (w) at (2.2,2.6) {};
\node[ctl,label=above right:$r$] (r) at (4.5,2.6) {};
\node[vtx,label=left:$u$] (uc) at (1,0.62) {};
\node[vtx,label=right:$\tau$] (tv) at (4.9,0.62) {};
\node[vtx,label=right:$\tau$] (to) at (8,0.62) {};
\foreach \p/\q in {xi1/eta2,xi2/eta3,eta1/sp,sp/tp,tp/sig,sig/up,up/vp,vp/xi3,w/r,r/sig,r/eta2,r/eta3,w/uc,r/tv,r/to,uc/eta1}
  \draw[gedge] (\p) -- (\q);
\node[anchor=west] at (-2.4,-2.25) {(b)};
\node[anchor=east] at (-0.45,-2.25) {$\sigma=0$};
\node[anchor=east] at (-0.45,-3.55) {$\sigma=1$};
\foreach \x/\ww [count=\idx from 0] in {0/000,1.5/100,3/200,4.5/210,6/220,7.5/221,9/222}
  \node[wrd] (wt\idx) at (\x,-2.25) {$\ww$};
\foreach \x/\ww [count=\idx from 0] in {0/000,2.25/003,4.5/032,6.75/322,9/222}
  \node[wrd] (wb\idx) at (\x,-3.55) {$\ww$};
\foreach \p/\q in {wt0/wt1,wt1/wt2,wt2/wt3,wt3/wt4,wt4/wt5,wt5/wt6,wb0/wb1,wb1/wb2,wb2/wb3,wb3/wb4,wt0/wb0,wt6/wb4}
  \draw[lnk] (\p) -- (\q);
\node[note] at (4.5,-2.9) {$\circlearrowright$ forward turn};
\end{tikzpicture}
\end{adjustbox}
\caption[The clock and the two phases of a turn]{A schematic clock with one representative pair from each group, numbered locally.
(a) Each shaded region shows the two terminals and one additional vertex of an attached gadget.
The thick outlines mark the control vertices $w$ and $r$.
The clause vertex $u$ is adjacent to $w$ and to $\eta_1$.
The two vertices labelled $\tau$ belong to distinct exclusion gadgets and are both adjacent to $r$.
(b) In each word, the $i$th digit records the pattern of $Q_i=(\xi_i,\eta_i)$.
The digits $0,1,2,3$ stand for $10,11,01,00$, respectively.
For fixed $\sigma$, the word follows the corresponding row in either direction.
The two rows are joined only at $000$ and $222$, where $\sigma$ can change.
One clockwise circuit advances all three pairs by one turn.}
\label{fig:tj3-clock}
\end{figure}

\begin{enumerate}[(1)]
  \item For each clause of $\Phi$ with first and last occurrences $p_1,p_2$, we use the gadget of \cref{lem:tj3-projection} with interval $[2p_1,2p_2]$ and a cap alone on the output, with $K=D-1$.
  We join its vertex $u$ to $w$.
  The cap will force this clause to decrease its offset during a passage from $0$ to $D$.
  \item For each variable of $\Phi$, we use the same construction with interval $[0,0]$ in the first copy and $[D,D]$ in the second.
  Abbas et al.~\cite{Abbas2026} use the interval $[0,0]$ in the same way for their single copy.
  The output has a cap with $K=D+1$ and one exclusion gadget for each occurrence of this variable.
  For occurrence $p$, its marked index is $2p$ for a positive literal and $2p+1$ for a negative literal.
  We combine these gadgets as in \cref{lem:tj3-split}.
  The vertex $u$ of a variable has no edge to $w$.
  \item For each odd integer strictly between $0$ and $D$, we attach an exclusion gadget directly to a new pair of the list, with that integer as its marked index.
\end{enumerate}
In the first two groups, the local input $(a,y)$ is $(\xi_i,\eta_i)$.
The third group uses $(\xi_i,\eta_i)$ as the terminals $(a,b)$ of its exclusion gadget.
There are no further edges in $G$.
\Cref{fig:tj3-clock}(a) shows how the three groups of gadgets attach to the clock.

We specify two families of canonical states $J_q(\alpha,\beta)$ for $q\in\{0,D\}$ and all Boolean assignments $\alpha,\beta$ to the respective copies.
Every pair $Q_i$ has pattern $10$ at count $q$.
We occupy $w,t',u'$ and leave $r,\sigma,s',v'$ empty.
Each clause and variable gadget uses its canonical placement at input count $q$.
The clause offsets are all zero at $0$ and all $-1$ at $D$.
The variable offsets are the bits of $\alpha,\beta$ at either end.
The last group uses the canonical placements of count $q$.
All the required output counts lie between zero and the respective cap parameters.
The endpoints of the reduction are $I_s=J_0(s,s)$ and $I_t=J_0(t,t)$.
We initialize all heights at four times the corresponding canonical counts in $I_s$.

We now justify the tightness assumptions used in every local argument.
Let $C_i$ denote the constant in \cref{eq:tj3-bound} for the gadget attached at $Q_i$, including all its internal gadgets, and let $\displaystyle k=N+3+\sum_{i=1}^{N} C_i$.

\begin{lemma}\label[lemma]{lem:tj3-saturation}
Each canonical state $J_q(\alpha,\beta)$ is an independent $k$-set of $\widehat G$.
Every sequence of token-jumps in $G$ from $I_s$ consists of independent $k$-sets of $\widehat G$ in which consecutive sets differ by one slide in $\widehat G$, and all local bounds remain tight.
\end{lemma}
\begin{proof}
The idea is to show that $k$ is the maximum size of an independent set of $\widehat G$, so that every jump between independent $k$-sets of $\widehat G$ is a slide, and that no jump from $I_s$ can be the first to violate an added edge.
We first sum the local bounds in $\widehat G$.
The edge $wr$ contributes at most one token and the two end paths contribute at most $2-\sigma(\eta_1+\xi_N)$ internal tokens.
After subtracting the constants $\displaystyle 3+\sum_{i=1}^N C_i$, the number of tokens is at most $\displaystyle\sigma+\sum_{i=1}^N(\xi_i+\eta_i-\xi_i\eta_i)-\sigma(\eta_1+\xi_N)$.
For $\sigma=0$, this expression counts the nonempty pairs, so it is at most $N$.
For $\sigma=1$, it equals $\displaystyle 1+\sum_{i=1}^{N-1}(\xi_i+\eta_{i+1})-\sum_{i=1}^N \xi_i\eta_i\le N$, since $\xi_i\eta_{i+1}$ is an edge for $i<N$.
Thus, every independent $k$-set of $\widehat G$ attains equality in every bound, including all bounds used recursively inside the gadgets.
Each canonical state attains these bounds.
Indeed, all pairs have pattern $10$, the chosen internal vertices of the end paths avoid the occupied terminals, all clause vertices $u$ are empty, and $r$ is empty.
Together with the canonical choices inside the gadgets, these conditions give independence even in $\widehat G$.

As long as a sequence from $I_s$ stays independent in $\widehat G$, every jump is a slide there by the upper bound $k$.
If there were a first jump violating an added edge, the preceding sequence would satisfy \cref{lem:tj3-row} in the corresponding exclusion gadget.
By the last assertion of that lemma, the destination has two occupied neighbors in $G$, and the jump vacates at most one of them.
Hence, the whole sequence stays independent in $\widehat G$.
\end{proof}

In particular, exactly one of $w,r$ is occupied throughout, so their token can move only along $wr$.
The maximum-size argument concerns $\widehat G$ alone.
We make no assumption that $I_s$ or $I_t$ is maximum in $G$.

We next show that the heights of the different inputs measure the progress of a single clock.
For brevity, let $\rho_0,\rho_1,\rho_2,\rho_3$ denote the patterns $10,11,01,00$, respectively, in their usual cyclic order.
A \emph{block} is a maximal consecutive part of a sequence in which the occupancy of $\sigma$ is constant.
We assign an integer $q$, called the \emph{turn}, to each block with $\sigma=0$.

\begin{lemma}\label[lemma]{lem:tj3-sync}
Along every sequence from $I_s$, the turns start at zero and can be assigned so that in each block with $\sigma=0$, the height $h(Q_i)$ is $4q$, $4q+1$ or $4q+2$ when $Q_i$ has pattern $\rho_0$, $\rho_1$ or $\rho_2$, respectively.
Successive blocks with $\sigma=0$ have turns differing by at most one.
An increase by one passes through a block with $\sigma=1$ going from all $\rho_2$ to all $\rho_0$, and a decrease reverses these endpoints.
Consider a block with $\sigma=1$ entered from turn $q$ at all $\rho_2$ or from turn $q+1$ at all $\rho_0$.
Whenever $Q_i$ has pattern $\rho_3$ in this block, its height is $4q+3$, even if the block returns to the end where it began.
\end{lemma}
\begin{proof}
To show that all pairs of the clock make their turns together, we use the two equality cases in the proof of \cref{lem:tj3-saturation} to determine the word of patterns $Q_1,\ldots,Q_N$.
\begin{itemize}
  \item \textbf{Case 1 ($\sigma=0$).}
  Each pair is nonempty.
  Once a pair has its first vertex occupied, the edge $\xi_i\eta_{i+1}$ forces the following pair, if present, to be $\rho_0$.
  Thus, the word consists of a prefix of $\rho_2$'s, at most one $\rho_1$, and a suffix of $\rho_0$'s.
  A slide along $\xi_i\eta_{i+1}$ would have to change $\rho_1\rho_0$ to $\rho_2\rho_1$ or the reverse to keep both pairs nonempty.
  Such a slide would change both required internal counts without moving any internal token.
  Hence, only one pair can change at a time, and the word follows the path that replaces $\rho_0$ by $\rho_1$ and then by $\rho_2$ in increasing order of the indices, or retraces its steps.
  \item \textbf{Case 2 ($\sigma=1$).}
  Every edge $\xi_i\eta_{i+1}$ has exactly one token, and each pair has at most one.
  A $\rho_0$ must be preceded by a $\rho_0$ if it has a predecessor, and a $\rho_2$ must be followed by a $\rho_2$ if it has a successor.
  A $\rho_3$ requires a $\rho_0$ immediately before it and a $\rho_2$ immediately after it, when present.
  Hence, the word is all $\rho_2$, all $\rho_0$, or a prefix of $\rho_0$'s followed by one $\rho_3$ and a suffix of $\rho_2$'s.
  A change on any of the edges $\xi_i\eta_{i+1}$ must exchange its two bits, moving the $\rho_3$ one position.
  Only $\eta_1$ and $\xi_N$ can change singly, creating or removing the $\rho_3$ at an end.
\end{itemize}
No terminal of a pair $Q_i$ is adjacent to $\sigma$.
Thus, changing $\sigma$ leaves the word fixed, and the only words common to the two cases are all $\rho_0$ and all $\rho_2$.
The two paths of words are therefore joined at their corresponding ends by the changes of $\sigma$.
\Cref{fig:tj3-clock}(b) illustrates how the changes of $\sigma$ join the two paths of words.
Starting with all $\rho_0$ at $\sigma=0$, a forward circuit takes each pair through $\rho_0,\rho_1,\rho_2$ while $\sigma=0$ and through $\rho_2,\rho_3,\rho_0$ while $\sigma=1$.
It adds four to every height.
Within each path of words, reversing steps cancels their signed changes, so a return to the same end has no net effect.
The asserted heights follow, including on partial traversals.
\end{proof}

\subsection{Proving correctness}\label{sec:tj3-correct}

In this section, we prove that $I_s$ can be transformed into $I_t$ by token-jumps in $G$ if and only if there is a path from $s$ to $t$ in the solution graph of $\varphi$.
We first explain how to advance the clock whenever each attached gadget can perform the required part of a turn.
Starting with all pairs at $\rho_0$ and $w,t',u'$ occupied, we advance the pairs from $\rho_0$ through $\rho_1$ to $\rho_2$ in increasing order.
The first two steps at each pair use only its own gadget, by \cref{lem:tj3-localmoves,lem:tj3-rowmoves}.
The preceding pair, if present, is already at $\rho_2$, so its first vertex does not obstruct the new $\rho_1$.
We may stop after any prefix and later undo that prefix.

Once all pairs are at $\rho_2$, we use, in this order, the slides $u'\to v'$, $t'\to\sigma$, $\eta_1\to s'$, $\eta_{i+1}\to \xi_i$ for $1\le i<N$, $v'\to\xi_N$, $\sigma\to u'$ and $s'\to t'$, where the indexed slides are in increasing order.
The first slide is possible because $\xi_N$ is now empty, and it frees $\sigma$ for the second.
The slide from $\eta_1$ starts the first pair on $\rho_2\to \rho_3$.
Each indexed slide simultaneously completes $\rho_3\to \rho_0$ at one pair and starts $\rho_2\to \rho_3$ at the next.
These are exactly the exterior exchanges requested by the two gadgets.
We perform their internal preparations before the common slide, including all steps at $\rho_3$ needed to receive the new token.
The slide from $v'$ completes the last pair, and the last two slides restore the end paths.
All pairs are now at $\rho_0$ one turn later.

The two ends of the clock let us change the two copies in succession.
To pass from one end to the other, we use the true literals of $\Phi$ to choose when to change the clause offsets.

\begin{lemma}\label[lemma]{lem:tj3-complete}
If there is a path from $s$ to $t$ in the solution graph of $\varphi$, then $I_s$ can be transformed into $I_t$ by token-jumps in $G$.
\end{lemma}
\begin{proof}
We simulate the given path one edge at a time, showing how to change the permitted copy at each end of the clock and how to move the clock from one end to the other with both assignments fixed whenever they satisfy \cref{eq:tj3-relation}.

In $J_0(\alpha,\beta)$ we can change any one bit of $\alpha$, and in $J_D(\alpha,\beta)$ any one bit of $\beta$.
We advance just the pairs preceding its variable gadget to $\rho_2$.
This prefix is possible even at $D$, since every earlier output has count at most its cap parameter and the extra two steps are available by \cref{lem:tj3-localmoves}\cref{it:tj3-localmoves-a}.
With $w$ still occupied, the chosen variable can use \cref{lem:tj3-localmoves}\cref{it:tj3-localmoves-b} or its reverse.
Its input can go from $\rho_0$ to $\rho_1$ and back since the preceding pair is at $\rho_2$ and the following pairs stay at $\rho_0$.
The two possible output counts are $q$ and $q+1$ at the chosen end $q$, both in $[0,D+1]$.
Undoing the prefix leaves only the chosen bit changed in the canonical state.

Now suppose that $\Phi(\alpha,\beta)$ holds.
For each clause we choose one true occurrence $p$.
During the passage from $J_0(\alpha,\beta)$ to $J_D(\alpha,\beta)$, we decrease the offset of that clause from zero to $-1$ at turn $2p$.
Specifically, we stop with the earlier pairs at $\rho_2$ and the chosen clause pair and all later pairs still at $\rho_0$.
Every variable output is then at canonical count $2p+\gamma$, where $\gamma$ is the corresponding bit.
The exclusion gadget for $p$ permits this count because its literal is true.
Every other occurrence permits the count of its own variable since the pairs $\{2p,2p+1\}$ are disjoint for distinct occurrences $p$.
The last group of gadgets also permits the even count $2p$.

By \cref{lem:tj3-rowmoves,lem:tj3-split}, we can prepare every selector to vacate its middle vertex while keeping the tested pairs fixed.
The vertex $\sigma$ and every $\eta_i$ after the clauses are empty, so we may slide from $w$ to $r$.
Since $2p$ lies in the clause interval, we can now apply \cref{lem:tj3-localmoves}\cref{it:tj3-localmoves-b} to that clause.
No other clause occupies its vertex $u$, and the selected one vacates $u$ before the short circuit ends.
We slide back from $r$ to $w$, undo the selector preparations, and continue the ordinary turn.

The decrease of the clause output takes it from $2p$ to $2p-1$, with $2\le 2p\le D-2$.
Thus, before the decrease its count never exceeds $D-2$, and afterwards it increases to $D-1$.
Every variable output increases to at most $D+1$.
Consequently, all full turns just used fit the caps, the interval counters and the exclusion gadgets, and we reach the claimed canonical state at $D$.
Reversing the sequence gives the return passage with the same two assignments.

For two consecutive solutions $\alpha,\beta$ on the given path, both $\Phi(\beta,\alpha)$ and $\Phi(\beta,\beta)$ hold.
The operations above therefore give the sequence $J_0(\alpha,\alpha)$, $J_0(\beta,\alpha)$, $J_D(\beta,\alpha)$, $J_D(\beta,\beta)$, $J_0(\beta,\beta)$ of canonical states, in which each term is reachable from the preceding one by token-jumps in $G$.
Concatenating these sequences along the path proves the assertion, including the case $s=t$.
\end{proof}

For the converse, the clock may change direction arbitrarily, and the offsets need not always be Boolean.
We show that every passage between the two ends of the clock determines a pair of assignments satisfying $\Phi$.
We can then discard excursions that return to the same end.

Let a \emph{visit} be a block with $\sigma=0$ at turn $0$ or $D$.
For two consecutive visits at different ends, we call the part of the sequence from the last state of the first visit to the first state of the second a \emph{passage}.
By \cref{lem:tj3-sync}, every intervening block with $\sigma=0$ has turn strictly between $0$ and $D$.

By \cref{lem:tj3-offset}, an offset changes only on the edge $\mathsf{HC}$ of \cref{fig:tj3cycle}(b).
This edge joins patterns $\rho_0$ and $\rho_1$ of the input, so it can be used only with $\sigma=0$.
At $\mathsf H$, the input height is four times the turn, so the turn must belong to the gadget's interval.
In particular, the first copy can change only at visits to $0$, and the second only at visits to $D$.

The next step uses both the lower and upper bounds on output heights.
The upper bound for a variable must be applied during the last step of the clock towards $D$ or the first step away from $D$, when no variable can change.

\begin{lemma}\label[lemma]{lem:tj3-passage}
In a passage of a sequence from $I_s$, all variable offsets are constant and belong to $\{0,1\}$.
The assignments $\alpha,\beta$ given by these offsets satisfy $\Phi(\alpha,\beta)$.
\end{lemma}
\begin{proof}
The proof has three steps: the variable offsets stay constant during a passage, they lie in $\{0,1\}$, and every clause changes its offset at the turn of one of its literal occurrences, whose literal must then be true.
The restrictions on offset changes give constancy on the passage.
We first prove the lower bound on every offset at the end with turn zero.
In a block with $\sigma=0$, the local words for $10$ are $\mathsf A,\mathsf H$, those for $11$ are $\mathsf B,\mathsf C$, and the only one for $01$ is $\mathsf D$.
By \cref{lem:tj3-sync} and the definition of $\delta$, at turn zero we have $h(Q_i)+\delta(V)\le 2$ in each clause or variable gadget with word $V$.
Since $h(P)\ge -1$ by \cref{eq:tj3-limits}, the integer offset in \cref{eq:tj3-offsetdef} is nonnegative.

To bound a variable offset $j$ from above, we use the block with $\sigma=1$ joining turns $D-1$ and $D$ in one direction or the other.
By \cref{lem:tj3-sync}, the input of the variable gadget goes between the patterns $01$ and $10$ in this block.
In \cref{fig:tj3cycle}(b), it must therefore go between $\mathsf D$ and one of $\mathsf A,\mathsf H$ without using $\mathsf B$ or $\mathsf C$, since $11$ is forbidden.
Deleting $\mathsf B,\mathsf C$ leaves $\mathsf D$ attached to the rest only by the path $\mathsf{DEFG}$.
Hence, the sequence must pass through the five-bit word $\mathsf F=01010$.
At this word the input is $00$, so its height is $4D-1$, and $\delta(\mathsf F)=1$.
By \cref{eq:tj3-offsetdef,eq:tj3-limits}, the variable output satisfies $h(P)=4D+4j\le 4(D+1)+3$.
Thus, $j\le 1$.
We need the bound at $\mathsf F$ because a variable allowed to change at $D$ may be at $\mathsf H$ during the visit to $D$ itself.

For a clause, $\mathsf H$ is impossible at turn $D$, since the clause interval ends at most at $D-2$.
Hence, at that end $h(Q_i)+\delta(V)\ge 4D$.
The clause cap gives $h(P)\le 4(D-1)+3=4D-1$, so its offset is at most $-1$.
Each clause therefore changes its offset at least once in the passage, in either direction of traversal.

At such a change, we examine the state with the clause word $\mathsf H$.
Its vertex $u$ is occupied, so $w$ is empty and $r$ is occupied by \cref{lem:tj3-saturation}.
All $\eta_i$ after the clauses are empty, and $\sigma=0$.
Thus, every pair after the clauses has pattern $10$ and count equal to the current turn.
By \cref{lem:tj3-row}, the gadgets for odd turns exclude all odd values in the clause interval.
The turn must therefore be $2p$ for an occurrence $p$ of this clause, since its occurrences are consecutive.

At this interior turn, no variable can be at $\mathsf H$, so every variable is at $\mathsf A$.
For a variable with offset $\gamma$, its output has count $2p+\gamma$ by \cref{eq:tj3-offsetdef}.
By \cref{lem:tj3-split}, all its attached exclusion gadgets have the same count.
If the literal at $p$ were false, this count for its variable would be exactly the marked index of the corresponding gadget, contradicting \cref{lem:tj3-row} since $r$ is occupied.
Thus, every clause has a true literal under the same two assignments.
\end{proof}

To concatenate the assignments from successive passages, we must also recover the counts from the target state.
The terminal patterns alone would only specify the heights modulo four.

\begin{lemma}\label[lemma]{lem:tj3-sound}
If a sequence of token-jumps in $G$ takes $I_s$ to $I_t$, then there is a path from $s$ to $t$ in the solution graph of $\varphi$.
\end{lemma}
\begin{proof}
To obtain the required path, we read two solutions from each passage by \cref{lem:tj3-passage} and join the solutions of successive passages.
Specifically, we read the second copy on departure from $0$, the first on arrival at $D$, and use the opposite order for a return passage.
We first check the ends of the sequence.

At $I_t$, each clause gadget is at $\mathsf A$, and its interval counter has the initial word.
By \cref{lem:tj3-height}, its height is zero, so \cref{lem:tj3-offset,lem:tj3-sync} give turn zero.
For each variable, the output pair $P$ has pattern $10$.
By \cref{lem:tj3-split,lem:tj3-cap}, its height agrees with that of the counter inside its cap.
At pattern $10$, the disagreement count determines the height uniquely by \cref{lem:tj3-cap}, since the height is a multiple of four.
The canonical word in $I_t$ therefore gives exactly four times the corresponding bit of $t$, even when the initial count was positive.
As $h(Q_i)=0$ and the word is $\mathsf A$, the offset equals that bit.
Thus, both final copies are $t$, just as both initial copies are $s$.

In the list of visits, we group consecutive visits to the same end.
The list starts and ends at $0$.
If there is no visit to $D$, the second copy never changes, so $s=t$.
Otherwise, the last visit of each group and the first visit of the next determine a passage.
By \cref{lem:tj3-passage} and \cref{eq:tj3-relation}, each passage gives two solutions of $\varphi$ that are equal or adjacent in the solution graph.
Between successive passages meeting at $D$, there is no visit to $0$, so the first copy is common to both.
Between successive passages meeting at $0$, the second copy is common to both.
Before the first passage and after the last, the second copy cannot change, so it is $s$ and $t$, respectively.
Reading the solutions in the indicated order and omitting consecutive repetitions gives a walk from $s$ to $t$ in the solution graph of $\varphi$, which contains the required path.
\end{proof}

\subsection{Bounding the treewidth}\label{sec:tj3-width}

In this section, we show that $G$ has treewidth exactly three and that $G$ and a tree decomposition of width three can be constructed in polynomial time.
We then complete the proof that \prob{Token Jumping} is $\mathsf{PSPACE}$-complete on graphs of treewidth exactly three.
We construct the decomposition for $G$, with no edge joining the ends of a selector.
Each gadget will have a bag containing its terminals and, when needed, the vertex controlling its tests.
Thus, we can attach its decomposition to a bag containing these same vertices.

\begin{lemma}\label[lemma]{lem:tj3-decomposition}
The graph $G$ has treewidth exactly three, and a width-three tree decomposition can be constructed in polynomial time.
\end{lemma}
\begin{proof}
We first give a tree decomposition of width three, listing its bags from the clock outwards, then find a $K_4$ minor for the lower bound, and finally bound the size of the construction.
Whenever two parts of the construction share vertices, we join a bag of each containing all the shared vertices.
Such a join preserves the subtree condition for each shared vertex.
In particular, for a path of length three whose ends already occur together in a bag, we can attach a single bag containing its four vertices.
We use this rule for both paths of every delayed contact.

The clock has a path of bags containing $\sigma$ throughout.
For each pair we use $\{\sigma,\xi_i,\eta_i,g_i\}$, where $g_i=w$ for clauses and $g_i=r$ thereafter.
Between successive pair bags we insert $\{\sigma,\xi_i,\eta_{i+1},g_{i+1}\}$.
Immediately after the last clause pair bag, say at index $i$, we also insert $\{\sigma,\xi_i,w,r\}$ before the intervening bag.
Thus, $w$ and $r$ occur on two intersecting subpaths, and all clock edges except the end paths are covered.
We attach the two end paths at the first and last bags, respectively.

For a clause gadget, in its local notation, we attach the path of bags $\{a,y,w,u\}$, $\{a,y,u,x\}$ and $\{x,y,z,u\}$.
For a variable gadget we use $\{a,y,x,r\}$, $\{x,y,z,r\}$ and $\{x,y,z,u\}$.
In both cases the last bag contains the ends of the delayed contact and the terminals $z,x$ and test vertex $u$ of the interval counter.
The output attaches at the last bag for a clause and the middle bag for a variable.
For each combination of two child gadgets as in \cref{lem:tj3-split}, we use consecutive bags $\{r,u,v,c\}$ and $\{r,v,c,d\}$ in the notation of that construction.
The children attach at the first and second bags, respectively, and the path joining $d,c$ attaches at the second.
For a cap we use the bag $\{z,y,X,Y\}$ to attach its counter.

For a counter, we take a path of bags consisting of the consecutive triples of the word, with the test vertex $g$ added to every bag when present.
The first bag contains the terminals.
At the triple $X,Y,Z$ centered at $Y_i$, we attach the path of bags $\{X,Y,Z,e_i\}$, $\{X,Y,e_i,d_i\}$, $\{Y,e_i,d_i,u_i\}$, $\{Y,u_i,w_i\}$ and $\{Y,w_i,v_i\}$.
At the triple centered at an internal $Z_i$ we attach $\{Y_i,Y_{i+1},a_i,b_i\}$.
At the last triple we attach $\{Y_n,Z_n,c\}$ and then a bag for each leaf together with its neighbor.

For an exclusion gadget, we alternate the bags $\{Y,Z,p_i,q_i\}$ for positions and $\{Y,Z,p_i,q_{i+1}\}$ for gaps, omitting the nonexistent vertices at the ends.
At the marked gap, where $p=p_j$ and $q=q_{j+1}$, we replace its bag by $\{Y,Z,p,\tau\}$, $\{Y,Z,\tau,r\}$ and $\{Y,Z,\tau,q\}$.
We attach $\{a,b,Y,r\}$ at the middle bag, recalling that $b=Z$, and use this new bag to join the gadget to its parent.
At the two outer bags we attach $\{p,\tau,s_L\}$ and $\{q,\tau,s_R\}$, respectively.
Each edge $\ell_i h_i$ and its contacts are covered by a bag $\{p_i,q_i,\ell_i,h_i\}$ at its position.
For each triangle, some gap bag contains its three contacts.
At the marked gap these are $Y,p,\tau$ in the first bag and $Z,q,\tau$ in the third bag, respectively.
Starting with these three vertices, we replace them one at a time by their respective triangle vertices along a new path of bags, adding each new vertex before dropping its contact.
Thus, each triangle vertex occurs together with its contact in a bag of size four, allowing the two paths of a delayed contact to be attached there.
The last bag contains the triangle.
All the listed paths of bags contain each of their vertices consecutively, and the attachments cover all remaining edges of $G$.
The width is at most three.

For the lower bound, any interval counter contains the triangle on $u_1,d_1,e_1$ and the disjoint path $Z_0e_0u_0Y_0a_0b_0Y_1a_1b_1Y_2u_2d_2Z_1$.
The vertices $Y_1,Z_0,Z_1$ on this path are adjacent to $u_1,d_1,e_1$, respectively.
Contracting the path therefore gives a $K_4$ minor.
A graph of treewidth at most two has no $K_4$ minor~\cite{Diestel2025}, so $G$ has treewidth at least three. 

The formula $\Phi$ uses polynomially many clauses and occurrences.
There are $O(m)$ clause, variable and odd-turn gadgets, since the clauses comparing distinct coordinates also account for variables absent from $\varphi$ after simplification.
There is one additional exclusion gadget per occurrence, and the binary trees together have $O(m)$ branchings.
Each counter or exclusion gadget uses $O(m)$ vertices, edges and bags.
The given lists therefore construct $G$ and its decomposition in polynomial time.
\end{proof}

We can now combine the two directions of the reduction with the width bound.

\jumpHardness*
\begin{proof}
As noted in \cref{sec:introduction}, it suffices to prove $\PSPACE$-hardness, which follows from the reduction of this section.
\Cref{lem:tj3-complete,lem:tj3-sound} show that the constructed instance of \prob{Token Jumping} is a yes-instance exactly when the original instance of \prob{st-Conn}$(S_3)$ is a yes-instance.
The canonical endpoints are obtained directly from the two given assignments by the local choices in the construction.
By \cref{lem:tj3-decomposition}, the reduction takes polynomial time and supplies a width-three tree decomposition of a graph of treewidth exactly three.
The claimed $\PSPACE$-completeness follows.
\end{proof}

\section{Concluding remarks}\label{sec:conclusion}

In this paper, we have shown that \prob{Token Sliding} is $\mathsf{PSPACE}$-complete on graphs of treewidth exactly two, even when a width-two tree decomposition is provided.
We have also shown that \prob{Token Jumping} can be solved in polynomial time on graphs of treewidth at most two and is $\mathsf{PSPACE}$-complete on graphs of treewidth exactly three, even when a width-three tree decomposition is provided.
Thus, unless $\mathsf{P}=\mathsf{PSPACE}$, the smallest treewidth bound for $\mathsf{PSPACE}$-completeness is two for \prob{Token Sliding} and three for \prob{Token Jumping}.

We conclude with three open problems.
The first two concern subclasses of graphs of treewidth at most two, and answers to them would clarify the boundary between hardness and tractability for \prob{Token Sliding} within this class.

In 2016, Hoang and Uehara~\cite{HoangUehara2016} claimed that \prob{Token Sliding} can be solved in polynomial time on cactus graphs, but in 2024, about eight years later, Francis and Prabhakaran found a counterexample to a lemma on which the proposed algorithm relies~\cite{Hoang2024note}.
The complexity of \prob{Token Sliding} on cactus graphs therefore remains open~\cite{FrancisPrabhakaran2025}.
\begin{openproblem}
Can \prob{Token Sliding} be solved in polynomial time on cactus graphs?
\end{openproblem}

More generally, Bartier, Bousquet, and Mouawad~\cite{BartierBousquetMouawad2023} raised the same question for outerplanar graphs and singled out the case of triangulated outerplanar graphs. 
Our reduction does not settle either case, since its output graphs $G_{\mathcal S}$ are not outerplanar (see \cref{rem:hard-outerplanar}).
\begin{openproblem}
Can \prob{Token Sliding} be solved in polynomial time on outerplanar graphs, or at least on triangulated outerplanar graphs?
\end{openproblem}
Bousquet~\cite[Conjecture~68]{Bousquet2024} conjectured a positive answer for outerplanar graphs.
For triangulated outerplanar graphs, it is not even known whether \prob{Token Sliding} is in $\mathsf{NP}$~\cite{BartierBousquetMouawad2023}.

Wrochna~\cite{Wrochna2018} did not specify the bandwidth constant in his reductions.
Bousquet~\cite[Question~67]{Bousquet2024} asked for explicit upper bounds on bandwidth, pathwidth, and treewidth under which \prob{Token Sliding} and \prob{Token Jumping} remain $\mathsf{PSPACE}$-complete.
Our results answer the treewidth part of this question, and we ask for the smallest possible bounds for the other two parameters.
\begin{openproblem}
For each of \prob{Token Sliding} and \prob{Token Jumping}, what is the smallest integer $r$ such that the problem is $\mathsf{PSPACE}$-complete on graphs of pathwidth at most $r$?
What is the smallest such integer for bandwidth?
\end{openproblem}
For \prob{Token Sliding}, a first step may be to consider pathwidth three.\footnote{%
For every instance $\mathcal S$, the output graph $G_{\mathcal S}$ of our reduction in \cref{sec:pspace} has pathwidth exactly four, so the reduction already gives $\mathsf{PSPACE}$-hardness on graphs of pathwidth four.
Indeed, decomposing $G_{\mathcal S}$ switch by switch, with $p_A$ and $p_B$ plus at most three other vertices per bag, gives pathwidth at most four.
Conversely, each switch contains a triangle, and the middle of three such triangles along a path decomposition lies in a bag that also meets two disjoint paths through $p_A$ and $p_B$ joining the other two triangles and avoiding it, so the pathwidth is at least four.}

\section*{AI declaration}

The initial ideas behind this work came from techniques in the coupled task scheduling literature that one of the authors encountered in his own earlier work~\cite{Banerjee2026}.
These ideas initially led to a reduction from \textsc{Partition}, establishing $\mathsf{NP}$-hardness of \textsc{Token Sliding} on graphs of treewidth three. We came to know of the problem of \textsc{Subway Shuffle} when working on another manuscript on Directed Token Sliding. We then made the connection between the \textsc{Subway Shuffle} problem and graphs of bounded treewidth. Subsequently, we used ChatGPT 6 mainly in Extra High and some in PRO to explore and refine these ideas in developing the $\mathsf{PSPACE}$-hardness reduction of \textsc{Token Sliding} for graphs of treewidth two.
We also used this AI tool in further developing the two \textsc{Token Jumping} results for graphs of treewidth at most two and exactly three, respectively.
A Lean formalization of our results is available at \url{https://github.com/hoanganhduc/TSTJ-Small-Treewidth}.


\section*{Acknowledgement}

Duc A. Hoang's research was supported by the Vietnam National University, Hanoi under the project QG.25.07 ``A study on reconfiguration problems from algorithmic and graph-theoretic perspectives''.

\printtemplatebibliography

\end{document}